\documentclass[aps,preprint,prd,longbibliography,amsmath,superscriptaddress,amssymb,amsfonts,nofootinbib]{revtex4-1}
\usepackage[utf8]{inputenc}
\usepackage[T1]{fontenc}
\usepackage[english]{babel}
\usepackage{csquotes}
\usepackage{mathtools}
\usepackage{amsfonts}
\usepackage{graphicx}%
\usepackage{subcaption}
\usepackage{float}
\usepackage{tikz}
\usepackage{booktabs}
\usepackage{diagbox}
\usepackage{mathrsfs}
\usepackage{epic}
\usepackage{epsfig}
\usepackage[all]{xy}
\usepackage{enumitem}
\usepackage{eucal}
\usepackage{calc}
\usepackage{tensor}
\usepackage{verbatim}
\usepackage[colorlinks=true,
linkcolor=blue, 
anchorcolor=blue, 
citecolor=blue, 
urlcolor=blue
]{hyperref}
\usepackage{hyperref} 
\usepackage{subcaption}
\usepackage{cleveref}
\usepackage{xcolor}
\usepackage{color}
\usepackage{tikz}
\usepackage{multirow}
\usepackage{appendix}
\usepackage{slashed}
\usetikzlibrary{arrows}

\usepackage[final]{showkeys}
\numberwithin{equation}{section}
\renewcommand\theequation{\arabic{section}.\arabic{equation}}
\date{\today}

\begin{document}
	\title{Non-commutative effects in gravitational background induced by the Seiberg--Witten map}
	\author{Weisi Qiu}
		\email{weisi.qiu@unina.it}
	\affiliation{
	Dipartimento di Fisica ``Ettore Pancini'',Universit\`a degli Studi di Napoli Federico II,Complesso Universitario di Monte S. Angelo,Via Cintia, Edificio 6,80126 Naples, Italy
}
\affiliation{
	INFN Sezione di Napoli,Complesso Universitario di Monte S. Angelo,Via Cintia, Edificio 6,80126 Naples, Italy
}
	\author{ Elisabetta Di Grezia}
	\email{elisabetta.digrezia@na.infn.it}
	\affiliation{
	INFN Sezione di Napoli,Complesso Universitario di Monte S. Angelo,Via Cintia, Edificio 6,80126 Naples, Italy
}
	\author{Giampiero Esposito}
	\email{gesposito@na.infn.it}
	\affiliation{
		Dipartimento di Fisica ``Ettore Pancini'',Universit\`a degli Studi di Napoli Federico II,Complesso Universitario di Monte S. Angelo,Via Cintia, Edificio 6,80126 Naples, Italy
	}
	\affiliation{
		INFN Sezione di Napoli,Complesso Universitario di Monte S. Angelo,Via Cintia, Edificio 6,80126 Naples, Italy
	}
	\begin{abstract}
			In this paper, we study non-commutative effects on Kerr geometry and Plebański–Demiański spacetime. We first revise and extend the analysis of Ref.~\cite{DiGrezia2011NCKerr}, deriving the deformed tetrad and metric of Kerr spacetime via the Seiberg--Witten map. Following that, we investigate the thermodynamic properties of the deformed Kerr black hole and identify near-horizon poles in the second-order non-commutative corrections. By controlling the relative rates of the commutative and near-horizon limits, we demonstrate that the classical thermodynamic quantities can be recovered. We then investigate the Penrose process and find that non-commutative effects reduce the maximum energy extraction efficiency of an extremal Kerr black hole below the classical value of 20.7017\%. Moreover, they modify the mass constraints on the particles produced in the Penrose process, shifting the allowed mass range of one of the product particles toward larger values. For primordial black holes formed during the reheating epoch of the early Universe, we estimate the correction to the energy extraction efficiency to be of order \(10^{-26}\). Finally, we numerically investigate the geodesic motion of massive and massless test particles in the non-commutatively deformed Plebański–Demiański spacetime. The deviations from classical trajectories generally increase with the deformation parameter and exhibit distinct coordinate-dependent behaviours that are affected by the initial conditions.
			
	\end{abstract}
		\maketitle
	\section{Introduction}
Over the past century, General Relativity (GR) has achieved remarkable success in describing gravitational phenomena over a wide range of scales. Its predictions have been confirmed by numerous observations and experiments, ranging from the perihelion precession of Mercury to gravitational lensing and cosmological observations. In particular, the direct detection of gravitational waves and the observation of binary black hole mergers have provided compelling evidence for the existence of black holes in the Universe, marking a new era in gravitational physics. These discoveries, recognized by the 2017 Nobel Prize in Physics, have established black holes as one of the most important laboratories for testing strong-field gravity, exploring complex astrophysical processes, and understanding the evolutionary history of the Universe \cite{Abbott2016GW150914}.

Theoretical studies of black holes have a long history as well. The first exact black hole solution to Einstein's field equations was obtained by Schwarzschild, describing a static and spherically symmetric spacetime. Subsequently, Kerr found the rotating black hole solution, which is of particular astrophysical relevance since realistic black holes are expected to possess angular momentum \cite{Kerr1963}. Further generalizations, such as the Reissner–Nordström and Kerr–Newman solutions \cite{Newman1965}, include electric charge and rotation simultaneously. Over the years, a variety of black hole models have been proposed in different gravitational theories and modified frameworks, including higher-dimensional black holes, regular black holes, quantum-corrected black holes, and non-commutative black holes. These generalized black hole solutions provide valuable theoretical laboratories for exploring the interplay between gravity, quantum effects, and high-energy physics.

Another major breakthrough in black hole physics was achieved through the development of black hole thermodynamics. Bekenstein first proposed that black holes possess entropy proportional to the area of the event horizon, suggesting a profound connection between gravity, thermodynamics, and quantum theory \cite{Bekenstein1973}. Subsequently, Hawking demonstrated that black holes are not completely black but can emit thermal radiation due to quantum effects in curved spacetime \cite{Hawking1974,Hawking1975}. This phenomenon, now known as Hawking radiation, established the foundations of quantum field theory in curved spacetime and opened an important avenue toward understanding quantum aspects of gravity.

Besides their thermodynamic properties, rotating black holes also provide a unique mechanism for energy extraction. Penrose showed that particles entering the ergoregion of a Kerr black hole can undergo a splitting process, in which one fragment falls into the black hole with negative energy while the other escapes to infinity with an energy exceeding that of the original particle \cite{Penrose1969,PenroseFloyd1971}. This Penrose process demonstrates that the rotational energy of a black hole can, in principle, be extracted. Since the original work of Penrose, several studies have investigated various energy extraction mechanisms and their astrophysical implications. Particular attention has been devoted to determining the conditions under which the extraction efficiency can be maximized, including the effects of particle interactions, electromagnetic fields, and different black hole backgrounds \cite{Bardeen:1972fi,Zhang:2024Kerr}

The discussions above are based on the conventional assumption that spacetime coordinates commute with each other, i.e., $[x^\mu,x^\nu]=0$, which constitutes one of the fundamental ingredients of classical differential geometry and general relativity. Within this framework, spacetime is described as a smooth manifold on which physical fields evolve continuously.
However, it has long been conjectured that the classical notion of spacetime may break down at extremely short distance scales, where quantum gravitational effects become significant \cite{Snyder1947,Douglas2001,Szabo2003,Banerjee2009}. In particular, various approaches to quantum gravity suggest that spacetime coordinates may satisfy non-commutative relations
\begin{equation}
	[x^\mu,x^\nu]=i\theta^{\mu \nu}
\end{equation}
implying the existence of a fundamental length scale and a nontrivial microscopic structure of spacetime \cite{Snyder1947,Doplicher1994}, where $\theta^{\mu\nu}$ denotes an anti-symmetric constant tensor. Such non-commutative geometries provide a natural deformation of the classical spacetime manifold and may give rise to physical phenomena that are absent in ordinary commutative theories.

 Various gauge-theoretic approaches have been developed to extend general relativity to non-commutative spacetime. One of the early constructions was proposed by Chamseddine, who formulated a deformation of Einstein gravity based on the non-commutative Poincaré gauge structure and the Seiberg–-Witten (SW) map \cite{SeibergWitten1999,Madore:2000en,Chamseddine2001,Aschieri2023}. Related formulations have also been developed within the de Sitter gauge framework, where the $SO(4,1)$ symmetry is contracted to the Poincaré group $ISO(3,1)$, allowing non-commutative corrections to the gravitational gauge fields to be investigated. Alternatively, Calmet and Kobakhidze constructed a non-commutative extension of general relativity based on the local Lorentz algebra $\mathfrak{so}(1,3)$, with the spin connection valued in its universal enveloping algebra \cite{CalmetKobakhidze2005}. Other approaches employ enlarged gauge groups to accommodate the algebraic structure induced by non-commutative products. In particular, Chamseddine proposed a four-dimensional non-commutative gravitational action based on a constrained $U(2,2)$ gauge theory, with the symmetry reduced to $U(1,1)\times U(1,1)$ \cite{Chamseddine:2003yr}. A different construction begins with an $SL(2,\mathbb{C})$ gauge formulation of gravity involving complex vierbeins and extends the gauge group to $GL(2,\mathbb{C})$ in the non-commutative setting \cite{Chamseddine2004}. This enlargement accommodates additional matrix generators arising from the star-commutator algebra and provides a framework for constructing deformed vierbein and spin-connection fields \cite{Chamseddine:2003yr,Cardella:2003kt}. The SW map can then be employed to express these non-commutative fields perturbatively in terms of their commutative counterparts \cite{Miao:2004gy,Miao:2010}.

Beyond these gauge-group-based formulations, non-commutative gravity has also been investigated from the perspective of deformed spacetime symmetries. Aschieri and collaborators developed a geometric approach based on twisted diffeomorphisms, in which the coproduct of the diffeomorphism algebra is modified consistently with the star product \cite{Aschieri2005,Aschieri2006}. These different constructions illustrate the variety of ways in which gauge and spacetime symmetries can be implemented in non-commutative gravity.

These developments have further motivated applications of non-commutative gravity to specific gravitational systems, including black hole spacetimes \cite{DiGrezia2011NCKerr,Touati2022,Chaichian2008,Juric:2024,Zaim2026}, cosmology \cite{Stern2010} and gravity coupled to fermionic matter \cite{Aschieri:2009zz}.  These findings suggest that the presence of non-commutativity may lead to modifications of conventional physical theories, potentially giving rise to novel physical phenomena beyond their classical descriptions. Therefore, we aim at providing a comprehensive understanding of the impact of non-commutativity on the properties of black holes and spacetime itself, as well as on particle dynamics in gravitational backgrounds.

In the present work, we employ the Seiberg--Witten map to explore non-commutative modifications to Kerr and Plebański–Demiański spacetimes and their implications for the associated physical processes. The remainder of this paper is organized as follows: In Section \ref{section 2}, we introduce the $SL(2,\mathbb{C})$ gauge formulation of gravity and its extension to $GL(2,\mathbb{C})$ in non-commutative spacetime, followed by the derivation of the first-order Seiberg--Witten map for the deformed tetrad fields. In Section \ref{section 3}, we investigate non-commutative corrections to the Kerr spacetime, focusing on three main aspects. First, we apply the Seiberg--Witten map to construct the deformed tetrad and metric, and subsequently examine the near-horizon geometry and black hole thermodynamics. In particular, we derive the non-commutative corrections to the Hawking temperature, horizon area and entropy, and discuss their divergent behaviour in the near-horizon limit. Second, we study the Penrose process in the non-commutative Kerr spacetime and determine the maximum energy extraction efficiency for particles near the event horizon. Third, we estimate the modified energy extraction efficiency of primordial black holes in the early Universe. In Section \ref{section 4}, we investigate the non-commutative deformation of the Plebański--Demiański (PD) spacetime and numerically analyze the geodesic motion of massive and massless test particles. By comparing their trajectories with the corresponding classical solutions, we examine the effects of non-commutativity on particle motion. Finally, we present our conclusion in Section \ref{conclusion}, and provide some discussions in Section \ref{discussion}.

In this work, we use the metric signature $(-,+,+,+)$ and adopt relativistic units where $c=\hbar=1$, with $c$ representing the speed of light in vacuum. Greek indices $\mu,\nu,\rho,\ldots$ span the four coordinates in a general coordinate system, while Latin indices $i, j, k, \ldots$ are confined to the three spatial coordinates. By convention $a=0,1,2,3$ and $\mu=1,2,3,4$, the Minkowski metric is $\eta_{ab}=\eta^{ab}=\mathrm{diag}(-1,1,1,1)$.

\section{From $SL(2,\mathbb{C})$ to $GL(2,\mathbb{C})$: Non-commutative Gravity and the Seiberg--Witten Map}\label{section 2}
Gravity can be formulated in terms of matrix-valued
differential forms using the Dirac representation of
the Clifford algebra. In four-dimensional spacetime,
$SL(2,\mathbb{C})$ is the double covering group of the
proper orthochronous Lorentz group $SO^+(1,3)$,
providing a spinorial formulation of gravity
\cite{Chamseddine2004,Miao:2010,Aschieri2023}.

The complete Dirac matrix basis consists of sixteen
linearly independent matrices,
\[
\left\{
\mathbf{1},\gamma_a,\sigma_{ab},
\gamma_a\gamma_5,\gamma_5
\right\},
\]
where $\mathbf{1}$ is the identity matrix, $\gamma_a$ are Dirac matrices satisfying the Clifford algebra relations
$\{ \gamma_a,\gamma_b \}=2\eta_{ab}$, $\sigma_{ab}=-\frac{i}{4}[\gamma_a,\gamma_b]$ are the $SL(2,\mathbb{C})$ generators which satisfy
the Lorentz Lie algebra and are closed under the
ordinary commutator, while $\gamma_5=i\gamma_0\gamma_1\gamma_2\gamma_3$.
These matrices correspond to the scalar, vector,
antisymmetric tensor, axial-vector, and pseudoscalar
sectors of the Clifford algebra, with $1$, $4$, $6$,
$4$, and $1$ independent components, respectively.

In the commutative $SL(2,\mathbb{C})$ formulation of
gravity, the tetrad\footnote{We call tetrad both the 1-form $e^a_\mu \mathrm{d}x^\mu$ and its contraction with matrices $\gamma_a$ in Minkowski spacetime.} (or vierbein) 1-form takes values
in the vector sector of the Clifford algebra and
can be expressed as
\begin{equation}
	e=e_\mu^a\gamma_a \mathrm{d}x^\mu.
\end{equation}
The tetrad relates the coordinate basis of curved
spacetime to the local Lorentz frame, and the
spacetime metric is given by
\[
g_{\mu\nu}=\eta_{ab}e_\mu^a e_\nu^b.
\]
The gauge field, i.e. the spin connection 1-form
$\omega$, takes values in the Lie algebra of
$SL(2,\mathbb{C})$ and can be expressed as
\begin{align}
	\omega=\frac{1}{2}\omega_\mu^{ab}\sigma_{ab}\mathrm{d}x^\mu=\omega_\mu \mathrm{d}x^\mu.
\end{align}
Under the torsion-free condition, the spin connection components $\omega^{ab}_\mu$ can be determined from
the tetrad components as
\begin{align}\label{spin connection}
	\omega_{\mu}^{ab}
	=
	\frac{1}{2}e^{a\nu}
	\left(
	e^{b}_{\nu,\mu}-e^{b}_{\mu,\nu}
	\right)
	-
	\frac{1}{2}e^{b\nu}
	\left(
	e^{a}_{\nu,\mu}-e^{a}_{\mu,\nu}
	\right)
	+
	\frac{1}{2}e^{a\nu}e^{b\sigma}
	\left(
	e^{c}_{\nu,\sigma}-e^{c}_{\sigma,\nu}
	\right)e_{c\mu},
\end{align}
where a comma followed by a spacetime index denotes a partial derivative, i.e., $e^a_{\nu,\mu}\equiv\partial_\mu e^a_\nu$. Obviously, the spin connection is antisymmetric in the Lorentz
indices, $\omega_{\mu}^{ab}=-\omega_{\mu}^{ba}$. Under an infinitesimal local $SL(2,\mathbb{C})$ gauge transformation parametrized by $\Lambda$,
the tetrad and spin connection transform according to
\begin{align}
	&\delta_\Lambda e=i[\Lambda,e],\label{variation of the tetrad}\\
	&\delta_\Lambda \omega=\mathrm{d}\Lambda+i[\Lambda,\omega].\label{variation of the spin connection}
\end{align}

In a non-commutative spacetime, the spacetime
coordinates satisfy the commutation relation
\begin{align}
	[x^\mu,x^\nu]=i\theta^{\mu\nu},
\end{align}
where $\theta^{\mu\nu}$ is a coordinate-dependent
Poisson bivector satisfying the antisymmetry condition
$\theta^{\mu\nu}=-\theta^{\nu \mu}$ and the Jacobi
identity. The ordinary product of functions is
replaced by the star product
\cite{Kontsevich2003,Miao:2010}
\begin{align}
	f\star g
	=
	fg+\frac{i}{2}\theta^{\mu\nu}
	(\partial_\mu f)(\partial_\nu g)
	+\mathcal{O}(\theta^2).
\end{align}
Unlike the ordinary commutator, the star commutator
involves both commutators and anticommutators of the
gauge generators. To illustrate this algebraic structure,
we consider two generic matrix-valued functions
$A=A^I T_I$ and $B=B^J T_J$, where $T_I$ and $T_J$
denote the generators of the gauge algebra, and
$A^I$ and $B^J$ are their corresponding spacetime-dependent
coefficient functions. Their star commutator can be
decomposed as
\begin{equation}
	[A,B]_\star
	=
	\frac{1}{2}\{A^I,B^J\}_\star[T_I,T_J]
	+
	\frac{1}{2}[A^I,B^J]_\star\{T_I,T_J\}.
\end{equation}
In the present $SL(2,\mathbb{C})$ formulation,
the generators $T_I$ correspond to the six independent
Lorentz generators $\sigma_{ab}$. Since the anticommutators of the Lorentz generators produce additional Clifford algebra elements
\begin{align}
	\{\sigma_{ab},\sigma_{cd}\}
	\in
	\operatorname{span}_{\mathbb{C}}
	\{\mathbf{1},\gamma_5\},
\end{align}
the original $SL(2,\mathbb{C})$ gauge algebra is no
longer closed under the star commutator.

Within the present formulation, closure of the
non-commutative gauge algebra is achieved by
enlarging the gauge group to $GL(2,\mathbb{C})$,
including the additional basis elements $\mathbf{1}$
and $\gamma_5$ \cite{Chamseddine2004,Miao:2010,Aschieri2023}. Similarly, the tetrad must be generalized to include the axial-vector sector of the Clifford algebra, since the anticommutators of $\sigma_{ab}$ and
$\gamma_c$ generate terms proportional to
$\gamma_5\gamma_d$. To first order in the
non-commutativity parameter, the generalized tetrad
takes the form
\begin{align}
	\hat{e}_\mu=\hat{e}^{(0)a}_\mu \gamma_a+\hat{e}^{(1)a}_{\mu5} \gamma_5 \gamma_a.
\end{align}
Here, $\hat{e}^{(0)a}_\mu$ represents the zeroth-order
component, while $\hat{e}^{(1)a}_{\mu5}$ denotes the
first-order non-commutative correction. We refer to
this expression as the first-order deformed tetrad.

The Seiberg-Witten map establishes a correspondence
between commutative and non-commutative gauge theories,
allowing the deformed fields to be expressed in terms
of their commutative counterparts
\cite{SeibergWitten1999}.
The Seiberg--Witten consistency condition for the
deformed tetrad is
\begin{align}\label{Seiberg-Witten map}
	\hat{e}_{\mu} + \delta_{\hat{\Lambda}} \hat{e}_{\mu}
	=
	\hat{e}_{\mu}
	\left(
	e + \delta_{{\Lambda}} e,\,
	\omega + \delta_{{\Lambda}} \omega
	\right),
\end{align}
where the infinitesimal gauge parameter is also
deformed and expanded in the extended
$GL(2,\mathbb{C})$ basis as
\begin{align}
	\hat{\Lambda}=\frac{1}{2}\hat{\Lambda}^{(0)ab}\sigma_{ab}+\hat{\Lambda}^{(1)}\mathbf{1}+i\hat{\Lambda}_5^{(1)}\gamma_5.
\end{align}
The additional components vanish in the commutative
limit $\theta^{\mu\nu}\rightarrow 0$. By combining the transformation laws given in equations~(\ref{variation of the tetrad}) and
(\ref{variation of the spin connection}), the
Seiberg--Witten consistency condition
(\ref{Seiberg-Witten map}) can be solved perturbatively
up to first order in $\theta^{\mu\nu}$, yielding
\cite{Miao:2010}
\begin{align}
	&\hat{e}_{\mu}^{(0)a} = e_{\mu}^{a},\label{zeroth-order component of the deformed tetrad}\\
	&\hat{e}_{\mu 5}^{(1)a}
	=
	\frac{1}{4}
	\theta^{\lambda\sigma}
	\omega_{\lambda}^{fb}
	\left(
	\partial_{\sigma} e_{\mu}^{c}
	-
	\frac{1}{2}
	e_{\mu}^{d}\omega_{\sigma}^{ce}\eta_{ed}
	\right)
	\varepsilon_{fbca}.\label{first-order component of the deformed tetrad}
\end{align}
The zeroth-order component of the deformed tetrad,
given by the equation~(\ref{zeroth-order component of the deformed tetrad}), coincides with its commutative counterpart. While the first-order correction, given by the equation~(\ref{first-order component of the deformed tetrad}), consists of two contributions that are respectively
linear and quadratic in the spin connection
$\omega_{\mu}^{ab}$.

The resulting deformation depends on both the
underlying spacetime geometry and the choice of the
Poisson bivector $\theta^{\mu\nu}$. This provides
the theoretical basis for investigating
non-commutative corrections to black hole spacetimes
in the following sections.

\section{Non-commutative theory in Kerr black hole}\label{section 3}
\subsection{Classical  tetrad in Kerr spacetime}
The standard Kerr metric in Boyer-Lindquist coordinates can be expressed as
\begin{align}
	\mathrm{d}s^2 = &- \left(1 - \frac{2Mr}{\Sigma}\right) \mathrm{d}t^2
	- \frac{4Mar \sin^2\theta}{\Sigma} \mathrm{d}t\, \mathrm{d}\varphi 
	+ \frac{\Sigma}{\Delta} \mathrm{d}r^2 + \Sigma \mathrm{d}\theta^2\nonumber\\
	&+ \left(r^2 + a^2 + \frac{2Ma^2 r \sin^2\theta}{\Sigma}\right)
	\sin^2\theta\, \mathrm{d}\varphi^2,
\end{align}
where $x^\mu=\{t,r,\theta,\varphi\}$ are the local coordinates, $M$ is the mass of the black hole, $a$ is its angular momentum per unit mass $(0< a \le M)$, while $\Delta=\Delta(r) \equiv r^2 - 2Mr + a^2, \Sigma=\Sigma(r,\theta) \equiv r^2 + a^2\cos^2\theta$. The matrix form of metric components is
\begin{align}\label{Kerr metric}
g_{\mu\nu}=
\begin{pmatrix}
	\frac{2 M r}{\Sigma}-1 & 0 & 0 & -\frac{2 a M r \sin ^2\theta }{\Sigma} \\
	0 & \frac{\Sigma}{\Delta} & 0 & 0 \\
	0 & 0 & \Sigma& 0 \\
	-\frac{2 a M r \sin ^2\theta }{\Sigma} & 0 & 0 & \sin ^2\theta 
	\left(\frac{2 a^2 M r \sin ^2\theta }{\Sigma}+a^2+r^2\right) \\
\end{pmatrix},
\end{align} while for the inverse Kerr metric the matrix form is
\begin{equation}\label{inverse Kerr metric}
	g^{\mu\nu}
	=
	\begin{pmatrix}
		-\dfrac{A}{\Delta\Sigma}
		& 0
		& 0
		& -\dfrac{2Mar}{\Delta\Sigma}
		\\[8pt]
		0
		& \dfrac{\Delta}{\Sigma}
		& 0
		& 0
		\\[8pt]
		0
		& 0
		& \dfrac{1}{\Sigma}
		& 0
		\\[8pt]
		-\dfrac{2Mar}{\Delta\Sigma}
		& 0
		& 0
		& \dfrac{\Delta-a^2\sin^2\theta}
		{A\Sigma\sin^2\theta}
	\end{pmatrix},
\end{equation}
where $A=A(r,\theta) \equiv (r^2 + a^2)^2 - a^2 \Delta \sin^2\theta$. Correspondingly, the classical tetrad and its inverse tetrad are
\begin{align}
	e_\mu^a = \begin{pmatrix}
		\sqrt{\frac{\Delta \Sigma}{A}} & 0 & 0 & 0 \\
		0 & \sqrt{\frac{\Sigma}{\Delta}} & 0 & 0 \\
		0 & 0 & \sqrt{\Sigma} & 0 \\
		\frac{-2Mar \sin\theta}{\sqrt{\Sigma A}} & 0 & 0 & \sqrt{\frac{A}{\Sigma}} \sin\theta
	\end{pmatrix}\label{tetrad and inverse tetrad},
	e_a^\mu= \begin{pmatrix}
		\sqrt{\frac{A}{\Sigma \Delta}} & 0 & 0 & 0 \\
		0 & \sqrt{\frac{\Delta}{\Sigma}} & 0 & 0 \\
		0 & 0 & \sqrt{\frac{1}{\Sigma}} & 0 \\
		\frac{2Mar}{\sqrt{\Delta A \Sigma}} & 0 & 0 & \sqrt{\frac{\Sigma}{A}} \frac{1}{\sin\theta}
	\end{pmatrix},
\end{align} which satisfy the relations
\begin{align}
	g_{\mu \nu}=e_{\mu}^a e_{\nu}^b \eta_{ab},\quad g^{\mu \nu}=e^\mu_a e^\nu_b \eta^{ab}.
\end{align}
The tetrad and the observers are defined in a non-rotating frame. The basis of such one-form observer is:
\begin{align}
	e^{(t)} &= \sqrt{\frac{\Sigma\Delta}{A}}\,\mathrm{d}t,
	\\
	e^{(r)} &= \sqrt{\frac{\Sigma}{\Delta}}\,\mathrm{d}r,
	\\
	e^{(\theta)} &= \sqrt{\Sigma}\,\mathrm{d}\theta,
	\\
	e^{(\varphi)} &=
	-\frac{2Mar\sin\theta}{\sqrt{\Sigma A}}\,\mathrm{d}t
	+\sqrt{\frac{A}{\Sigma}}\sin\theta\,\mathrm{d}\varphi,
\end{align}
which satisfy:
\begin{align}
	e^{(a)}=e^a_\mu \mathrm{d}x^\mu.
\end{align}
By insertion of (\ref{Kerr metric}), (\ref{inverse Kerr metric}) and (\ref{tetrad and inverse tetrad}) into the equation (\ref{spin connection}) we get nonvanishing components of the spin connection (see Appendix \ref{Non-vanishing spin connection components}).
\subsection{Non-commutative geometry in Kerr spacetime}\label{Non-commutative geometry in Kerr spacetime}
We now consider the non-commutative version of Kerr spacetime. First, since the spacetime is stationary and axisymmetric, the metric is independent of 
$t$ and $\varphi$ and depends only on $r$ and $\theta$. Therefore, the only 
nonvanishing components of the Poisson bivector $\theta^{\mu\nu}$ are 
$\theta^{23}$ and $\theta^{32}$, satisfying $\theta^{23}=-\theta^{32}.$

By inserting (\ref{Kerr metric}), (\ref{inverse Kerr metric}), (\ref{tetrad and inverse tetrad}) and the results of spin connection (Appendix \ref{Non-vanishing spin connection components}) into the deformed tetrad expression (\ref{first-order component of the deformed tetrad}), the non-vanishing components can be derived (To distinguish between different types of indices, we adopt the convention $a = 0,1,2,3,\quad\mu = t,r,\theta,\varphi$)
\begin{equation}
	\begin{split}
		\hat{e}^{0(1)}_{t 5}=&\frac{a \theta_{23} M}{8 \sqrt{\Delta} A^{3/2} \Sigma^{5/2}} 
		\bigg[ A \Big( \Sigma \big( 5 \sin(\theta) \Delta \Sigma_{,r} 
		+ 4 r \cos(\theta) \Sigma_{,\theta}\big) - 2 r \sin(\theta) \big( \Delta (\Sigma_{,r})^2 
		+ (\Sigma_{,\theta})^2 \big) \Big) \\&- 3 r \sin(\theta) \Sigma \big( \Delta A_{,r} \Sigma_{,r} 
		+ A_{,\theta} \Sigma_{,\theta} \big) \bigg]
	\end{split},
\end{equation}
\\
\begin{equation}
	\begin{split}
		\hat{e}^{0(1)}_{\varphi 5}=&\frac{\theta_{23}}{8 \sqrt{\Delta} \sqrt{A} \Sigma^{5/2}}
		\bigg[ A(r,\theta) \Big( \sin(\theta) \big( \Delta (\Sigma_{,r})^2
		+ (\Sigma_{,\theta})^2 \big) - 2 \cos(\theta) \Sigma \Sigma_{,\theta} \Big) - \sin(\theta) \Sigma \big( \Delta A_{,r} \Sigma_{,r}\\
		&+ A_{,\theta} \Sigma_{,\theta} \big) \bigg]
	\end{split},
\end{equation}
\\
\begin{align}
\hat{e}^{1(1)}_{r 5}=\frac{a \theta_{23} M \sin (\theta ) \left(\Delta \left(r A_{,r}-A\right) \Sigma _{,r}+r A_{,\theta}\Sigma_{,\theta}\right)}{8 \Delta ^{3/2} A\Sigma ^{3/2}},
\end{align}
\\
\begin{align}
	\hat{e}^{1(1)}_{\theta 5}=\frac{a \theta _{23} M \sin (\theta ) \left(-r A_{,r}\Sigma
		_{,\theta}+r A_{,\theta}\Sigma _{,r}+A
		\Sigma _{,\theta}\right)}{4 \sqrt{\Delta} A \Sigma^{3/2}},
\end{align}
\\
\begin{equation}
	\begin{split}
		\hat{e}^{2(1)}_{r 5}=&\frac{a \theta_{23} M \sin(\theta)}{4 \Delta^2 A \Sigma^{3/2}} \bigg[ r \Delta_{,r} A_{,\theta}\Sigma- \Delta \Big( -r A_{,r} \Sigma_{,\theta} + r A_{,\theta} \Sigma_{,r} + A\Sigma_{,\theta}\Big) \bigg]
	\end{split},
\end{equation}
\\
\begin{equation}
	\begin{split}
		\hat{e}^{2(1)}_{\theta 5}=\frac{a \theta _{23} M \sin (\theta ) \left(\Delta \left(r A_{,r}-A\right) \Sigma _{,r}+r A_{,\theta} \Sigma_{,\theta}\right)}{8 \Delta A \Sigma^{3/2}}
	\end{split},
\end{equation}
\\
\begin{equation}
	\begin{split}
		\hat{e}^{3(1)}_{t 5}=&\frac{\theta_{23}}{8 \Delta A^{3/2} \Sigma^{5/2}} \bigg[ \Delta \Big( A_{,r} \Sigma_{,r} \big( \Delta \Sigma^2 + 2 a^2 M^2 r^2 \sin^2(\theta) \big) - A \big( 2 a^2 M^2 r \sin^2(\theta) \Sigma_{,r} \\
		&+ \Delta_{,r} \Sigma^2 \Sigma_{,r} + \Sigma \big( \Delta (\Sigma_{,r})^2 + (\Sigma_{,\theta})^2 \big) \big) \Big) + A_{,\theta} \Sigma_{,\theta}\big( \Delta \Sigma^2 + 2 a^2 M^2 r^2 \sin^2(\theta) \big) \bigg]
	\end{split},
\end{equation}
\\
\begin{align}
	\hat{e}^{3(1)}_{\varphi 5}=-\frac{a \theta _{23} M \sin ^2(\theta ) \left(\Delta \left(r A_{,r}-A\right) \Sigma_{,r}+r A_{,\theta} \Sigma_{,\theta}\right)}{8 \Delta \sqrt{A} \Sigma^{5/2}},
\end{align}
where the notation $\Delta_{,r}$ means the first-order derivative of $\Delta$ with respect to $r$, $A_{,r}$ and $A_{,\theta}$ are the first-order partial derivative of $A$ with respect to $r$ and $\theta$, respectively; $\Sigma_{,r}$ and $\Sigma_{,\theta}$ are the first-order partial derivative of $\Sigma$ with respect to $r$ and $\theta$, respectively. From the results, it is obvious that when the angular momentum of the Kerr black hole vanishes, the only potentially non-vanishing components of the first-order deformed tetrad are $\hat{e}^{0(1)}_{\varphi 5}$ and $\hat{e}^{3(1)}_{t5}$. 

Gravity formulated in terms of the $GL(2,\mathbb{C})$ group can be regarded as a gauge theory. In the non-commutative extension, the original classical Kerr metric is, in general, not preserved under the deformed gauge structure. Therefore, the classical metric tensor $g_{\mu\nu}$ needs to be extended to a new deformed metric tensor with components $\hat{g}_{\mu\nu}$ that is compatible with the $GL(2,\mathbb{C})$ gauge formulation \cite{Stern2009}
\begin{align}\label{deformed metric}
	\hat{g}_{\mu\nu}=g_{\mu\nu}-\eta_{ab}\hat{e}^a_{\mu5}\hat{e}^b_{\nu5}.
\end{align}
The complete expressions of every non-vanishing components of the deformed Kerr metric are:
	\begin{align}\label{deformed gtt}
	\hat{g}_{tt}\simeq&
	-\frac{(\theta_{23})^2}{64\Delta^2A^3\Sigma^5}
	\Bigg[
	\Delta
	\Bigg(
	A_{,r}\Sigma_{,r}
	\left(
	\Delta \Sigma^2
	+2a^2M^2r^2\sin^2\theta
	\right)-
	A
	\Bigg(
	\Sigma_{,r}
	\left(
	\Delta_{,r}\Sigma^2
	+2a^2M^2r\sin^2\theta
	\right)
	\nonumber\\
	&
	+\Delta\Sigma
	(\Sigma_{,r})^2
	+\Sigma
	(\Sigma_{,\theta})^2
	\Bigg)
	\Bigg)+
	A_{,\theta}
	\Sigma_{,\theta}
	\left(
	\Delta \Sigma^2
	+2a^2M^2r^2\sin^2\theta
	\right)
	\Bigg]^2+
	\frac{a^2(\theta_{23})^2M^2}
	{64\Delta A^3\Sigma^5}
	\Bigg[
	\sin\theta\,\Delta\nonumber\\
	&\times\left(
	3rA_{,r}
	-5A
	\right)
	\Sigma
	\Sigma_{,r}+
	r\Sigma_{,\theta}
	\Bigg(
	3\sin\theta\,
	A_{,\theta}
	\Sigma
	+
	A
	\left(
	2\sin\theta\,
	\Sigma_{,\theta}
	-4\cos\theta\,
	\Sigma
	\right)
	\Bigg)+
	2r\sin\theta\,
	\Delta
	A
	(\Sigma_{,r})^2
	\Bigg]^2
	\nonumber\\[1ex]
	&+\frac{2Mr}{\Sigma}-1,
\end{align}

\begin{align}\label{deformed gtvarphi}
	\hat{g}_{t\varphi}=\hat{g}_{\varphi t}
	\simeq&
	\frac{aM}{64\Sigma^5}
	\Bigg[
	\frac{(\theta_{23})^2\sin^2\theta}
	{\Delta^2A^2}
	\Bigg(
	\Delta
	\Bigl(
	rA_{,r}-A
	\Bigr)
	\Sigma_{,r}
	+rA_{,\theta}
	\Sigma_{,\theta}
	\Bigg)
	\Bigg(
	\Delta
	\Bigg[
	A_{,r}
	\Sigma_{,r}
	\left(
	\Delta\Sigma^2
	+2a^2M^2r^2\sin^2\theta
	\right)
	\nonumber\\
	&-A
	\Bigg(
	\Sigma_{,r}
	\left(
	\Delta_{,r}\Sigma^2
	+2a^2M^2r\sin^2\theta
	\right)
	+\Delta\Sigma
	(\Sigma_{,r})^{2}
	+\Sigma
	(\Sigma_{,\theta})^{2}
	\Bigg)
	\Bigg]
	+
	A_{,\theta}
	\Sigma_{,\theta}\nonumber\\
	&\times\left(
	\Delta\Sigma^2
	+2a^2M^2r^2\sin^2\theta
	\right)
	\Bigg)+
	\frac{(\theta_{23})^2}
	{\Delta A^2}
	\Bigg(
	\sin\theta\,\Delta
	\left(
	5A-3rA_{.r}
	\right)
	\Sigma
	\Sigma_{,r}
	+r\Sigma_{,\theta}\nonumber\\
	&\times\Big[
	A
	\left(
	4\cos\theta\,\Sigma
	-2\sin\theta\,\Sigma_{,\theta}
	\right)
	-3\sin\theta\,
	A_{,\theta}
	\Sigma
	\Big]
	-2r\sin\theta\,
	\Delta A
	(\Sigma_{,r})^{2}
	\Bigg)
	\nonumber\\
	&\times\Bigg(
	A\Big[
	\sin\theta
	\left(
	\Delta(\Sigma_{,r})^{2}
	+(\Sigma_{,\theta})^{2}
	\right)
	-2\cos\theta\,
	\Sigma\Sigma_{,\theta}
	\Big]
	-\sin\theta\,
	\Sigma
	\left(
	\Delta A_{,r}
	\Sigma_{,r}
	+A_{,\theta}
	\Sigma_{,\theta}
	\right)
	\Bigg)
	\nonumber\\[1ex]
	&-128r\sin^2\theta\,
	\Sigma^4
	\Bigg],
\end{align}
\begin{align}\label{deformed grr}
	\hat{g}_{rr}
	\simeq&-\frac{\Sigma}{\Delta}
	+\frac{a^2M^2(\theta_{23})^2\sin^2\theta}
	{64\,\Delta^4A^2\Sigma^3}
	\Bigg[
	\Delta
	\left(
	rA_{,\theta}\Sigma_{,r}
	+\Delta
	\bigl(
	-A+rA_{t,r}
	\bigr)
	\Sigma_{,r}
	\right)^2\nonumber\\
	&+4
	\left(
	r\Sigma\Delta_{,r}
	\Bigl[
	rA_{,\theta}
	+\Delta \Sigma_{,\theta}
	\bigl(
	-A+rA_{,r}
	\bigr)
	-rA_{,\theta}\Sigma_{,r}
	\Bigr]
	\right)^2
	\Bigg],
\end{align}

\begin{align}\label{deformed grtheta}
	\hat{g}_{r\theta}=\hat{g}_{\theta r}\simeq-\frac{a^2 \theta _{23}^2 M^2 r \sin ^2(\theta ) \Delta ' A_{,\theta} \left(\Delta  (r A_{,r}-A) \Sigma _{,r}+r A_{,\theta} \Sigma _{,\theta}\right)}{32
		\Delta ^3 A^2 \Sigma^2},
\end{align}

\begin{align}\label{deformed gthetatheta}
	\hat{g}_{\theta \theta}\simeq&-\frac{\frac{4 a^2 (\theta _{23})^2 M^2 \sin ^2(\theta ) \left(\left(A-r A_{,r}\right) \Sigma _{,\theta}+r A_{,\theta} \Sigma _{,r}\right)^2}{\Delta
			A^2}+\frac{a^2 (\theta _{23})^2 M^2 \sin ^2(\theta ) \left(\Delta  \left(r A_{,r}-A\right) \Sigma _{,r}+r A_{,\theta}\Sigma_{,\theta}\right)^2}{\Delta ^2 A^2}-64 \Sigma ^4}{64 \Sigma^3},
\end{align}

\begin{align}\label{deformed gvarphivarphi}
	\hat{g}_{\varphi\varphi}
	\simeq&
	\frac{1}
	{64\Delta^2A\Sigma^5}
	\Bigg[
	-a^2M^2(\theta_{23})^2\sin^4\theta
	\Bigg(
	\Delta
	\Bigl(
	rA_{,r}-A
	\Bigr)
	\Sigma_{,r}
	+rA_{,\theta}
	\Sigma_{,\theta}
	\Bigg)^2
	\nonumber\\[1ex]
	&+
	64\sin^2\theta\,
	\Delta^2
	A
	\Sigma^4
	\Bigg[
	\left(a^2+r^2\right)
	\Sigma
	+2a^2Mr\sin^2\theta
	\Bigg]
	+
	(\theta_{23})^2\Delta\nonumber\\
	&\times\Bigg[
	\sin\theta\,
	\Sigma
	\Bigl(
	\Delta
	A_{,r}
	\Sigma_{,r}
	+
	A_{,\theta}
	\Sigma_{,\theta}
	\Bigr)
	+
	A
	\Bigl(
	2\cos\theta\,
	\Sigma
	\Sigma_{,\theta}
	-\sin\theta
	\bigl(
	\Delta(r)
	(\Sigma_{,r})^{2}
	+(\Sigma_{,\theta})^{2}
	\bigr)
	\Bigr)
	\Bigg]^2
	\Bigg].
\end{align}
Obviously, the second term in the deformed metric is quadratic in $\theta_{23}$  and can be regarded as a perturbative correction. It reduces to the standard metric tensor $g_{\mu\nu}$ when $\hat{e}^a_{\mu5}\to0$. Therefore, the corresponding inverse metric is given by
\begin{align}\label{inverse deformed metric}
	\hat{g}^{\mu\nu}\simeq g^{\mu\nu}+\eta_{ab}g^{\mu \rho}g^{\nu \sigma}\hat{e}^a_{\rho5}\hat{e}^b_{\sigma5},
\end{align}
when we retain the perturbative expansion up to first-order in $(\theta_{23})^2$.

 It is obvious that the deformed metric remains symmetric $\hat{g}_{\mu\nu}=\hat{g}_{\nu\mu}$. The presence of non-commutative effects gives rise to additional nonvanishing components of the metric $\hat{g}_{r\theta}$. Although the new metric contains non-commutative corrections, it still preserves the stationary and axisymmetric properties of the original spacetime.  In addition to the Kerr black hole, we also extend the method developed above to the Plebański–Demiański black hole, with the corresponding results presented in Section \ref{Plebanski-Demianski Black hole}.

\subsection{Horizon Structure and Thermodynamic Properties of Kerr black holes}
\subsubsection{Classical Kerr black hole}
The spacetime metric determines the geometric properties of a black hole and, 
in particular, determines the location of its event horizon.  The horizon can be seen as a hypersurface satisfying $F(x^\mu)=0$. The normal vector $n_\mu=\partial_\mu F(x^\mu)$ should be a null vector
\begin{align}\label{null vector condition}
	n_\mu n^\mu=0.
\end{align}
For classical Kerr metric in Boyer-Lindquist coordinates, the hypersurface is usually a constant surface $r=r_\mathrm{H}$. Therefore, the hypersurface is $F(x^\mu)=r-r_\mathrm{H}=0$ and the null vector condition (\ref{null vector condition}) becomes
\begin{align}\label{grr}
	g^{rr}=\frac{\Delta}{\Sigma}=0\quad (\mathrm{or \, equivalently \, } g_{rr}=\frac{\Sigma}{\Delta}\rightarrow\infty).
\end{align}
Therefore, the horizon radii $r_{\pm}$ can be obtained from $\Delta(r)=0$, whose corresponding solutions are
\begin{align}
	 r_{\pm}=M\pm\sqrt{M^2-a^2},
\end{align}
where $r_{+}$ denotes the outer event horizon and $r_{-}$ the inner Cauchy horizon. 

 However, the condition $g_{rr}=\infty$ is only confirmed in Boyer-Lindquist coordinates, and what really matters are the Killing conditions. The Killing vectors for Kerr spacetime are $\xi=\partial_t$ and $\psi=\partial_\varphi$, which are the basis vectors of the Killing horizon. Any vector of the Killing horizon can be expressed as: $\chi=\partial_t+\Omega_{\mathrm{H}}\partial_\varphi$, which must be a null vector at the horizon:
\begin{align}\label{chi null vector conditions}
	\left.\chi^2\right |_{r_\mathrm{H}}=\left.g_{tt}+2\Omega_{\mathrm{H}} g_{t\varphi}+\Omega_{\mathrm{H}}^2g_{\varphi\varphi}\right |_{r_{\mathrm{H}}}=0,
\end{align}
where $\Omega_{\mathrm{H}}$ denotes the angular velocity of the Kerr black hole horizon with respect to a stationary observer at infinity. Additionally, on a Killing horizon, $\chi$ is normal to the horizon which generates the null generators of the horizon. The axial Killing vector 
$\psi=\partial_{\varphi}$ is tangent to a spatial cross-section of the horizon. Therefore, they are orthogonal on the horizon, $\chi\cdot\psi=0,$ or equivalently,
$\left.g_{\mu\nu}\chi^\mu\psi^\nu \right |_{r_{\mathrm{H}}}=0.$ Substituting the horizon-generating Killing vector we obtain
\begin{align}\label{orthogonal conditions}
	\left.(g_{\varphi\varphi}\Omega_{\mathrm{H}}+{g_{t\varphi}})\right |_{r_{\mathrm{H}}}=0.
\end{align}
By solving the equations (\ref{chi null vector conditions}) and (\ref{orthogonal conditions}), we get:
\begin{align}\label{condition}
	\left.(g_{t\varphi}^2-g_{tt} g_{\varphi \varphi})\right |_{r_\mathrm{H}}=0,
\end{align}
which also gives the horizon radii condition $r=r_\mathrm{H}=r_{\pm}$. Therefore, the angular velocity of a Kerr black hole can be obtained
\begin{align}\label{classical angular velocity}
	\Omega_{\mathrm{H}}=-\left.\frac{g_{t\varphi}}{g_{\varphi\varphi}}\right |_{r_{\mathrm{H}}}=\frac{a}{2Mr_\mathrm{H}}.
\end{align}
In the following analysis, we only focus on the outer Killing horizon, since it 
coincides with the event horizon and determines the thermodynamic properties 
relevant to an observer in the exterior region, including the Hawking 
temperature, entropy, and horizon angular velocity. The surface gravity $\kappa$ can be defined as
\begin{align}
	\kappa&=\left.\frac{\partial_r (\sqrt{-\chi^2})}{\sqrt{g_{rr}}}\right |_{r=r_+}=\frac{(r_+-r_-)}{2(r_+^2+a^2)}\nonumber\\&=\frac{\sqrt{M^2-a^2}}{2Ma^2(M+\sqrt{M^2-a^2})}.
\end{align}
The Hawking temperature is
\begin{align}\label{classical Hawking temparature}
	T_{\mathrm{H}}=\frac{\kappa}{2\pi}=\frac{\sqrt{M^2-a^2}}{4\pi Ma^2(M+\sqrt{M^2-a^2})}.
\end{align}
The horizon area is given by
\begin{align}\label{classical horizon area}
	A=\int_{0}^{\pi}\mathrm{d}\theta\int_{0}^{2\pi}\mathrm{d}\varphi\left.\sqrt{g_{\varphi\varphi}g_{\theta\theta}-g_{\theta\varphi}^2}\right |_{r=r_{+}}=4\pi(r_+^2+a^2).
\end{align}
and the Bekenstein--Hawking entropy
\begin{align}\label{classical entropy}
	S=\frac{1}{4}A=\pi(r_+^2+a^2).
\end{align}

\subsubsection{Non-commutative Kerr black hole}
In section \ref{Non-commutative geometry in Kerr spacetime}, we discuss the non-commutative geometry in Kerr spacetime, and we give a new deformed metric (\ref{deformed metric}) and inverse metric (\ref{inverse deformed metric}). Accordingly, the location of the black hole horizon and its thermodynamic properties may also be modified, which deserves further investigation. The symmetry does not change, hence the Killing vector on the Killing horizon is still $\hat{\chi}=\partial_t+\hat{\Omega}_{\mathrm{H}}\partial_{\varphi}$ where $\hat{\Omega}_{\mathrm{H}}$ is the angular velocity of the deformed Kerr black hole, which satisfies the null vector conditions
\begin{align}\label{null vector conditions}
	\left.\hat{\chi}^2\right |_{r=\hat{r}_\mathrm{H}}=\hat{g}_{tt}+2\hat{\Omega}_{\mathrm{H}} \hat{g}_{t\varphi}+\hat{\Omega}_{\mathrm{H}}^2\hat{g}_{\varphi\varphi}=0+\mathcal{O}((\theta_{23})^4),
\end{align}
and the orthogonal condition $ \hat{g}_{\mu \nu}\chi^\mu \psi^\nu |_{\hat{r}_\mathrm{H}}=0$. Similarly, the equation
\begin{align}\label{deformed condition}
	\left(\hat{g}^2_{t\varphi}-\hat{g}_{tt}\hat{g}_{\varphi \varphi}\right)|_{r=\hat{r}_\mathrm{H}}=0+\mathcal{O}((\theta_{23})^4)
\end{align}
should be confirmed. Solving the above equation perturbatively and retaining
terms up to second order in $\theta_{23}$, we obtain
the following two horizon radii:
\begin{align}\label{deformed radius}
\hat{r}_\mathrm{H}=	\begin{cases}
			\hat{r}_+\simeq r_++\delta r_+(\theta_{23})^2= M+\sqrt{M^2-a^2}+\frac{\sqrt{M^2-a^2} \left(2 M \left(\sqrt{M^2-a^2}-M\right)+a^2\right)}{8 a^4}(\theta_{23})^2,\\
		\hat{r}_-\simeq r_-+\delta r_-(\theta_{23})^2= M-\sqrt{M^2-a^2}+\frac{\sqrt{M^2-a^2} \left(2 M \left(\sqrt{M^2-a^2}+M\right)-a^2\right)}{8 a^4}(\theta_{23})^2,
	\end{cases}
\end{align}
which represent deforemd outer event horizon and inner Cauchy horizon of the deformed Kerr black hole. {\itshape This result is qualitatively consistent with the findings for the non-commutative Schwarzschild black hole in Ref.~\cite{Touati2022}, where non-commutative corrections were also found to increase the event-horizon radius compared with the classical case. In the present case, the leading correction to the Kerr horizon radii arises at second order in $\theta_{23}$.} 

Similarly, we only consider the deformed outer event horizon radius $\hat{r}_+$. Upon inserting $\hat{r}_+$ into $\hat{g}_{rr}$ (\ref{deformed grr}) (we take $\theta=\pi/2$ for example), we have 
\begin{align}\label{deofrmed grr}
	&\hat{g}_{rr}=-(\theta_{23})^{-2}\frac{4 \left(a^4 \left(\sqrt{M^2-a^2}+M\right)^2\right)}{ \left(\left(a^2-M^2\right)
		\left(2 M \sqrt{M^2-a^2}+a^2-2 M^2\right)\right)}\nonumber\\
		&+\frac{a^4[a^{6}-3 a^4 M^2-30 a^2 M^4+32
		M^6-(6 a^4 M+14 a^2 M^3-32 M^5 ) \sqrt{M^2-a^2}]}{16 M^2
		\left(M^2-a^2\right) \left(\sqrt{M^2-a^2}+M\right)^4 \left(-2 M \sqrt{M^2-a^2}-a^2+2
		M^2\right)}\nonumber\\
		&+(\theta_{23})^{2}\frac{a^2 \left(2 a^8-85 a^6 M^2+439 a^4 M^4-716 a^2 M^6+360 M^8\right)}{256 M^4 \left(M^2-a^2\right)
		\left(\sqrt{M^2-a^2}+M\right)^6}\nonumber\\
		&+(\theta_{23})^{2}\frac{a^2 \left(360 M^7
			-536 a^2 M^5 -20 a^6 M +216 a^4 M^3\right)\sqrt{M^2-a^2}}{256 M^4 \left(M^2-a^2\right)
			\left(\sqrt{M^2-a^2}+M\right)^6}+\mathcal{O}((\theta_{23})^4).
\end{align}
Since $\theta_{23}\to0$, $\hat{g}_{rr}\to \infty$, which agrees with the definition of the horizon radius (\ref{grr}) discussed in last subsection. It is worth noting that, although $\hat{g}_{rr}$ also diverges at $r=r_{+}$, equation~(\ref{deformed condition}) is not satisfied at this location. Therefore, $r_{+}$ can no longer be identified with the event horizon radius of the deformed Kerr black hole. 

 Correspondingly, the angular velocity at the outer event horizon of the deformed Kerr black hole is
\begin{align}
	\hat{\Omega}_{\mathrm{H}}&=\left. \frac{\hat{g}_{t\varphi}}{\hat{g}_{\varphi\varphi}}\right |_{r=\hat{r}_+}\nonumber\\
	&=\Omega_{\mathrm{H}}-\frac{3\left(a^2 M^2
		\left(\sqrt{M^2-a^2}-3 M\right)+4 (M^4-a^4) \left(M-\sqrt{M^2-a^2}\right)\right)}{64 a^5 M^3}(\theta_{23})^2+\mathcal{O}((\theta_{23})^4),
\end{align}
where $\Omega_\mathrm{H}$ is the classical angular velocity (\ref{classical angular velocity}). Following the procedure outlined in the previous section, we determine the deformed Killing vector $\hat{\chi}$ and the corresponding surface gravity $\hat{\kappa}$. Provided that the near-horizon limit can be defined, the deformed Hawking temperature takes the perturbative form
\begin{equation}\label{deformed Hawking temperature}
	\hat{T}_{\mathrm{H}}(\epsilon,\theta_{23})
	=\frac{\hat{\kappa}(\epsilon)}{2\pi}
	= T_{\mathrm{H}}+\tilde{f}(a,M;\epsilon)(\theta_{23})^2
	+\mathcal{O}((\theta_{23})^4),
\end{equation}
where $T_{\mathrm{H}}$ is the classical Hawking temperature
of the Kerr black hole (\ref{classical Hawking temparature}), and 
\begin{align}\label{f(a,M)}
	&\tilde{f}(a,M;\epsilon)=\frac{A(a,M)}{\epsilon}+B(a,M)\nonumber\\&=-\frac{1}{\epsilon}\ \frac{(M^2-a^2)}{64\pi M(M+\sqrt{M^2-a^2})^3}+\frac{\sqrt{M^2-a^2}\left[(6M^2-5a^2)\sqrt{M^2-a^2}-M(4M^2+15a^2)\right]}{128\pi M^3(M+\sqrt{M^2-a^2})^4}
\end{align}
characterizes the leading non-commutative correction. Here, $\epsilon$ is a small positive radial coordinate
displacement from the deformed outer horizon $\hat{r}_+$, defined by
\begin{equation}
	r=\hat{r}_++\epsilon.
\end{equation}
The near-horizon limit corresponds to $\epsilon\rightarrow 0^+$.
As can be seen from the above expression, the leading
non-commutative correction consists of two distinct
contributions: a divergent term $A(a,M)/\epsilon$ and
a finite term $B(a,M)$. Both coefficients depend on
the black hole mass $M$ and the rotation parameter $a$.

The new deformed horizon area is given by (see Appendix \ref{Explicit expressions for the deformed horizon area and entropy correction functions})
\begin{align}\label{deformed horizon area}
	\hat{A}(\epsilon,\theta_{23})&=\int_{0}^{\pi}\mathrm{d}\theta\int_{0}^{2\pi}\mathrm{d}\varphi\left.\sqrt{\hat{g}_{\varphi\varphi}\hat{g}_{\theta\theta}-\hat{g}_{\theta\varphi}^2}\right |_{r=\hat{r}_{+}}\nonumber\\
	&=A+ (\theta_{23})^2\int_{0}^{\pi}\left(\frac{1}{\epsilon} P(a,M,\theta)+Q(a,M,\theta)\right)\mathrm{d}\theta+\mathcal{O}((\theta_{23})^4),
\end{align}
together with deformed Bekenstein--Hawking entropy
\begin{align}\label{deformed Bekenstein-Hawking entropy}
	\hat{S}(\epsilon,\theta_{23})=\frac{\hat{A}(\epsilon,\theta_{23})}{4}=S+\frac{1}{4}(\theta_{23})^2\int_{0}^{\pi}\left(\frac{1}{\epsilon} P(a,M,\theta)+Q(a,M,\theta)\right)\mathrm{d}\theta+\mathcal{O}((\theta_{23})^4),
\end{align}
where $A$ and $S$ denote the classical horizon area (\ref{classical horizon area}) and Bekenstein--Hawking entropy (\ref{classical entropy}) of the Kerr black hole, respectively. The leading non-commutative corrections consist of
two distinct contributions characterized by the
functions $P(a,M,\theta)$ and $Q(a,M,\theta)$,
which depend on the black hole mass $M$, the rotation
parameter $a$, and the polar angle $\theta$.
The former is associated with a divergent contribution
proportional to $(\theta_{23})^2/\epsilon$, whereas
the latter represents the finite contribution at
the perturbative order considered here. Due to the complexity and length of  expressions of $P$ and $Q$, we were unable to obtain closed-form results for their integrals over the polar angle $\theta$.

Essentially, the above results show that {\itshape non-commutative effects modify the surface gravity, Hawking temperature, horizon area, and entropy of the Kerr black hole. Essentially, these modifications originate from the deformation of the geometric structure of spacetime, which in turn alters the thermodynamic properties of the black-hole system}. However, an important feature of the leading non-commutative corrections is the emergence of simple poles proportional to $(\theta_{23})^2/\epsilon$ in the near-horizon expansion. The appearance of these divergent terms raises a fundamental question concerning the validity of the perturbative expansion in the near-horizon limit. Their mathematical origin and physical implications will be examined in detail in the following subsections.

\subsubsection{Near-horizon divergence of the surface gravity and Hawking temperature}
\label{Near-horizon divergence of the surface gravity and Hawking temperature}

The origin of the divergence in Eq.~(\ref{deformed Hawking temperature})
can be understood from the near-horizon behaviour of the
functions $F\equiv-\hat{\chi}^2$ and $G\equiv1/\hat{g}_{rr}$,
whose explicit expressions are given in
Eqs.~(\ref{null vector conditions}) and (\ref{deofrmed grr}),
respectively. Expanding these functions about the deformed outer
horizon $\hat{r}_{\mathrm{+}}$ and retaining the
leading contributions in $\epsilon$ and $\theta_{23}$, we obtain
\begin{align}
	F &\simeq f_0\epsilon,\\
	G &\simeq g_0\epsilon+g_1(\theta_{23})^2,
\end{align}
where $f_0$ and $g_0$ are the coefficients of the linear
terms in $\epsilon$ in the commutative limit, while $g_1$
represents the leading non-commutative contribution to $G$
evaluated at $\hat{r}_{\mathrm{+}}$. The non-vanishing value
of $g_1$ reflects the discrepancy between the radial zeros
of $F$ and $G$ induced by the non-commutative deformation.

Consequently, the near-horizon expression for the surface
gravity becomes
\begin{align}
	\hat{\kappa}(\epsilon,\theta_{23})
	&=\left.
	\frac{\partial_r\sqrt{-\hat{\chi}^2}}
	{\sqrt{\hat{g}_{rr}}}
	\right|_{r=\hat{r}_{+}+\epsilon}
	\nonumber\\
	&=(\partial_\epsilon\sqrt{F})\sqrt{G}
	\nonumber\\
	&\simeq\frac{1}{2}\sqrt{f_0g_0}
	\sqrt{1+\frac{g_1(\theta_{23})^2}{g_0\epsilon}}.
\end{align}
Expanding this expression up to second order in
$\theta_{23}$ yields
\begin{equation}
	\hat{\kappa}(\epsilon,\theta_{23})
	\simeq\frac{1}{2}\sqrt{f_0g_0}
	\left(
	1+\frac{g_1(\theta_{23})^2}{2g_0\epsilon}
	\right).
\end{equation}
The validity of this expansion requires
\begin{equation}
	\frac{(\theta_{23})^2}{\epsilon}
\longrightarrow0,
\end{equation}
which is inevitably violated as $\epsilon\to0^+$
at a fixed nonzero value of $\theta_{23}$.

Geometrically, the appearance of the simple pole originates
from the mismatch between the radial zeros of $F$ and $G$.
While these two functions vanish at the same horizon in
the commutative Kerr spacetime, their radial zeros are
shifted differently by the non-commutative deformation
at the perturbative order considered here.

As a consequence, the commutative and near-horizon limits
of the second-order perturbative expression are not
interchangeable. For the negative pole coefficient
obtained above, we formally have
\begin{align}
	\lim_{\theta_{23}\rightarrow0}
	\lim_{\epsilon\rightarrow0^+}
	\hat{T}_{\mathrm{H}}(\epsilon,\theta_{23})
	&=-\infty,\\
	\lim_{\epsilon\rightarrow0^+}
	\lim_{\theta_{23}\rightarrow0}
	\hat{T}_{\mathrm{H}}(\epsilon,\theta_{23})
	&=T_{\mathrm{H}}.
\end{align}
The former diverges,
whereas the latter recovers the classical Hawking temperature. At a fixed radial displacement from the horizon, the
non-commutative correction vanishes smoothly in the
commutative limit. In the immediate vicinity of the horizon,
however, the inverse dependence on $\epsilon$ enhances
the correction, even for arbitrarily small nonzero values
of $\theta_{23}$. This non-uniform behaviour signals a breakdown of the
perturbative expansion near the horizon rather than
necessarily a physical divergence of the Hawking
temperature itself.

\subsubsection{Near-horizon divergence of the deformed horizon area and entropy}

A similar singular behaviour can be identified in the
non-commutative corrections to the horizon area (\ref{deformed horizon area}) and entropy (\ref{deformed Bekenstein-Hawking entropy}). According to Eqs.~(\ref{deformed gthetatheta}) and
(\ref{deformed gvarphivarphi}), the relevant components
of the deformed Kerr metric can be expressed as
\begin{align}
	\hat{g}_{\theta\theta}
	&\simeq g_{\theta\theta}
	+(\theta_{23})^2
	\left(
	\frac{h_1(r,\theta)}{\Delta}+h_2(r,\theta)
	\right),\\
	\hat{g}_{\varphi\varphi}
	&\simeq g_{\varphi\varphi}
	+(\theta_{23})^2
	\left(
	\frac{h_3(r,\theta)}{\Delta}+h_4(r,\theta)
	\right).
\end{align}
Retaining terms up to second order in $\theta_{23}$,
and noting that $\hat{g}_{\varphi\theta}^2$ does not
contribute at this order, the area integrand takes the form
\begin{align}
	&\sqrt{
		\hat{g}_{\varphi\varphi}\hat{g}_{\theta\theta}
		-\hat{g}_{\varphi\theta}^2}\simeq
	\sqrt{\vphantom{\bigg(}
		g_{\varphi\varphi}g_{\theta\theta}}
	\sqrt{
		1+(\theta_{23})^2
		\left[
		\frac{1}{\Delta}
		\left(
		\frac{h_1(r,\theta)}{g_{\theta\theta}}
		+\frac{h_3(r,\theta)}{g_{\varphi\varphi}}
		\right)
		+
		\left(
		\frac{h_2(r,\theta)}{g_{\theta\theta}}
		+\frac{h_4(r,\theta)}{g_{\varphi\varphi}}
		\right)
		\right]}.
	\label{sqrt}
\end{align}
Here, $h_i(r,\theta)$ ($i=1,2,3,4$) are functions
independent of $\theta_{23}$ and regular at the classical
outer horizon. The functions $h_1$ and $h_3$ characterize
the potentially singular contributions associated with
$\Delta^{-1}$, whereas $h_2$ and $h_4$ describe the
regular contributions. For convenience, we rewrite the above expression as
\begin{equation}
	\hat{f}(r,\theta)
	\simeq f_0(r,\theta)
	\sqrt{
		1+(\theta_{23})^2
		\left(
		\frac{H_1(r,\theta)}{\Delta}+H_2(r,\theta)
		\right)},
\end{equation}
where $f_0(r,\theta)=\sqrt{g_{\varphi\varphi}g_{\theta\theta}}$
denotes the classical area integrand,
$H_1(r,\theta)\equiv
	{h_1(r,\theta)}/{g_{\theta\theta}}
	+{h_3(r,\theta)}/{g_{\varphi\varphi}}$ and
	$H_2(r,\theta)\equiv
	{h_2(r,\theta)}/{g_{\theta\theta}}
	+{h_4(r,\theta)}/{g_{\varphi\varphi}}$
characterize the potentially singular and regular
contributions to the non-commutative correction,
respectively.

By introducing the near-horizon coordinate
$r=\hat{r}_++\epsilon
=r_++(\theta_{23})^2\delta r_++\epsilon$,
and expanding with respect to $\theta_{23}$ at fixed
nonzero $\epsilon$, we obtain
\begin{align}
	\hat{f}(\hat{r}_++\epsilon,\theta)
	&=f_0(r_++\epsilon,\theta)
	+(\theta_{23})^2\delta r_+
	\partial_r f_0(r_++\epsilon,\theta)
	\nonumber\\
	&\quad+
	\frac{(\theta_{23})^2}{2}
	f_0(r_++\epsilon,\theta)
	\left(
	\frac{H_1(r_++\epsilon,\theta)}
	{\left.\Delta\right|_{r=r_++\epsilon}}
	+H_2(r_++\epsilon,\theta)
	\right)+\mathcal{O}((\theta_{23})^4).
	\label{eq:near_horizon_area_expansion}
\end{align}
Assuming that $f_0$, $\partial_r f_0$, $H_1$ and $H_2$
remain regular in the radial direction at the classical
outer horizon, the singular behaviour originates exclusively
from the inverse of $\Delta$. For a non-extremal Kerr
black hole, one has
\begin{align}
	\left.\frac{1}{\Delta}\right|_{r=r_++\epsilon}
	&=\frac{1}{
		(r_++\epsilon)^2-2M(r_++\epsilon)+a^2}
	\nonumber\\
	&=\frac{1}{(r_+-r_-+\epsilon)\epsilon}
	\nonumber\\
	&\simeq\frac{1}{(r_+-r_-)\epsilon}.
\end{align}
Consequently, the leading near-horizon behaviour of
the second-order area integrand is given by
\begin{equation}
	\hat{f}^{(2)}(\hat{r}_++\epsilon,\theta)
	\simeq f_0(r_+,\theta)
	+\frac{f_0(r_+,\theta)H_1(r_+,\theta)}
	{2(r_+-r_-)}
	\frac{(\theta_{23})^2}{\epsilon}.
\end{equation}
The simple pole therefore originates from the first-order
zero of $\Delta$ at the classical outer horizon. Provided
that its coefficient does not vanish, the second-order
area integrand formally diverges as $\epsilon\to0^+$
at fixed nonzero $\theta_{23}$.

To verify whether this singular contribution survives
angular integration, we numerically evaluate the integral
of the pole coefficient $P(a,M,\theta)$ defined in
(\ref{deformed horizon area}). Taking $a=1/2$ and $M=5/8$ for example, we obtain
\begin{equation}
	\int_0^\pi P(a,M,\theta)\,\mathrm{d}\theta
	\simeq 0.02305077>0.
\end{equation}
This confirms that, for this choice of parameters,
the simple pole cannot be eliminated by angular
integration and therefore persists in both the
deformed horizon area and entropy.

As in the case of the deformed Hawking temperature
discussed in subsection
\ref{Near-horizon divergence of the surface gravity and Hawking temperature},
the commutative and near-horizon limits are not
interchangeable:
\begin{align}
	\lim_{\theta_{23}\rightarrow0}
	\lim_{\epsilon\rightarrow0^+}
	\left|
	\hat{f}^{(2)}(\hat{r}_++\epsilon,\theta)
	\right|
	&=+\infty,\\
	\lim_{\epsilon\rightarrow0^+}
	\lim_{\theta_{23}\rightarrow0}
	\hat{f}^{(2)}(\hat{r}_++\epsilon,\theta)
	&=f_0(r_+,\theta),
\end{align}
where the first relation holds for a non-vanishing
pole coefficient. The former limit diverges, whereas the latter
recovers the classical Kerr horizon area and the
corresponding Bekenstein--Hawking entropy.

\subsubsection{A possible resolution of the near-horizon divergence}

From the perspective of theoretical consistency,
non-commutative geometry is expected to reduce
smoothly to its classical commutative counterpart,
both in the vicinity of the horizon and far away
from it. However, the previous analysis reveals
that the second-order corrections to the surface
gravity, Hawking temperature, horizon area and entropy
share a common singular factor ${(\theta_{23})^2}/{\epsilon}$, which prevents a path-independent recovery of the
classical results.

To address this issue, we consider a simultaneous
commutative and near-horizon limit by controlling
the relative rates at which $\epsilon$ and
$\theta_{23}$ approach zero. In particular, we require
\begin{equation}
	\lim_{\substack{\theta_{23}\to0\\
			\epsilon\to0^+}}
	\frac{(\theta_{23})^2}{\epsilon}=0,
	\label{condition for commutative limit}
\end{equation}
along the chosen limiting path. This condition can
be satisfied by introducing the relation
\begin{equation}
	\epsilon=C|\theta_{23}|^\alpha,
	\qquad 0<\alpha<2,
	\label{relation between epsilon and theta}
\end{equation}
where $C$ is a positive constant with the appropriate
physical dimensions. It immediately follows that
\begin{equation}
	\frac{(\theta_{23})^2}{\epsilon}
	=\frac{1}{C}|\theta_{23}|^{2-\alpha}
	\longrightarrow0
	\qquad \text{as}\qquad \theta_{23}\to0.
\end{equation}
Thus, the leading singular contributions vanish
in the simultaneous limit.

Along this limiting path, the classical thermodynamic 
quantities can be recovered as
\begin{align}
	&\lim_{\theta_{23}\rightarrow0^+}
	\lim_{\epsilon\rightarrow C(\theta_{23})^\alpha}
	\left\{
	\hat{\kappa}(\epsilon,\theta_{23}),\hat{T}_{\mathrm{H}}(\epsilon,\theta_{23}),\hat{A}(\epsilon,\theta_{23}),\hat{S}(\epsilon,\theta_{23})
	\right\}
	\nonumber\\
	=&\lim_{\epsilon\rightarrow0^+}
	\lim_{\theta_{23}\rightarrow(\epsilon/C)^{1/\alpha}}
	\left\{
	\hat{\kappa}(\epsilon,\theta_{23}),\hat{T}_{\mathrm{H}}(\epsilon,\theta_{23}),\hat{A}(\epsilon,\theta_{23}),\hat{S}(\epsilon,\theta_{23})
	\right\}
	\nonumber\\
	=&\left\{\kappa,T_{\mathrm{H}},A,S\right\}.
\end{align}
Therefore, by appropriately correlating the
commutative and near-horizon limits, the classical
Kerr thermodynamic quantities can be consistently
recovered within the second-order perturbative
approximation.

It should be emphasized that this prescription
does not eliminate the divergence at a fixed
nonzero value of $\theta_{23}$. Rather, it identifies
a class of limiting paths along which the leading
singular corrections vanish and the classical
results are recovered. A complete resolution of
the near-horizon divergence may require a more
general treatment beyond the ordinary perturbative
expansion.

\subsection{Energy extraction from the Kerr black hole}
A particle falling toward the black hole from infinity enters the ergosphere outside the event horizon and splits into two particles. One of them extracts rotational energy from the black hole and escapes to infinity, while the other, carrying negative energy, falls into the black hole. The process is usually called the Penrose process, first proposed by Roger Penrose \cite{Penrose1969,PenroseFloyd1971}.
\subsubsection{The classical Penrose process and the energy extraction rate}
We first reproduce the Penrose process. We assume there is particle 1 with parameters $\{E_1,L_1,p_1,\mu_1\}$, particle 2 with $\{ E_2,L_2,p_2,\mu_2\}$, particle 3 with $\{ E_3,L_3,p_3,\mu_3 \}$, where $E$ is the energy per unit mass, $L$ is the angular momentum per unit mass, $p$ is the momentum, $\mu$ is the mass. Particle 1 falls from infinity into the ergoregion of the black hole and subsequently splits into two particles: particle 2 falls into the black hole, while particle 3 extracts part of the black hole's energy and escapes to infinity.

The conservation equations require
\begin{align}
	&\mu_1 E_1=\mu_2E_2+\mu_3E_3,\\
	&\mu_1L_1=\mu_2L_2+\mu_3L_3,\\
	&p_1=p_2+p_3,
\end{align}
and are always confirmed. The four-velocity for the particles is
\begin{align}
	u^\mu_1=f(1,0,0,\Omega_1),\\
	u^\mu_2=f(1,0,0,\Omega_+),\\
	u^\mu_3=f(1,0,0,\Omega_-),
\end{align}
where $f=\frac{1}{\sqrt{1-\frac{v^2}{c^2}}}$ is the Lorentz factor, $v$ is the four-velocity, and $\Omega_1$ is the angular velocity for particle 1, and $\Omega_\pm$ are the angular velocity for particle 2 and particle 3, respectively.  For every particle, they satisfy the velocity relation
\begin{equation}
	u^\mu u_\mu=-1.
\end{equation}
Equivalently, it can be expressed as
\begin{equation}
	f^2(g_{tt}+2\Omega g_{t\varphi}+\Omega^2 g_{\varphi \varphi})=-1,
\end{equation}
which implies that
\begin{equation}\label{f}
	f=\frac{1}{\sqrt{-(g_{tt}+2\Omega g_{t\varphi}+\Omega^2 g_{\varphi \varphi})}}.
\end{equation}
The $t$-component velocity
\begin{equation}\label{u=-E}
	u_t=g_{tt}u^t+g_{t\varphi}u^\varphi=-E,
\end{equation}
where $E$ is the energy per unit mass. Therefore
\begin{equation}
	E=-f(g_{tt}+\Omega g_{t\varphi}).
\end{equation}
For particle 1, assume that it moves freely from infinite place, $E_1=1$ and the mass $\mu_1=1$ 
\begin{equation}
	1=-	f_1(g_{tt}+\Omega_1 g_{t\varphi})
\end{equation}
and substitute the following equation:
\begin{equation}
	\Omega_1=\frac{-g_{t\varphi}(1+g_{tt})\pm \sqrt{(1+g_{tt})(g_{t\varphi}^2-g_{tt}g_{\varphi \varphi})}}{(g_{\varphi \varphi}+g_{t \varphi}^2)}.
\end{equation}
We restrict our discussion on the equatorial plane, which means $\theta=\pi/2$. The light cone boundary satisfies
\begin{equation}
	\mathrm{d}s^2=g_{tt}\mathrm{d}t^2+2g_{t\varphi}\mathrm{d}t\mathrm{d}\varphi+g_{\varphi \varphi}\mathrm{d}\varphi^2=0,
\end{equation}
and the solution is
\begin{equation}
	\Omega_\pm\equiv\frac{\mathrm{d}\varphi}{\mathrm{d}t}=\frac{-g_{t\varphi}\pm\sqrt{g_{t\varphi}^2-g_{tt}g_{\varphi \varphi}}}{g_{\varphi \varphi}}.
\end{equation}
The angular velocity $\Omega_1$ should satisfy $\Omega_-<\Omega_1<\Omega_+$, thus the only solution should be
\begin{equation}
	\Omega_1=\frac{-g_{t\varphi}(1+g_{tt})+ \sqrt{(1+g_{tt})(g_{t\varphi}^2-g_{tt}g_{\varphi \varphi})}}{(g_{\varphi \varphi}+g_{t \varphi}^2)}.
\end{equation}
By algebraic operations in the above equations we obtain \cite{Bhat1985PenroseKN,Patel2022Rotational}
\begin{equation}
	\lambda_3\frac{E_3}{E_1}=\frac{(\Omega_1-\Omega_-)}{(\Omega_+-\Omega_-)}\frac{(g_{tt}+\Omega_+\, g_{t  \varphi})}{(g_{tt}+\Omega_1\, g_{t \varphi})}.
\end{equation}
The energy extraction rate is
\begin{align}
	\eta=-\frac{\mu_2 E_2}{E_1}=\frac{\mu_3 E_3}{E_1}-1=\frac{((1+g_{tt})^\frac{1}{2}-1)}{2}.
\end{align}
For an extreme black hole, $a=M$, the rate can reach a maximum value
\begin{align}
	\eta=\eta_{\mathrm{max}}=\frac{\sqrt{2}-1}{2}\approx20.7107\%.
\end{align}
This is confirmed by the result in Refs.\cite{Chandrasekhar1983,Parthasarathy1986}.

\subsubsection{The Penrose process in deformed Kerr black hole}
For a Kerr black hole in non-commutative geometry, the analysis of the Penrose process for particles within the ergoregion is the same as that for the classical Kerr black hole discussed in the previous subsection. Essentially, the only difference lies in the modification of the spacetime geometry. For the extreme black hole and near the horizon, specifically, the component $\hat{g}_{tt}$ takes the value
\begin{equation}
	\hat{g}_{tt}=1-\frac{(\theta_{23})^2}{16M^2}.
\end{equation}
The extraction rate becomes
\begin{equation}\label{energy extraction rate}
	\eta^{\mathrm{NC}}\leq\eta^{\mathrm{NC}}_{\mathrm{max}}=\mu_3\frac{E_3'}{E_1'}-1=\frac{1}{2}\bigg(\sqrt{2-\frac{(\theta_{23})^2}{16M^2}}-1\bigg)\approx20.7107\%-\frac{\sqrt{2}}{128}\frac{(\theta_{23})^2}{M^2}+\mathcal{O}((\theta_{23})^4)
\end{equation}
{\itshape
	This result reveals the impact of non-commutative effects on the Penrose process. Compared with the classical Kerr black hole, whose maximum energy-extraction efficiency is $20.7107\%$, the maximum
	efficiency in the non-commutative Kerr spacetime is always lower.
	This indicates that non-commutativity suppresses the efficiency of
	energy extraction. Furthermore, the deviation from the classical
	result does not appear at linear order in $\theta_{23}$; instead,
	the leading non-commutative correction arises at order $(\theta_{23})^2$.
}

\subsection{Phenomenological estimate of non-commutative corrections to the Penrose efficiency of primordial black holes in the early Universe}
The observational data from \textit{Planck} provide quantitative constraints on non-commutativity parameters, allowing us to estimate the magnitude of non-commutative corrections \cite{Joby2015Constraint}. The analysis indicates that, at the $1\sigma$ confidence level, the non-commutative length scale is constrained to be smaller than $0.653\times10^{-19}\,\mathrm{m}$, corresponding to a lower bound on the non-commutative energy scale of approximately $18.9764\,\mathrm{TeV}$. At the $2\sigma$ confidence level, the corresponding upper bound on the non-commutative length scale is $1.186\times10^{-19}\,\mathrm{m}$, implying a lower bound on the non-commutative energy scale of approximately $10.4548\,\mathrm{TeV}$. These energy scales are expected to be associated with the final stage of the reheating epoch in the early Universe, during which primordial black holes (PBHs) could have formed. Consequently, existing theoretical models of PBH formation can be employed to estimate the corresponding mass range of PBHs associated with these energy scales.

We estimate the characteristic mass of PBHs formed at the end of the reheating epoch. During the radiation-dominated era, the Hubble parameter is given by \cite{Wu2026Primordial}
\begin{equation}
	H=1.66\sqrt{g_*}\frac{T^2}{M_{\rm Pl}},
\end{equation}
where $g_*$ denotes the effective number of relativistic degrees of freedom and $M_{\rm Pl}=1.2209\times10^{19}\,\mathrm{GeV}$ is the Planck mass. Throughout this work we adopt the Standard Model value $g_*=106.75$. The horizon mass at a given temperature is
\begin{equation}
	M_\mathrm{H}=\frac{4\pi}{3}\rho H^{-3},
\end{equation}
with the radiation energy density
\begin{equation}
	\rho=\frac{\pi^2}{30}g_*T^4.
\end{equation}
Combination of the above relations yields
\begin{equation}
	M_\mathrm{H}\simeq2.63\times10^{23}\,{\rm g}
	\left(\frac{18.9764~{\rm TeV}}{T}\right)^2
	\left(\frac{106.75}{g_*}\right)^{1/2}.
\end{equation}

The mass of a PBH is usually written as \cite{Carr2021Constraints}
\begin{equation}
	M_{\rm PBH}=\gamma M_\mathrm{H},
\end{equation}
where $\gamma$ is the collapse efficiency factor. In the following calculation we adopt the commonly used value $\gamma=0.2$.

Using the above relations, we estimate the characteristic quantities of PBHs
formed near the end of the reheating epoch for the $1\sigma$ and $2\sigma$
constraints on the non-commutative energy scale. The corresponding Hubble
parameter, cosmic time, horizon mass, PBH mass, and the resulting
non-commutative correction to the maximum Penrose-process efficiency are
summarized in Table~\ref{tab:PBH_reheating}.

\begin{table}[htbp]
	\centering
	\caption{Characteristic quantities of PBHs formed near the end of the
		reheating epoch for the $1\sigma$ and $2\sigma$ constraints on the
		non-commutative energy scale.}
	\label{tab:PBH_reheating}
	\renewcommand{\arraystretch}{1.4}
	\begin{tabular}{|c|c|c|}
		\hline
		\textbf{Quantity}
		& \textbf{$1\sigma$ constraint}
		& \textbf{$2\sigma$ constraint} \\
		\hline
		
		$E_{\rm NC}\;[\mathrm{TeV}]$
		& $18.9764$
		& $10.4548$ \\
		\hline
		
		$H\;[\mathrm{s}^{-1}]$
		& $7.69\times10^{14}$
		& $2.33\times10^{14}$ \\
		\hline
		
		$t\;[\mathrm{s}]$
		& $6.51\times10^{-16}$
		& $2.14\times10^{-15}$ \\
		\hline
		
		$M_\mathrm{H}\;[\mathrm{g}]$
		& $2.63\times10^{23}$
		& $8.65\times10^{23}$ \\
		\hline
		
		$M_{\rm PBH}\;[\mathrm{g}]$
		& $5.25\times10^{22}$
		& $1.73\times10^{23}$ \\
		\hline
		
		$\left|\delta\eta_{\max}^{\rm NC}\right|$
		& $3.10804\times10^{-26}$
		& $9.44187\times10^{-27}$ \\
		\hline
	\end{tabular}
\end{table}

As shown in Table~\ref{tab:PBH_reheating}, the lower non-commutative energy
scale associated with the $2\sigma$ constraint corresponds to a smaller
Hubble parameter and hence to a later cosmic time. Consequently, the horizon
mass and the characteristic PBH mass are larger than those obtained for the
$1\sigma$ constraint. By inserting these masses into equation~(\ref{energy extraction rate}), however,
shows that the non-commutative correction to the maximum energy-extraction
efficiency remains extremely small in both cases. Specifically, the relative
correction is of order $10^{-26}$ at the $1\sigma$ confidence level and of
order $10^{-27}$ at the $2\sigma$ confidence level. {\itshape Therefore, for PBHs
formed near the end of the reheating epoch, the observable non-commutative
effects considered here lead only to a negligible modification of the
Penrose-process efficiency}.

\subsection{The mass constraint of the energy extraction process}
Not all decay products with arbitrary masses can satisfy the kinematic conditions required for the Penrose process. In addition to the conservation of energy and angular momentum, each particle must satisfy its own on-shell condition, which directly constrains whether the decay process is kinematically allowed.

\begin{figure}
	\centering
	\includegraphics[width=0.7\linewidth]{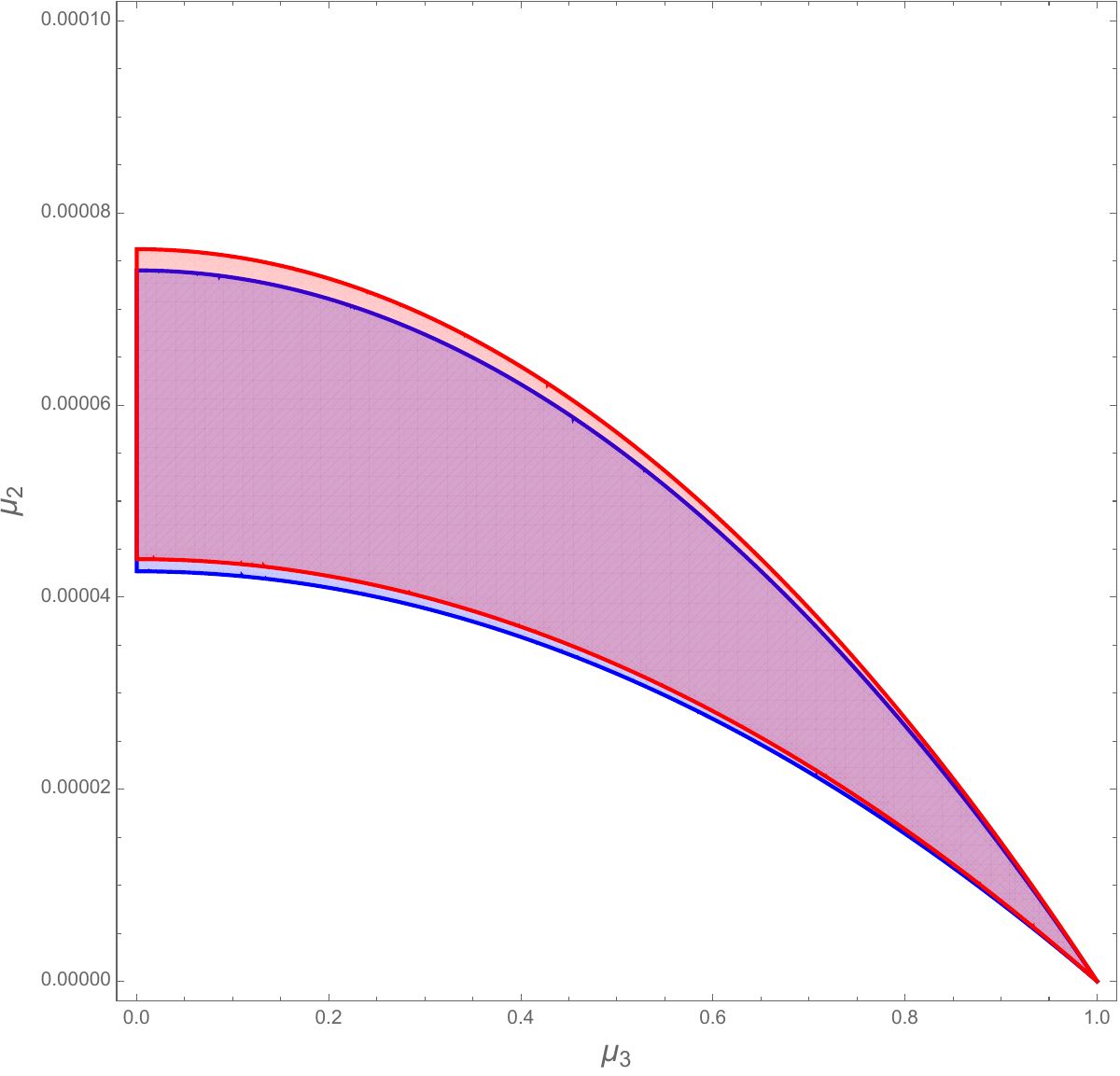}
	\caption{Comparison of the allowed mass regions for particles 2 ($\mu_2$) and 3 ($\mu_3$) in the Penrose process outside the Kerr black-hole horizon. The allowed regions are determined by the constraints in equation~(\ref{mass contraint relation}). The blue region corresponds to the classical Kerr case, while the red region corresponds to the non-commutative Kerr case.}
	\label{fig:mass-limited}
\end{figure}

The on-shell relation requires that
	\begin{align}\label{mass shell condition}
		-\mu^2&=\hat{g}^{\mu \nu}p_\mu p_\nu \nonumber\\
		&=\hat{g}^{tt}p_tp_t+\hat{g}^{\varphi\varphi}p_\varphi p_\varphi+\hat{g}^{\theta \theta}p_\theta p_\theta+2\hat{g}^{t\varphi}p_t p_\varphi+\hat{g}^{rr}p_rp_r.
	\end{align}
We choose the equatorial plane $\theta=\frac{\pi}{2}$, therefore $p_\theta=0$. Moreover, the Hamilton relation $p_t=-\mu E$ and $p_\varphi=\mu L$ is always confirmed. The inverse metric components are
\begin{align}
		\hat{g}^{tt}&=\frac{\hat{g}_{\varphi \varphi}}{\psi},\nonumber\\
	\hat{g}^{t\varphi}&=-\frac{\hat{g}_{t\varphi}}{\psi},\\
	\hat{g}^{\varphi \varphi}&=\frac{\hat{g}_{tt}}{\psi},
\end{align}
where $\psi=\Delta$ ($\Delta\equiv r^2-2Mr+a^2$ defined before) . The on-shell relation (\ref{mass shell condition}) becomes  
\begin{equation}\label{mass shell condition 2}
	\hat{g}_{\varphi\varphi}\mu^2E^2+2\hat{g}_{t\varphi}\mu^2EL+\hat{g}_{tt}\mu^2L^2+\Delta(\hat{g}^{rr}p_r^2+\mu^2)=0,
\end{equation}
on the equatorial plane: $\theta=\frac{\pi}{2},p_\theta=0$, $\psi=-\Delta$. By insertion of the deformed Kerr metric (\ref{deformed metric}) and (\ref{inverse deformed metric}) we have
\begin{align}
	\hat{g}^{rr}p_r^2=\mu^2\left(\frac{r^2}{\Delta}+(\hat{e}^{ar}_{5})^2\right)\,\dot{r}^2.
\end{align}
Equation~(\ref{mass shell condition 2}) becomes
\begin{align}
	\dot{r}^2=-\frac{1}{\left(r^2+\Delta (\hat{e}^{ar}_{5})^2\right)}((g_{\varphi\varphi}-(\hat{e}^a_{5\varphi})^2)E^2+2(g_{t\varphi}-\hat{e}^a_{5t}\hat{e}^a_{5\varphi})EL+(g_{tt}-(\hat{e}^a_{5t})^2)L^2+\Delta).
\end{align}
On the equatorial plane, the components for the Kerr metric are
\begin{equation}
	g_{\varphi \varphi}=r^2+a^2+\frac{2a^2M}{r}, \quad g_{t\varphi}=-\frac{2aM}{r},\quad g_{tt}=-(1-\frac{2M}{r}), g_{\theta \theta}=r^2.
\end{equation} 
If for convenience we set $M=1$, the equation can be simplified to
\begin{align}
	\dot{r}^2=-\frac{1}{(r^3+r\Delta (\hat{e}^{ar}_{5})^2)}(RE^2-(4a+2r\hat{e}^a_{5\varphi}\hat{e}^a_{5t})EL- ((r-2)-r(\hat{e}^a_{5t})^2)L^2-r\Delta),
\end{align}
where $R=r(r^2+a^2)+2a^2 M$.
For particle 1
\begin{equation}\label{velocity for particle 1}
	\dot{r}^2_1=-\frac{1}{(r^3+r\Delta (\hat{e}^{ar}_{5})^2)}(RE_1^2-(4a+2r\hat{e}^a_{5\varphi}\hat{e}^a_{5t})E_1L_1- ((r-2)-r(\hat{e}^a_{5t})^2)L_1^2-r\Delta).
\end{equation}
Similarly, for particle 3
\begin{equation}\label{velocity for particle 2}
	\dot{r}^2_3=-\frac{1}{(r^3+r\Delta (\hat{e}^{ar}_{5})^2)}(RE_3^2-(4a+2r\hat{e}^a_{5\varphi}\hat{e}^a_{5t})E_3L_3- ((r-2)-r(\hat{e}^a_{5t})^2)L_3^2-r\Delta).
\end{equation}
We take into account that particle 2 has vanishing velocity $\dot{r}_2=0$, and hence the momentum conservation equation:
\begin{align}
	\mu_1 \dot{r}_1=\mu_3 \dot{r}_3
\end{align}
is confirmed. We also assume that the angular momentum for particle 1 is zero: $L_1=0$ and its mass is equal to 1: $\mu_1=1$ \cite{Parthasarathy1986}, therefore, the relation
\begin{align}
	L_3=-\frac{L_2 \mu_2}{\mu_3} 
\end{align}
is confirmed. Thus, equations~(\ref{velocity for particle 1}) and (\ref{velocity for particle 2}) can be put together into a single equation
\begin{align}
	-r\Delta &= R\mu_2 E_2(\mu_2 E_2-2E_1)+(4a+2r\hat{e}_{5t}^a\hat{e}_{5\varphi}^a)(E_1-\mu_2 E_2)\mu_2 L_2-\left((r-2)-r(\hat{e}_{5t}^a)^2\right)\mu_2^2 L_2^2\nonumber\\&-\mu_3^2 r\Delta.
\end{align}
The energy $E_1$ can be expressed as
\begin{equation}
	E_1=\frac{(RE_2^2-(4a+2re^a_{5t}e^a_{5\varphi})E_2L_2-((r-2)-r(e^a_{5t})^2)L_2^2)\mu_2^2+r\Delta(1-\mu_3^2)}{2\mu_2(RE_2-(2a+re^a_{5t}e^a_{5\varphi})L_2)}.
\end{equation}
Since $E_1\le1$, we have
\begin{align}
	&(RE_2^2-(4a+2re^a_{5t}e^a_{5\varphi})E_2L_2-((r-2)-r(e^a_{5t})^2)L_2^2)\mu_2^2+r\Delta(1-\mu_3^2)\nonumber\\
	&-2\mu_2(RE_2-(2a+re^a_{5t}e^a_{5\varphi})L_2)\le0.
\end{align}
We also consider $E_1\geq \frac{1}{\sqrt{3}}$, which is the maximum energy for a stable circular orbit 
\cite{Parthasarathy1986}
\begin{align}
	&(RE_2^2-(4a+2re^a_{5t}e^a_{5\varphi})E_2L_2-((r-2)-r(e^a_{5t})^2)L_2^2)\mu_2^2+r\Delta(1-\mu_3^2)\nonumber\\
	&-\frac{2}{\sqrt{3}}\mu_2(RE_2-(2a+re^a_{5t}e^a_{5\varphi})L_2)\le0,
\end{align}
together with the conditions
\begin{align}
	(\mu_2)^2+(\mu_3)^2\le1,
\end{align}
and positive mass conditions: $0\le\mu_2,\mu_3\le1$.
Compared with 
\begin{align}
	(RE_2^2-4aE_2L_2-(r-2)L_2^2)\mu_2^2+r\Delta(1-\mu_3^2)-2\mu_2(RE_2-2aL_2)\le0,
\end{align}
and
\begin{align}
	(RE_2^2-4aE_2L_2-(r-2)L_2^2)\mu_2^2+r\Delta(1-\mu_3^2)-\frac{2}{\sqrt{3}}\mu_2(RE_2-2aL_2)\geq0,
\end{align}
we can study the effects of all constraints simultaneously. 
For the numerical analysis, since we have set the black hole mass to $M=1$, all relevant quantities are then expressed in dimensionless form by normalizing them with the appropriate powers of $M$. Under this convention, we choose the parameters $E_2=-2.5$, $L_2=-70$, $\theta_{23}=0.8$, and $L_1=0$. The constraint inequalities are then given by
\begin{align}\label{mass contraint relation}
\begin{cases}
	&0.011 - 257.845\,\mu_2
	+ 3737.69\,\mu_2^2
	- 0.011\,\mu_3^2\le0,\quad\\
	&0.011 - 148.867\,\mu_2
	+ 3737.69\,\mu_2^2
	- 0.011\,\mu_3^2\geq0, \\[4pt]
	&0.011 - 250.422\,\mu_2
	+ 3868.56\,\mu_2^2
	- 0.011\,\mu_3^2\le0, \quad\\
	& 0.011 - 144.581\,\mu_2
	+ 3868.56\,\mu_2^2
	- 0.011\,\mu_3^2\geq0,\\[4pt]
	& 0\le\mu_2,\mu_3\le1,\\
	&(\mu_2)^2+(\mu_3)^2\le1,
\end{cases}
\end{align}
which can be visualized graphically in Figure \ref{fig:mass-limited}. The blue region represents the allowed mass parameter space for particles involved in the Penrose process around the classical Kerr black hole, while the red region corresponds to the deformed Kerr black hole with non-commutative effects taken into account. As shown in the figure, the non-commutative correction induces an overall upward shift of the allowed $\mu_2$ interval. In particular, for a fixed value of $\mu_3$, the allowed range of $\mu_2$ is shifted toward larger values compared with the classical Kerr case. Obviously, the maximum shift in $\mu_2$ occurs approximately at $\mu_3=0$, with a magnitude of order $10^{-6}$. This indicates that the non-commutative deformation allows particle 2 to attain larger values of its mass parameter while satisfying the kinematic constraints of the Penrose process. It is worth noting that to make this effect more visible, we have adopted a relatively large value of the non-commutativity parameter, $\theta_{23}=0.8$, in our numerical calculations. However, given the previously discussed constraint on the non-commutative length scale $\sim 10^{-19}\,\mathrm{m}$, the corresponding dimensionless non-commutativity parameter is expected to be much smaller for astrophysical black holes. Consequently, the actual shift in the allowed mass region would be significantly smaller than that illustrated in Figure \ref{fig:mass-limited}. 
Following the same steps, we can also compute the mass limit:
\begin{align}
	\mu_2=&\frac{(RE_2-(2a+re^a_{5t}e^a_{5\varphi})L_2)\pm[(RE_2-(2a+re^a_{5t}e^a_{5\varphi})L_2)^2-A\cdot C]^{\frac{1}{2}}}{[RE_2^2-(4a+2re^a_{5t}e^a_{5\varphi})E_2L_2-((r-2)-r(e^a_{5t})^2)L_2^2]}\nonumber,
\end{align}
where $A=r\Delta(\mu_3^2-1),  C=RE_2^2-(4a+2re^a_{5t}e^a_{5\varphi})E_2L_2-((r-2)-r(e^a_{5t})^2)L_2^2)$.

\section{Plebanski-Demianski Black hole}\label{Plebanski-Demianski Black hole}\label{section 4}
\subsection{Deformed PD tetrad and metric}
The Plebański–Demiański (PD) spacetime represents one of the most general families of exact solutions to the Einstein–Maxwell equations with a cosmological constant, encompassing a broad class of black hole geometries characterized by mass, rotation, electric and magnetic charges, the Newman–Unti–Tamburino (NUT) parameter, acceleration, and the cosmological constant. Several well-known solutions, including the Kerr, Kerr–Newman, Kerr–NUT–(A)dS, and accelerating black-hole spacetimes, can be recovered as particular subclasses or appropriate limits of this family. Therefore, extending the non-commutative deformation developed for the Kerr geometry to the PD spacetime provides a natural framework for examining the general applicability of the Seiberg--Witten map approach beyond a specific black hole background. In particular, such an extension allows us to investigate how non-commutative corrections interact with the additional geometric parameters of the spacetime and provides a useful test of the robustness and generality of the non-commutative gravitational framework.

The PD Metric is \cite{ESPOSITO2026170640,Frolov2017}:
\begin{equation}\label{PD metric}
	\mathrm{d}s^2=\Omega^2\left(
	-\frac{\Delta \mathrm{r}(r)}{\rho^2}\left(\mathrm{d}\tau+y^2 \mathrm{d}\psi\right)^2
	+\frac{\Delta \mathrm{y}(y)}{\rho^2}\left(\mathrm{d}\tau-r^2 \mathrm{d}\psi\right)^2
	+\frac{\rho^2}{\Delta \mathrm{r}(r)}\mathrm{d}r^2
	+\frac{\rho^2}{\Delta \mathrm{y}(y)}\mathrm{d}y^2\right),
\end{equation}
where the coordinates $\{ y,\psi, \tau, \rho\}$ are defined as $y=a \cos \theta, \psi=\frac{\varphi}{a},\tau=t-a\varphi, \rho=\sqrt{r^2+y^2}$; $\Omega^2=(1-y r)^{-2}$ is the overall factor, and
\begin{align}
	\Delta \mathrm{r}(r)
	&=
	k+e^2+g^2-2mr+\epsilon r^2-2nr^3
	-\left(k+\frac{\Lambda}{3}\right)r^4 ,
	\\[1ex]
	\Delta \mathrm{y}(y)
	&=
	k+2ny-\epsilon y^2+2my^3
	-\left(k+e^2+g^2+\frac{\Lambda}{3}\right)y^4.
\end{align}
The parameters inside are defined as follows: $m$ denotes the mass of the black hole, $a$ represents the angular momentum per unit mass (spin parameter), $e$ and $g$ correspond to the electric and magnetic charge respectively, $n$ is the NUT charge (gravitomagnetic monopole moment), $\epsilon$ characterizes the acceleration of the black hole, $k$ is a constant related to the curvature of the horizon geometry, and $\Lambda$ is the cosmological constant (which is set to zero in this context). 

From the metric (\ref{PD metric}) we can observe that the PD spacetime is independent of the coordinates $t$ and $\psi$, and therefore possesses symmetries along these two directions. Consequently, the only nonvanishing component of the non-commutativity matrix is $\theta_{23}$. Correspondingly, by the results on spin connection (Appendix \ref{Non-vanishing spin connection components in PD spacetime}), the deformed tetrad can be obtained:

\begin{align}
	&\hat{e}^{0(1)}_{\tau5}=\frac{\theta_{23}\Bigg[
		\Delta \mathrm{r}\Big(
		(3r^2+y^2)\Omega^2
		-2(r^2+y^2)^2\Omega_{,r}^2
		+(r^2+y^2)\Omega(r\Omega_{,r}+y\Omega_{,y})
		\Big)
	}{4(r^2+y^2)^{5/2}\sqrt{\Delta \mathrm{r}}\,\Omega}\nonumber
	\\
	&\qquad
	\frac{
		-\Big(y\Omega_{,r}+(r^2+y^2)\Omega_{,y}\Big)
		\Big(
		2\Delta \mathrm{y}\big(-y\Omega_{,r}+(r^2+y^2)\Omega_{,y}\big)
		+(r^2+y^2)\Omega\,\Delta \mathrm{y}_{,y}
		\Big)
		\Bigg]}
	{4(r^2+y^2)^{5/2}\sqrt{\Delta \mathrm{r}}\,\Omega},\\
	&\hat{e}^{0(1)}_{\psi5}= \frac{
		\theta_{23}\Delta \mathrm{r}
		\Big(
		(2r^4+5r^2y^2+y^4)\Omega^2
		+2r^2(r^2+y^2)^2\Omega_{,r}^2
		+(r^2+y^2)\Omega
		\big(r(4r^2+5y^2)\Omega_{,r}+y^3\Omega_{,y}\big)
		\Big)
	}{
		4(r^2+y^2)^{5/2}\sqrt{\Delta \mathrm{r}}\,\Omega
	}
	\\[6pt]
	&\quad+
	\frac{
		\theta_{23}r^2
		\Big(y\Omega_{,r}+(r^2+y^2)\Omega_{,y}\Big)
		\Big(
		2\Delta \mathrm{y}\big(-y\Omega_{,r}+(r^2+y^2)\Omega_{,y}\big)
		+(r^2+y^2)\Omega\,\Delta \mathrm{y}_{,r}
		\Big)
	}{
		4(r^2+y^2)^{5/2}\sqrt{\Delta \mathrm{r}}\,\Omega
	},\\
	&\hat{e}^{1(1)}_{r5}=-\frac{\theta _{23} \left(r \Omega _{,r}+y \Omega _{,y}+\Omega \right)}{4 \sqrt{\text{$\Delta $r}}
		\sqrt{r^2+y^2}} , \\
	&\hat{e}^{1(1)}_{y5}=-\frac{\theta _{23} \left(2 \text{$\Delta $r} y \left(\left(r^2+y^2\right) \Omega _{,r}+r \Omega
		\right)+r \left(\Omega  \text{$\Delta $y}_{,y} \left(r^2+y^2\right)-2 \text{$\Delta $y}
		\left(\left(r^2+y^2\right) \Omega _{,y}+y \Omega \right)\right)\right)}{4 \sqrt{\text{$\Delta
				$r}} \text{$\Delta $y} \left(r^2+y^2\right)^{3/2}} ,\\
	&\hat{e}^{2(1)}_{r5}= -\frac{\theta _{23} \left(y \Omega  \text{$\Delta $r}_{,r} \left(r^2+y^2\right)-2 \text{$\Delta $r}
		y \left(\left(r^2+y^2\right) \Omega _{,r}+r \Omega \right)+2 \text{$\Delta $y} r
		\left(\left(r^2+y^2\right) \Omega _{,y}+y \Omega \right)\right)}{4 \text{$\Delta $r}
		\sqrt{\text{$\Delta $y}} \left(r^2+y^2\right)^{3/2}}, \\
	&\hat{e}^{2(1)}_{y5}=-\frac{\theta_{23} \left(r \Omega _{,r}+y \Omega _{,y}+\Omega \right)}{4 \sqrt{\text{$\Delta $y}}
		\sqrt{r^2+y^2}} ,\\
	&\hat{e}^{3(1)}_{\tau5}=\frac{
		-2\theta_{23}\Delta \mathrm{r}
		\Big(
		-r^2\Omega^2
		+(r^2+y^2)^2\Omega_{,r}^2
		\Big)
	}{
		4(r^2+y^2)^{5/2}\sqrt{\Delta \mathrm{y}}\,\Omega
	}-
	\frac{
	\theta_{23}(r^2+y^2)\Omega
	\Big(
	r\Omega+(r^2+y^2)\Omega_{,r}
	\Big)\Delta \mathrm{r}_{,r}
	}{
	4(r^2+y^2)^{5/2}\sqrt{\Delta \mathrm{y}}\,\Omega
	}
	\nonumber\\[6pt]
	&\quad+
	\frac{
		\theta_{23}\Delta \mathrm{y}
		\Big(
		(r^2+3y^2)\Omega^2
		-2(r^2+y^2)^2\Omega_y^2
		+(r^2+y^2)\Omega(r\Omega_{,r}+y\Omega_{,y})
		\Big)
	}{
		4(r^2+y^2)^{5/2}\sqrt{\Delta \mathrm{y}}\,\Omega
	},
\end{align}
\begin{align}
		&\hat{e}^{3(1)}_{\psi5}=\frac{
			-\theta_{23}y\Delta \mathrm{y}
			\Big(y\Omega_{,r}+(r^2+y^2)\Omega_{,y}\Big)
			\Big((5r^2+2y^2)\Omega+2y(r^2+y^2)\Omega_{,y}\Big)
		}{
			4(r^2+y^2)^{5/2}\sqrt{\Delta \mathrm{y}}\,\Omega
		}
		\nonumber\\[6pt]
		&\quad-
		\frac{
			2\theta_{23}y^2\Delta \mathrm{r}
			\Big(r\Omega+(r^2+y^2)\Omega_{,r}\Big)
			\Big(-r\Omega+(r^2+y^2)\Omega_{,r}\Big)
		}{
			4(r^2+y^2)^{5/2}\sqrt{\Delta \mathrm{y}}\,\Omega
		}
		\nonumber\\[6pt]
		&\quad-
		\frac{
			\theta_{23}\Omega
			\Big(r\Omega+(r^2+y^2)\Omega_{,r}\Big)
			\Big(r\Delta \mathrm{y}+y^2(r^2+y^2)\Delta \mathrm{r}_{,r}\Big)
		}{
			4(r^2+y^2)^{5/2}\sqrt{\Delta \mathrm{y}}\,\Omega
		}.
\end{align}
With the help of formula (\ref{deformed metric}), we can therefore compute the nonvanishing components of the deformed metric:
\begin{align}
	&\tilde{g}_{\tau\tau}
		\simeq{}
		-\frac{
			(\Delta \mathrm{r}-\Delta \mathrm{y})\Omega^2
		}{
			(r^2+y^2)
		}
		\nonumber\\[6pt]
		&-
		\frac{
			(\theta_{23})^2
			\left[
			\substack{
				2\Delta \mathrm{r}\big(-r^2\Omega^2+(r^2+y^2)^2\Omega_{,r}^2\big)
				-\Delta \mathrm{y}\big((r^2+3y^2)\Omega^2-2(r^2+y^2)^2\Omega_{,y}^2
				\\
				+(r^2+y^2)\Omega(r\Omega_{,r}+y\Omega_{,y})\big)
				+(r^2+y^2)\Omega\big(r\Omega+(r^2+y^2)\Omega_{,r}\big)\Delta \mathrm{r}_{,r}
			}
			\right]^2
		}{
			16(r^2+y^2)^5\Omega^2\Delta \mathrm{y}
		}
		\nonumber\\[8pt]
		&+
		\frac{
			(\theta_{23})^2
			\left[
			\substack{
				-\Delta \mathrm{r}\big((3r^2+y^2)\Omega^2-2(r^2+y^2)^2\Omega_{,r}^2
				+(r^2+y^2)\Omega(r\Omega_{,r}+y\Omega_{,y})\big)
				\\
				+\big(y\Omega+(r^2+y^2)\Omega_{,y}\big)
				\big(2\Delta \mathrm{y}(-y\Omega+(r^2+y^2)\Omega_{,y})
				+(r^2+y^2)\Omega\Delta \mathrm{y}_{,y}\big)
			}
			\right]^2
		}{
			16(r^2+y^2)^5\Omega^2\Delta \mathrm{r}
		},\\
		&\tilde{g}_{\tau \psi}\simeq
			-\frac{
				\big(y^2\Delta \mathrm{r}+r^2\Delta \mathrm{y}\big)\Omega^2
			}{
				(r^2+y^2)
			}
			\nonumber\\[6pt]
			&-\frac{(\theta_{23})^2}{
				16(r^2+y^2)^5\Omega^2\Delta \mathrm{y}
			}
			\left[
			\begin{aligned}
				&2\Delta \mathrm{r}\big(r^2\Omega^2-(r^2+y^2)^2\Omega_{,r}^2\big)
				+\Delta \mathrm{y}\big((r^2+3y^2)\Omega^2-2(r^2+y^2)^2\Omega_{,y}^2
				\nonumber\\
				&+(r^2+y^2)\Omega(r\Omega_{,r}+y\Omega_{,y})\big)
				-(r^2+y^2)\Omega\big(r\Omega+(r^2+y^2)\Omega_{,r}\big)\Delta \mathrm{r}_{,r}
			\end{aligned}
			\right]
			\nonumber\\[-2pt]
			&\times
			\left[
			\begin{aligned}
				&-y\Delta \mathrm{y}\big(y\Omega+(r^2+y^2)\Omega_{,y}\big)
				\big((5r^2+2y^2)\Omega+2y(r^2+y^2)\Omega_{,y}\big)
			\nonumber	\\
				&-\big(r\Omega+(r^2+y^2)\Omega_{,r}\big)
				\big(2y^2\Delta \mathrm{r}(-r\Omega+(r^2+y^2)\Omega_{,r})
				+\Omega(r^3\Delta \mathrm{y}+y^2(r^2+y^2)\Delta \mathrm{r}_{,r})\big)
			\end{aligned}
			\right]
			\nonumber\\[8pt]
			&+\frac{(\theta_{23})^2}{
				16(r^2+y^2)^5\Omega^2\Delta \mathrm{r}
			}
			\left[
			\begin{aligned}
				&\Delta \mathrm{r}\big((3r^2+y^2)\Omega^2-2(r^2+y^2)^2\Omega_{,r}^2
				+(r^2+y^2)\Omega(r\Omega_{,r}+y\Omega_{,y})\big)
				\nonumber\\
				&-\big(y\Omega+(r^2+y^2)\Omega_{,y}\big)
				\big(2\Delta \mathrm{y}(-y\Omega+(r^2+y^2)\Omega_{,y})
				+(r^2+y^2)\Omega\Delta \mathrm{y}_y\big)
			\end{aligned}
			\right]
			\nonumber\\[-2pt]
			&\times
			\left[
			\begin{aligned}
				&\Delta \mathrm{r}\big((2r^4+5r^2y^2+y^4)\Omega^2
				+2r^2(r^2+y^2)^2\Omega_{,r}^2
				\\
				& +(r^2+y^2)\Omega
				\big(r(4r^2+5y^2)\Omega_{,r}+y^3\Omega_{,y}\big)\big)
				\\
				&+r^2\big(y\Omega+(r^2+y^2)\Omega_{,y}\big)
				\big(2\Delta \mathrm{y}(-y\Omega+(r^2+y^2)\Omega_{,y})
				+(r^2+y^2)\Omega\Delta \mathrm{y}_{,y}\big)
			\end{aligned}
			\right],
		\end{align}
		\begin{align}
		&\tilde{g}_{rr}\simeq
			-\frac{
			(r^2+y^2)\,\Omega^2
			}{
				\Delta \mathrm{r}
			}+
			\frac{
				(r^2+y^2)^2\Delta \mathrm{r}\,(\theta_{23})^2
				\big(\Omega+r\Omega_{,r}+y\Omega_{,y}\big)^2
			}{
				16(r^2+y^2)^3\Delta \mathrm{r}^2
			}
		\nonumber	\\[6pt]
			&+
			\frac{
				(\theta_{23})^2
				\Big[
				-2y\Delta \mathrm{r}\big(r\Omega+(r^2+y^2)\Omega_{,r}\big)
				+2r\Delta \mathrm{y}\big(y\Omega+(r^2+y^2)\Omega_{,y}\big)
				+y(r^2+y^2)\Omega\Delta \mathrm{r}_{,r}
				\Big]^2
			}{
				16(r^2+y^2)^3\Delta \mathrm{r}^2\Delta \mathrm{y}
			},\\
		&\tilde{g}_{ry}=-\frac{(\theta _{23})^2 \Omega  \left(r \Omega _{,r}+y \Omega _{,y}+\Omega \right) \left(r
			\text{$\Delta $y}_{,y}+y \text{$\Delta $r}_{,r}\right)}{16 \text{$\Delta $r} \text{$\Delta $y}
			\left(r^2+y^2\right)},\\
		&\tilde{g}_{yy}\simeq
	\frac{
		-16(r^2+y^2)^4\Delta \mathrm{y}\,\Omega^2
		+(r^2+y^2)^2\Delta \mathrm{y}\,(\theta_{23})^2
		\big(\Omega+r\Omega_{,r}+y\Omega_{,y}\big)^2
	}{
		16(r^2+y^2)^3\Delta \mathrm{y}^2
	}
	\nonumber\\[6pt]
	&+
	\frac{
		(\theta_{23})^2
		\Big[
		2y(r^2+y^2)\Delta \mathrm{r}\,\Omega_{,r}
		-2r(r^2+y^2)\Delta \mathrm{y}\,\Omega_{,y}
		+r\Omega\big(2y\Delta \mathrm{r}-2y\Delta \mathrm{y}
		+(r^2+y^2)\Delta \mathrm{y}_{,y}\big)
		\Big]^2
	}{
		16(r^2+y^2)^3\Delta \mathrm{y}^2\Delta \mathrm{r}
	},\\
	&\tilde{g}_{\psi\psi}\simeq
		\frac{
			(-y^4\Delta \mathrm{r}+r^4\Delta \mathrm{y})\Omega^2
		}{
			(r^2+y^2)
		}
		\nonumber\\[6pt]
		&-
		\frac{
			(\theta_{23})^2
			\Big[
			y\Delta \mathrm{y}\big(y\Omega+(r^2+y^2)\Omega_{,y}\big)
			\big((5r^2+2y^2)\Omega+2y(r^2+y^2)\Omega_{,y}\big)
		}{
			16(r^2+y^2)^5\Omega^2\Delta \mathrm{y}
		}
		\nonumber\\[-2pt]
		&\hspace{2.0cm}+
		\frac{
			\big(r\Omega+(r^2+y^2)\Omega_{,r}\big)
			\big(
			2y^2\Delta \mathrm{r}(-r\Omega+(r^2+y^2)\Omega_{,r})
			+\Omega(r^3\Delta \mathrm{y}+y^2(r^2+y^2)\Delta \mathrm{r}_{,r})
			\big)
			\Big]^2
		}{
			16(r^2+y^2)^5\Omega^2\Delta \mathrm{y}
		}
		\nonumber\\[6pt]
		&+
		\frac{
			(\theta_{23})^2
			\Big[
			\Delta \mathrm{r}\big(
			(2r^4+5r^2y^2+y^4)\Omega^2
			+2r^2(r^2+y^2)^2\Omega_{,r}^2
		}{
			16(r^2+y^2)^5\Omega^2\Delta \mathrm{r}
		}
		\nonumber\\[-2pt]
		&+
		\frac{
			(r^2+y^2)\Omega
			\big(r(4r^2+5y^2)\Omega_{,r}+y^3\Omega_{,y}\big)
			\big)
			+r^2\big(y\Omega+(r^2+y^2)\Omega_{,y}\big)
		}{
			16(r^2+y^2)^5\Omega^2\Delta \mathrm{r}
		}
		\nonumber\\[-2pt]
		&
			\times
			\big(
			2\Delta \mathrm{y}(-y\Omega+(r^2+y^2)\Omega_{,y})
			+(r^2+y^2)\Omega\Delta \mathrm{y}_{,y}
			\big)
			\Big]^2
		.
\end{align}
Some square brackets $[...]$ appear in the expressions because the formulas are too lengthy to fit on a single line and therefore have been split across multiple lines. They do not denote matrices.
\subsection{Geodesic equations and on-shell constraints}
To describe the motion of a test particle in the non-commutative PD spacetime, we parametrize its worldline by an affine parameter \(s\), such that the spacetime coordinates become functions of \(s\): $x^\mu(s)=\big(\tau(s),r(s),y(s),\psi(s)\big)$. Throughout the following analysis, an overdot denotes differentiation with respect to the worldline parameter \(s\): $\dot{x}^\mu=\mathrm{d}x^\mu/\mathrm{d}s$. The resulting Lagrangian in non-commutative spacetime can be written as follows
\begin{align}\label{Lagrangian}
	\tilde{\mathcal{L}}=&\frac{1}{2}\tilde{g}_{\mu \nu}\dot{x}^\mu \dot{x}^\nu\nonumber\\
	=&\frac{1}{2}(\tilde{g}_{\tau \tau}\dot{\tau}^2+\tilde{g}_{rr}\dot{r}^2+\tilde{g}_{yy}\dot{y}^2+\tilde{g}_{\psi\psi}\dot{\psi}^2+2\tilde{g}_{ry}\dot{r}\dot{y}+2\tilde{g}_{\tau \psi}\dot{\tau}\dot{\psi}),
\end{align}
which is independent of $\tau$ and $\psi$
\begin{align}
	\frac{\partial \mathcal{\tilde{L}}}{\partial \tau}=0, \quad \frac{\partial \mathcal{\tilde{L}}}{\partial \psi}=0.
\end{align}
The Euler-Lagrange equations along $\tau$ and $\psi$ direction are
\begin{align}\label{Euler-Lagrange equations}
	\begin{cases}
		\frac{\mathrm{d}}{\mathrm{d}s}\frac{\partial \mathcal{\tilde{L}}}{\partial \dot{\tau}}-\frac{\partial \mathcal{\tilde{L}}}{\partial \tau}=0,\\
			\frac{\mathrm{d}}{\mathrm{d}s}\frac{\partial \mathcal{\tilde{L}}}{\partial \dot{\psi}}-\frac{\partial \mathcal{\tilde{L}}}{\partial \psi}=0,
	\end{cases}\Rightarrow\quad
		\begin{cases}
	\frac{\partial \mathcal{\tilde{L}}}{\partial\dot{\tau}}=p_\tau=-E,\\
	\frac{\partial \mathcal{\tilde{L}}}{\partial\dot{\psi}}=p_\psi=L,
	\end{cases}
\end{align}
where $E$ is the energy of the particle, and $L$ represents the angular momentum. By insertion of the Lagrangian (\ref{Lagrangian}) into (\ref{Euler-Lagrange equations}), the equations become
\begin{align}
	\begin{cases}
		-E=\tilde{g}_{\tau \tau}\dot{\tau}+\tilde{g}_{\tau \psi}\dot{\psi},\\
		L=\tilde{g}_{\tau\psi}\dot{\tau}+\tilde{g}_{\psi\psi}\dot{\psi}.
	\end{cases}
\end{align}
The system can be re-expressed in the form which, for given initial conditions, can yield the $(\tau,\psi)$ worldline
\begin{align}\label{tau and psi}
	\begin{cases}
		\dot{\tau}=\frac{(L\, \tilde{g}_{\tau \psi}+E\, \tilde{g}_{\psi \psi})}{(\tilde{g}^2_{\tau \psi}-\tilde{g}_{\tau \tau}\tilde{g}_{\psi\psi})},\\
		\dot{\psi}=\frac{(L\, \tilde{g}_{\tau \tau}+E \,\tilde{g}_{\tau\psi})}{(\tilde{g}_{\psi\psi}\tilde{g}_{\tau\tau}-\tilde{g}^2_{\tau\psi})},
	\end{cases}
\end{align}
together with the remaining two equations along $r$ and $y$ direction
\begin{align}\label{r and y}
	\begin{cases}
			\tilde{g}_{rr}\ddot{r}+\tilde{g}_{ry}\ddot{y}+\frac{1}{2}\partial_r \tilde{g}_{rr}\dot{r}^2+\partial_y \tilde{g}_{rr}\dot{r}\dot{y}+\partial_y \tilde{g}_{ry}\dot{y}^2-\frac{1}{2}(\partial_r\tilde{g}_{\tau\tau}\dot{\tau}^2+\partial_r\tilde{g}_{\psi\psi}\dot{\psi}^2+\partial_r \tilde{g}_{yy}\dot{y}^2+2\partial_r\tilde{g}_{\tau \psi}\dot{\tau}\dot{\psi})=0,\\
		\tilde{g}_{ry}\ddot{r}+\tilde{g}_{yy}\ddot{y}+\frac{1}{2}\partial_y \tilde{g}_{yy}\dot{y}^2+\partial_r\tilde{g}_{yy}\dot{r}\dot{y}+\partial_r\tilde{g}_{ry}\dot{r}^2-\frac{1}{2}(\partial_y\tilde{g}_{\tau\tau}\dot{\tau}^2+\partial_y\tilde{g}_{rr}\dot{r}^2+\partial_y \tilde{g}_{\psi\psi}\dot{\psi}^2+2\partial_y\tilde{g}_{\tau \psi}\dot{\tau}\dot{\psi})=0.
	\end{cases}
\end{align}

Equations (\ref{tau and psi}) constitute a system of first-order ordinary differential equations, while equations (\ref{r and y}) represent a system of two coupled second-order ordinary differential equations. Therefore, a total of six initial conditions are required to determine the evolution of the system
\begin{align}
	r(0)=r_0,\quad \dot{r}(0)=v_{r0},\quad y(0)=y_0,\quad \dot{y}(0)=v_{y0},\quad \tau (0)=\tau_0, \quad\psi(0)=\psi_0.
\end{align}
The choice and adjustment of initial conditions are not unique, but they are not arbitrary, since they must be chosen so that the test particle satisfies the following on-shell constraint:
\begin{equation}
	\tilde{g}_{\mu\nu}
	\dot{x}^{\mu}\dot{x}^{\nu}
	=
	\begin{cases}
		-1, & \text{massive particles},\\
		0, & \text{massless particles},
	\end{cases}
	\label{eq:mass_shell_constraint}
\end{equation}
where the metric signature is taken to be $(-,+,+,+)$,
with proper-time parametrization for massive particles
and affine parametrization for massless particles. Although the on-shell constraint is imposed on the initial conditions, its validity throughout the subsequent evolution is guaranteed by the geodesic equations. Indeed, since the geodesic Lagrangian is quadratic in the generalized velocities and has no explicit dependence on the affine parameter \(s\), the Euler–Lagrange equations imply that \(\mathrm{d}\tilde{\mathcal L}/\mathrm{d}s=0\). Consequently, the mass-shell constraint is preserved along the entire trajectory, provided that it is satisfied initially. In the numerical analysis, deviations from this conservation law can be used to assess the accuracy of the numerical solutions. 

Owing to the highly coupled nature of these equations, obtaining analytical solutions is generally challenging. We therefore employ numerical methods to study the system and investigate the evolution of the test particle's spacetime coordinates along its worldline, thereby illustrating the effects induced by spacetime non-commutativity.

\begin{figure}[p]
	\centering
	\begin{subfigure}[b]{0.45\textwidth}
		\centering
		\includegraphics[width=\linewidth]{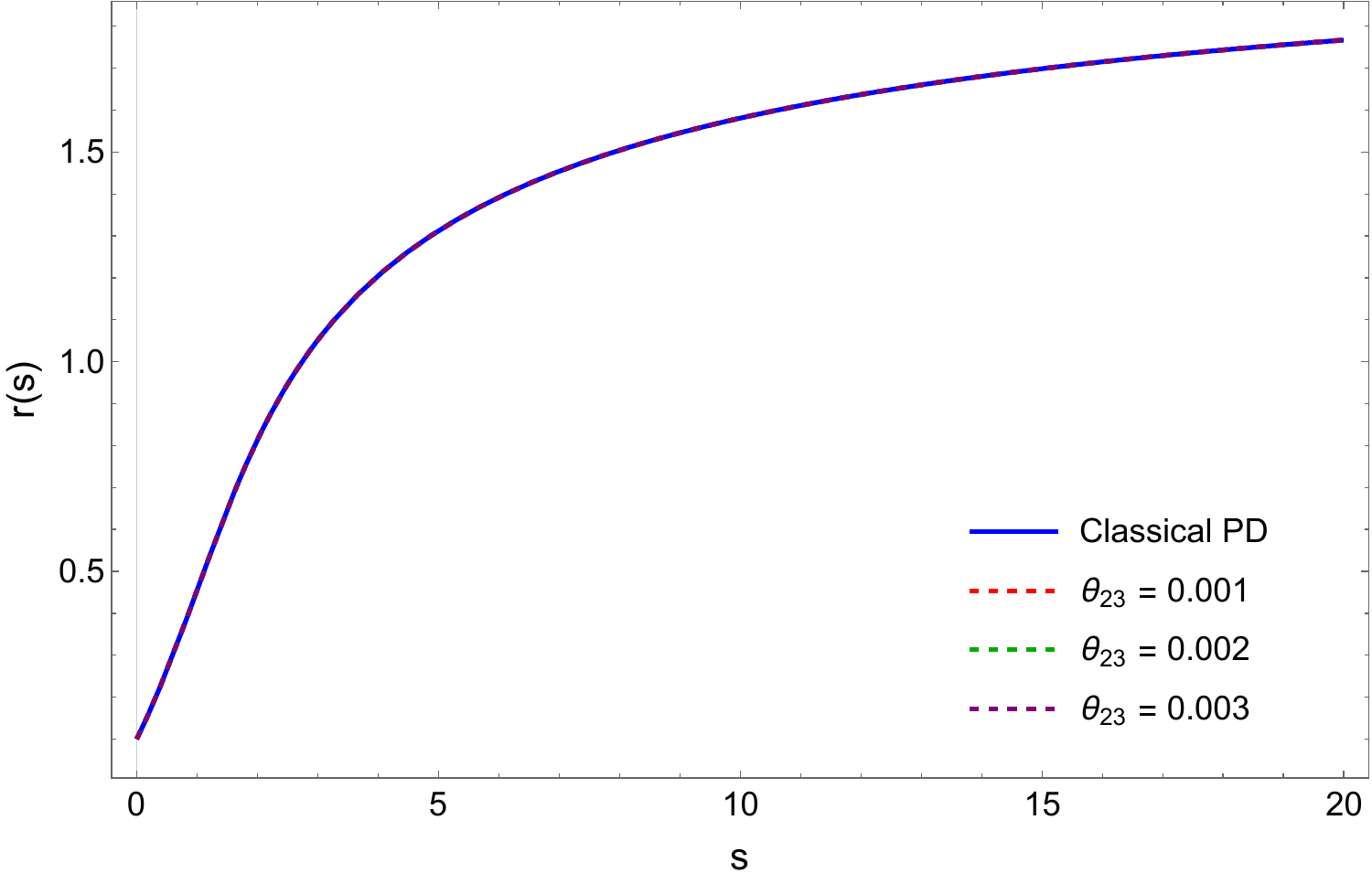}
		\caption{Massive: $r(s)$}
	\end{subfigure}
	\hfill
	\begin{subfigure}[b]{0.45\textwidth}
		\centering
		\includegraphics[width=\linewidth]{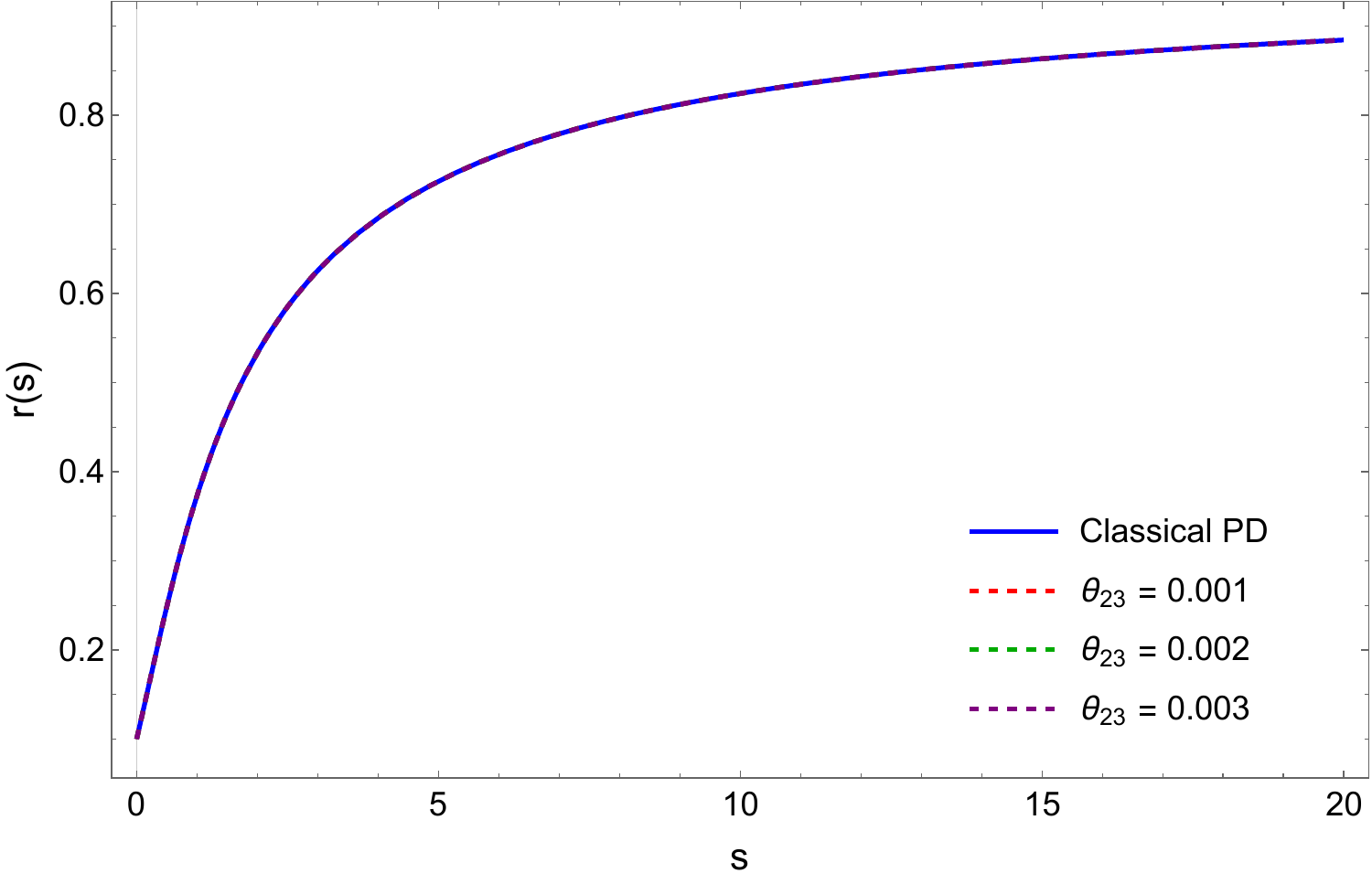}
		\caption{Massless: $r(s)$}
	\end{subfigure}
	
	\vspace{0.05cm}
	
	\begin{subfigure}[b]{0.45\textwidth}
		\centering
		\includegraphics[width=\linewidth]{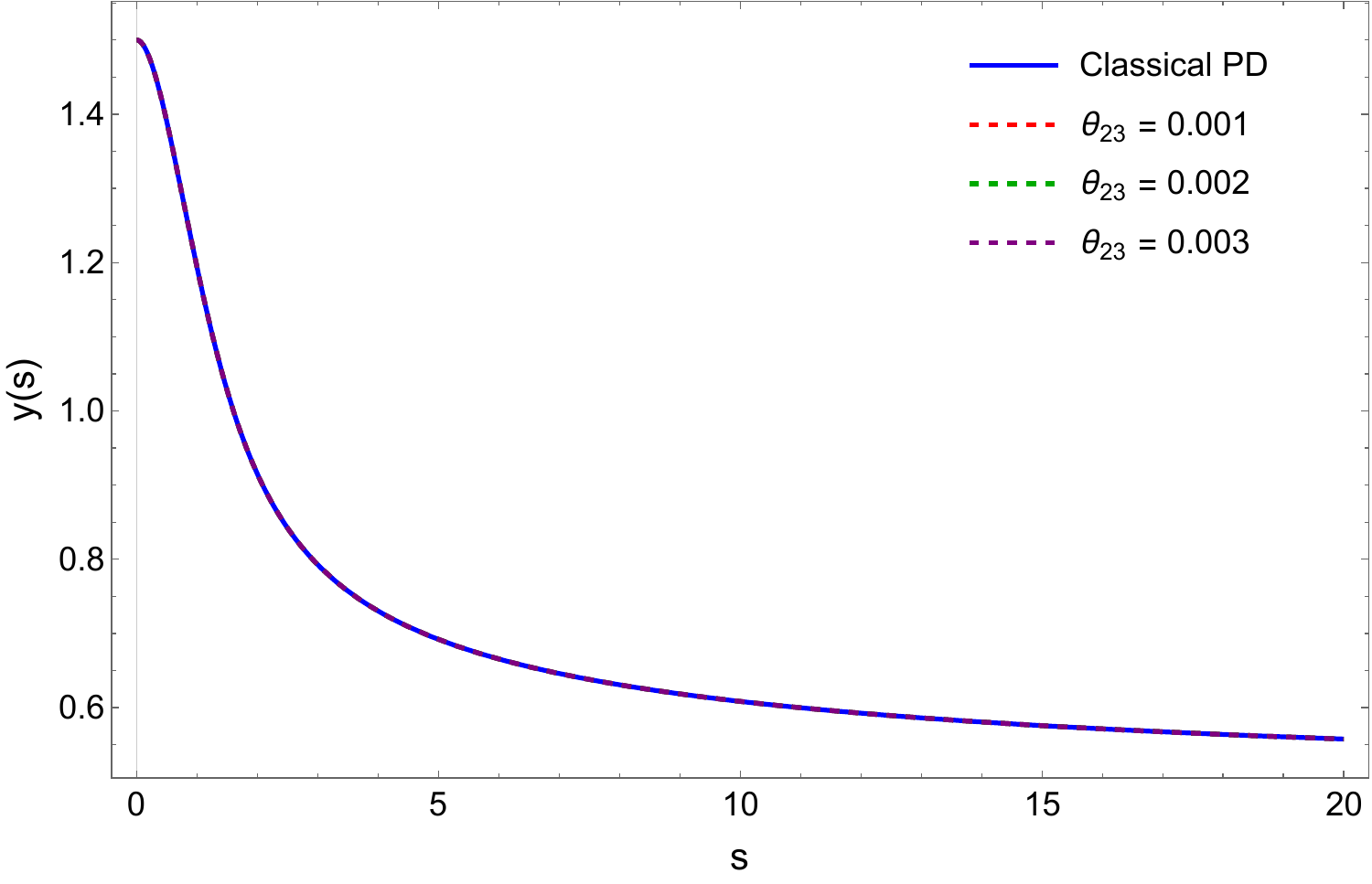}
		\caption{Massive: $y(s)$}
	\end{subfigure}
	\hfill
	\begin{subfigure}[b]{0.45\textwidth}
		\centering
		\includegraphics[width=\linewidth]{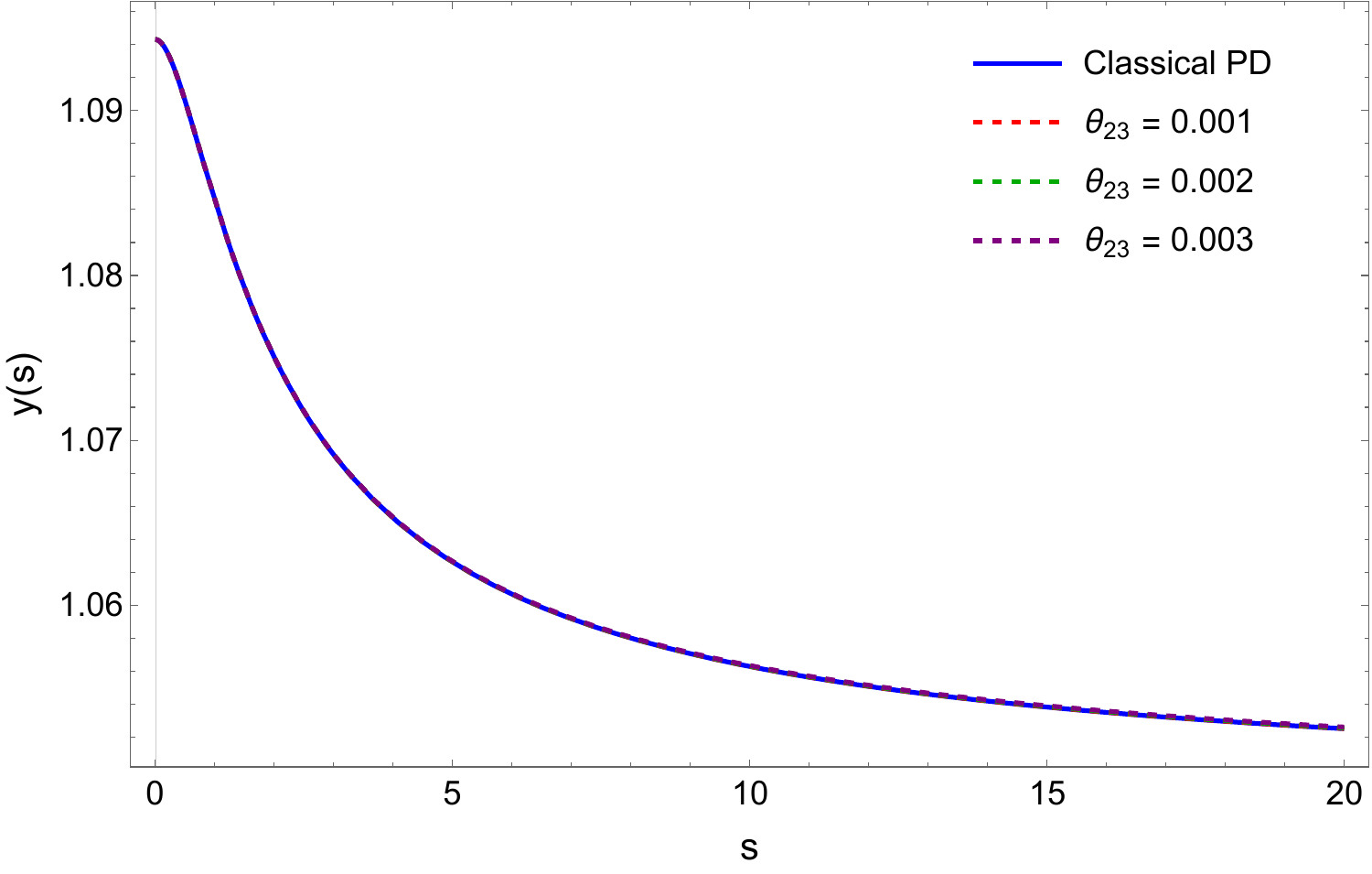}
		\caption{Massless: $y(s)$}
	\end{subfigure}
	
	\vspace{0.05cm}
	
	\begin{subfigure}[b]{0.44\textwidth}
		\centering
		\includegraphics[width=\linewidth]{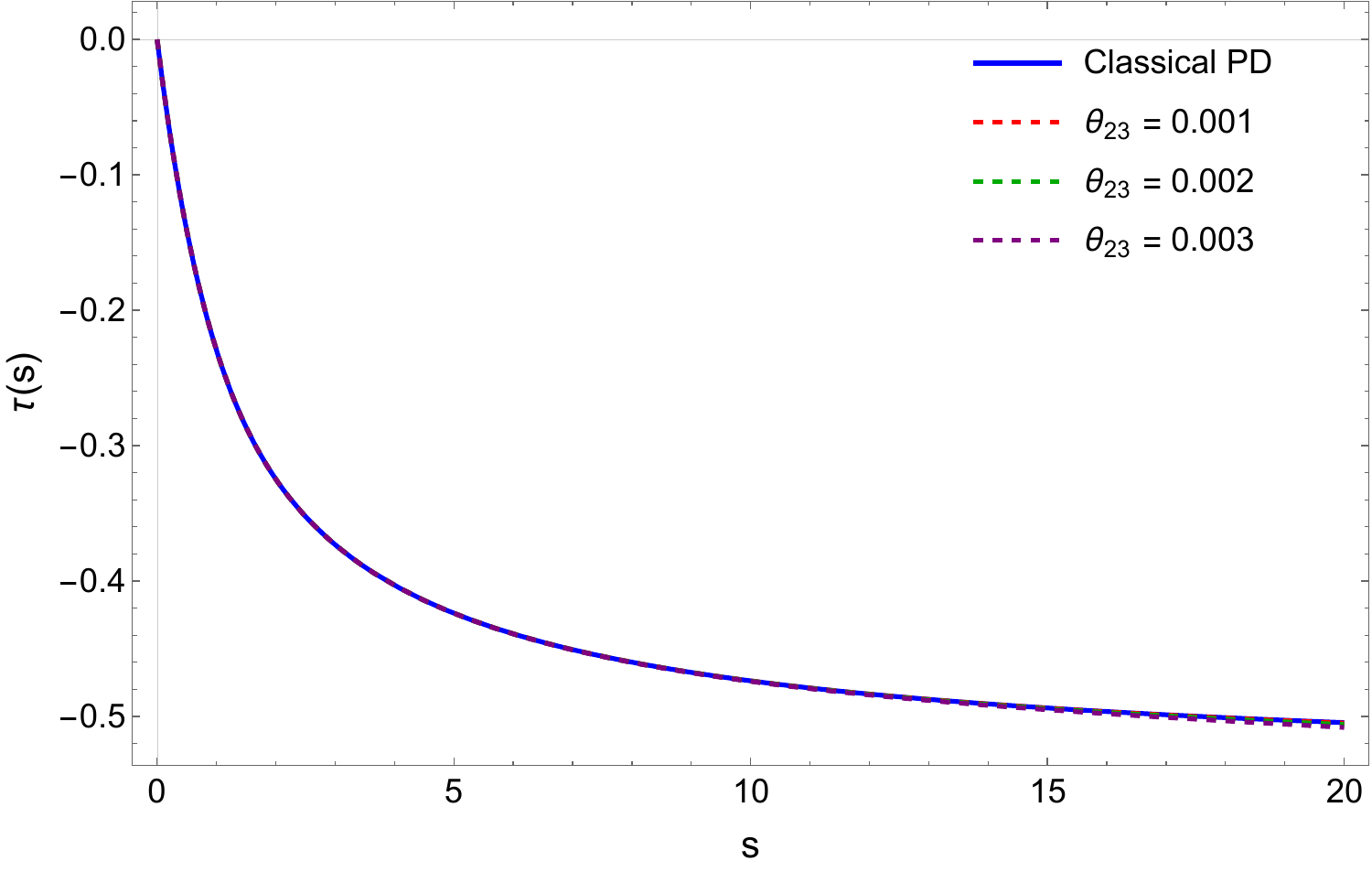}
		\caption{Massive: $\tau(s)$}
	\end{subfigure}
	\hfill
	\begin{subfigure}[b]{0.44\textwidth}
		\centering
		\includegraphics[width=\linewidth]{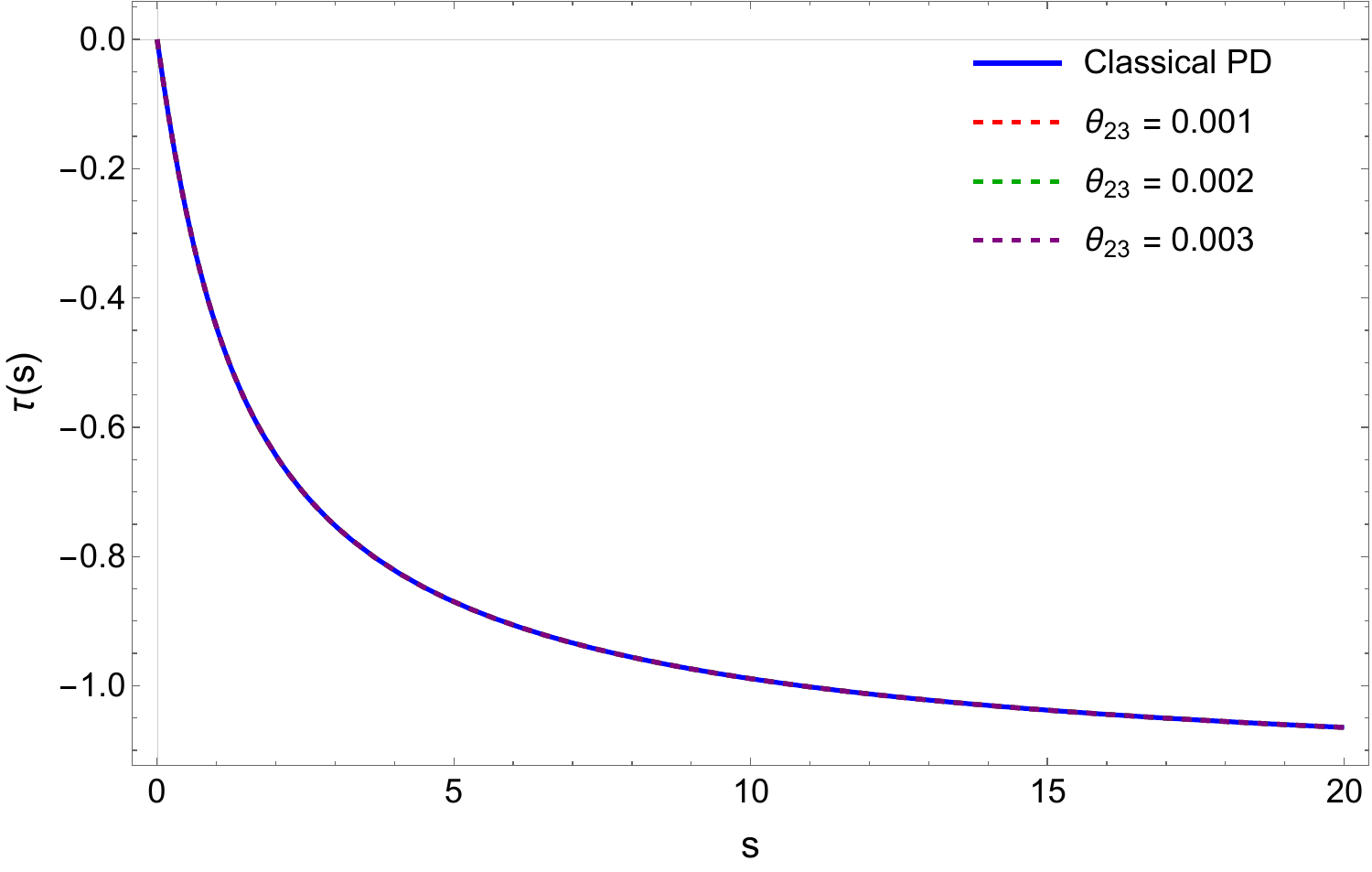}
		\caption{Massless: $\tau(s)$}
	\end{subfigure}
	
	\vspace{0.05cm}
	
	\begin{subfigure}[b]{0.44\textwidth}
		\centering
		\includegraphics[width=\linewidth]{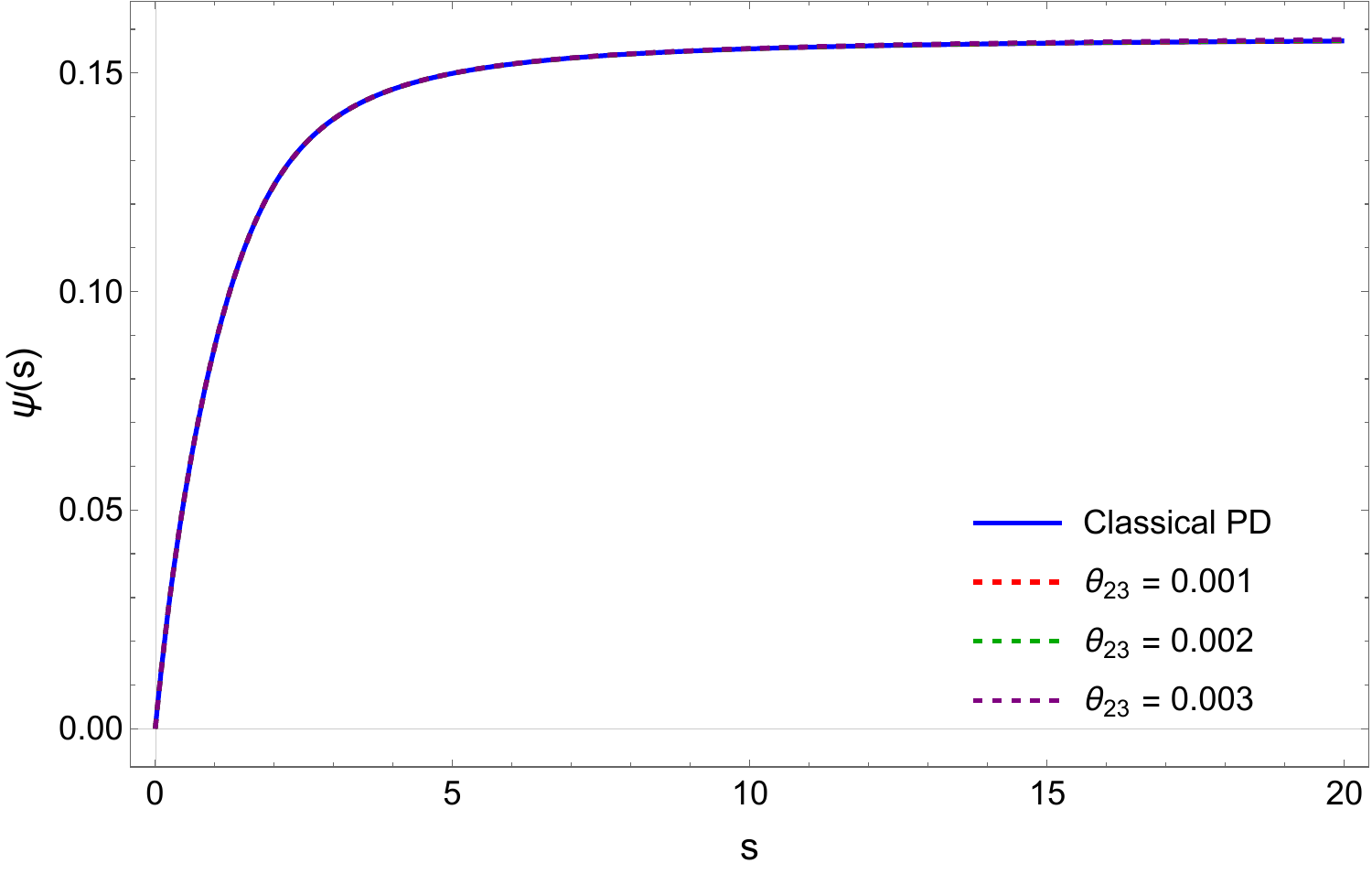}
		\caption{Massive: $\psi(s)$}
	\end{subfigure}
	\hfill
	\begin{subfigure}[b]{0.44\textwidth}
		\centering
		\includegraphics[width=\linewidth]{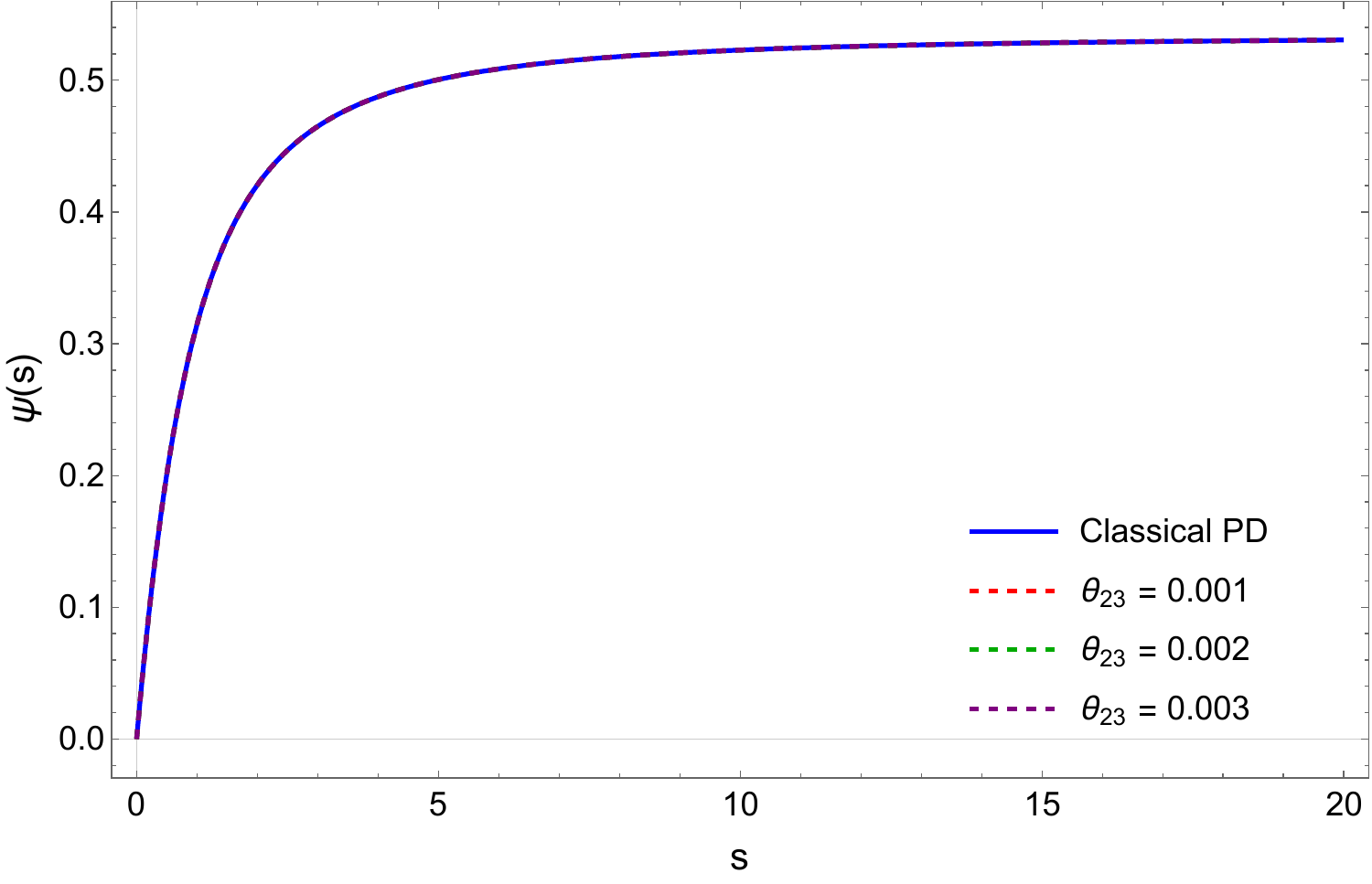}
		\caption{Massless: $\psi(s)$}
	\end{subfigure}
	\captionsetup{font=footnotesize}
	\caption{Numerical evolution of the coordinate
		trajectories $r(s)$, $y(s)$, $\tau(s)$, and
		$\psi(s)$ for massive (left column) and massless
		(right column) test particles in classical and
		non-commutative Plebański--Demiański spacetimes
		for different values of $\theta_{23}$.}
	
	\label{fig:trajectories-comparison}
\end{figure}

\begin{figure}[p]
	\centering
	
	\begin{subfigure}[b]{0.45\textwidth}
		\centering
		\includegraphics[width=\linewidth]{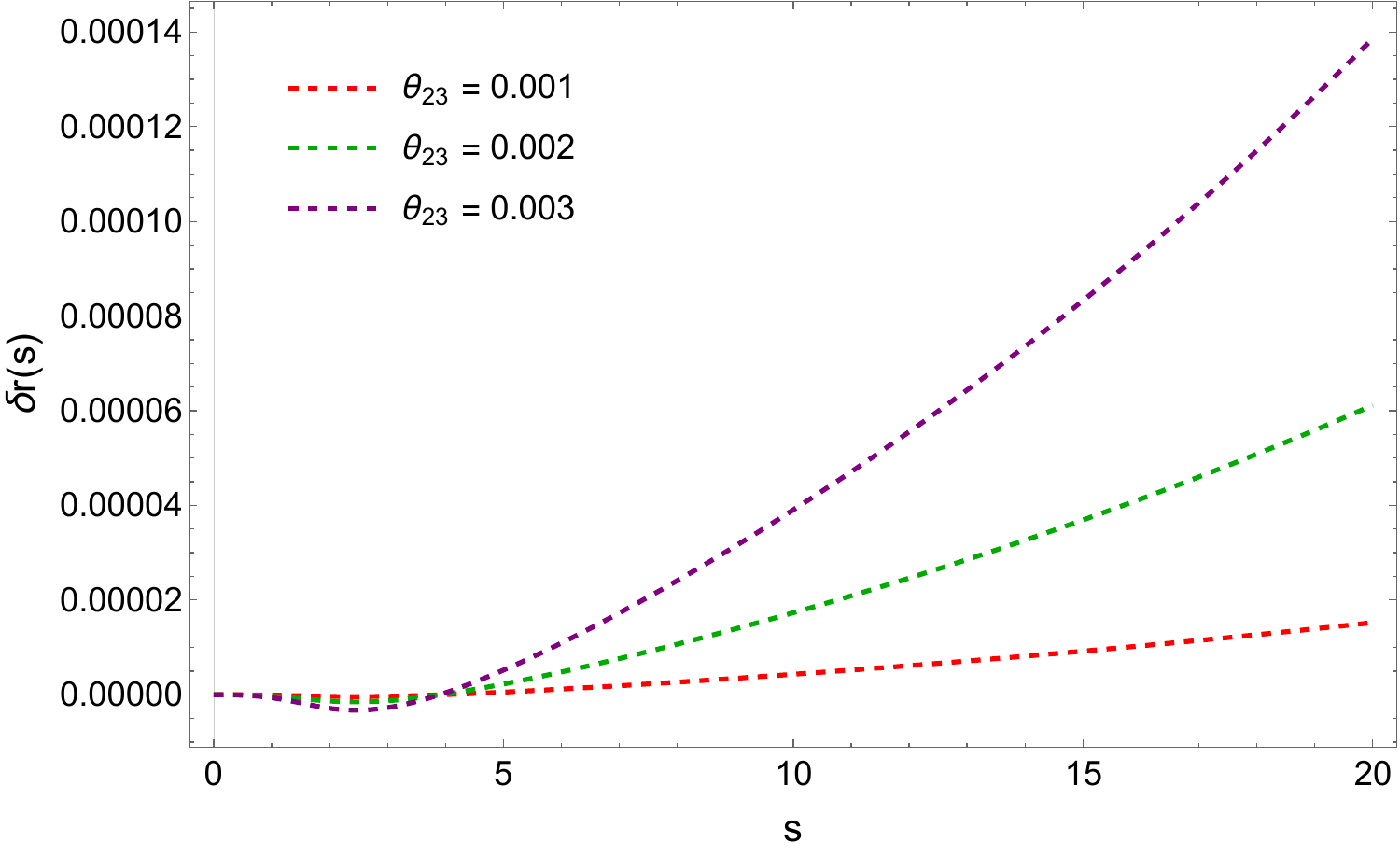}
		\caption{Massive: $\delta r(s)$}
	\end{subfigure}
	\hfill
	\begin{subfigure}[b]{0.45\textwidth}
		\centering
		\includegraphics[width=\linewidth]{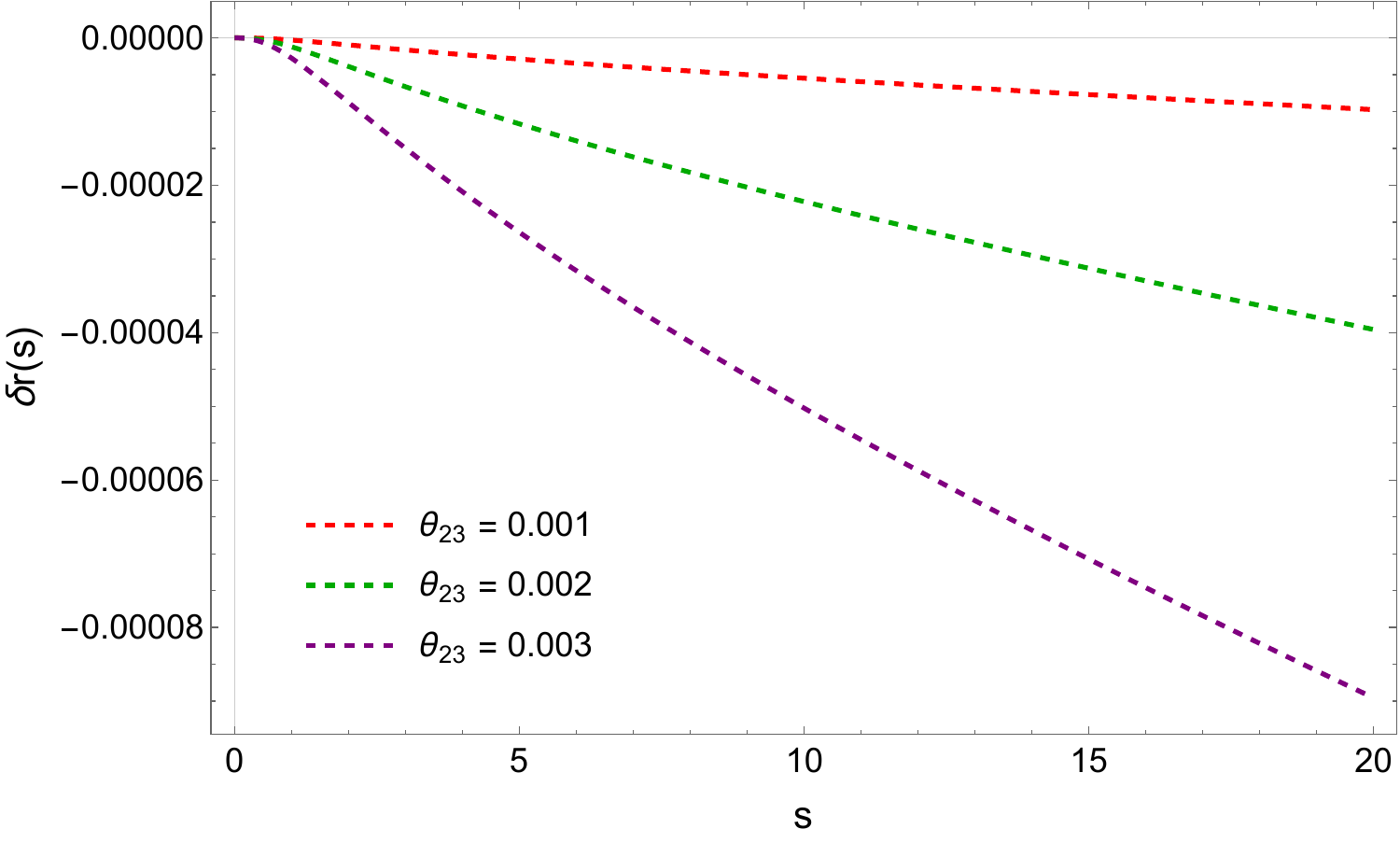}
		\caption{Massless: $\delta r(s)$}
	\end{subfigure}
	
	\vspace{0.05cm}
	
	\begin{subfigure}[b]{0.45\textwidth}
		\centering
		\includegraphics[width=\linewidth]{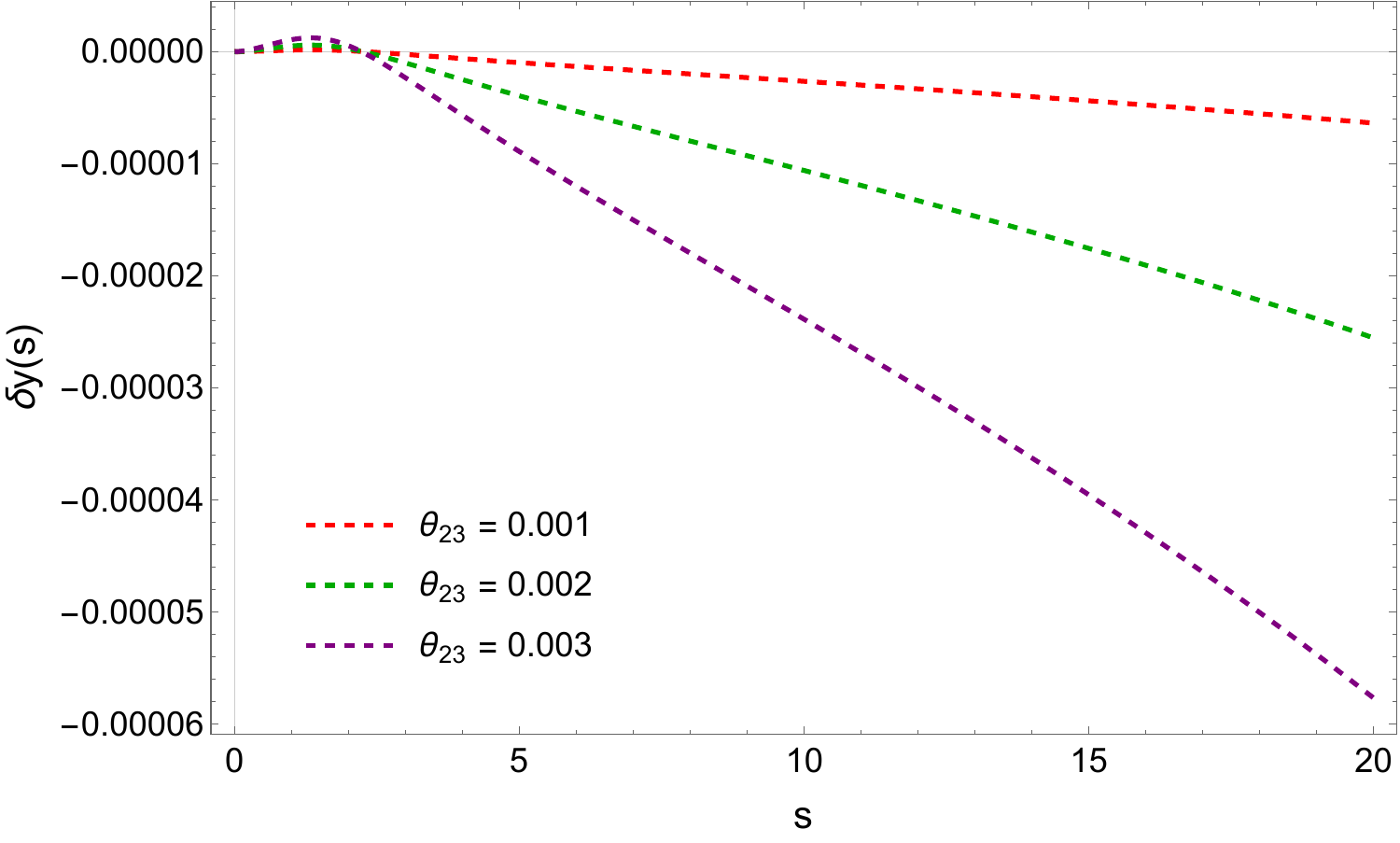}
		\caption{Massive: $\delta y(s)$}
	\end{subfigure}
	\hfill
	\begin{subfigure}[b]{0.45\textwidth}
		\centering
		\includegraphics[width=\linewidth]{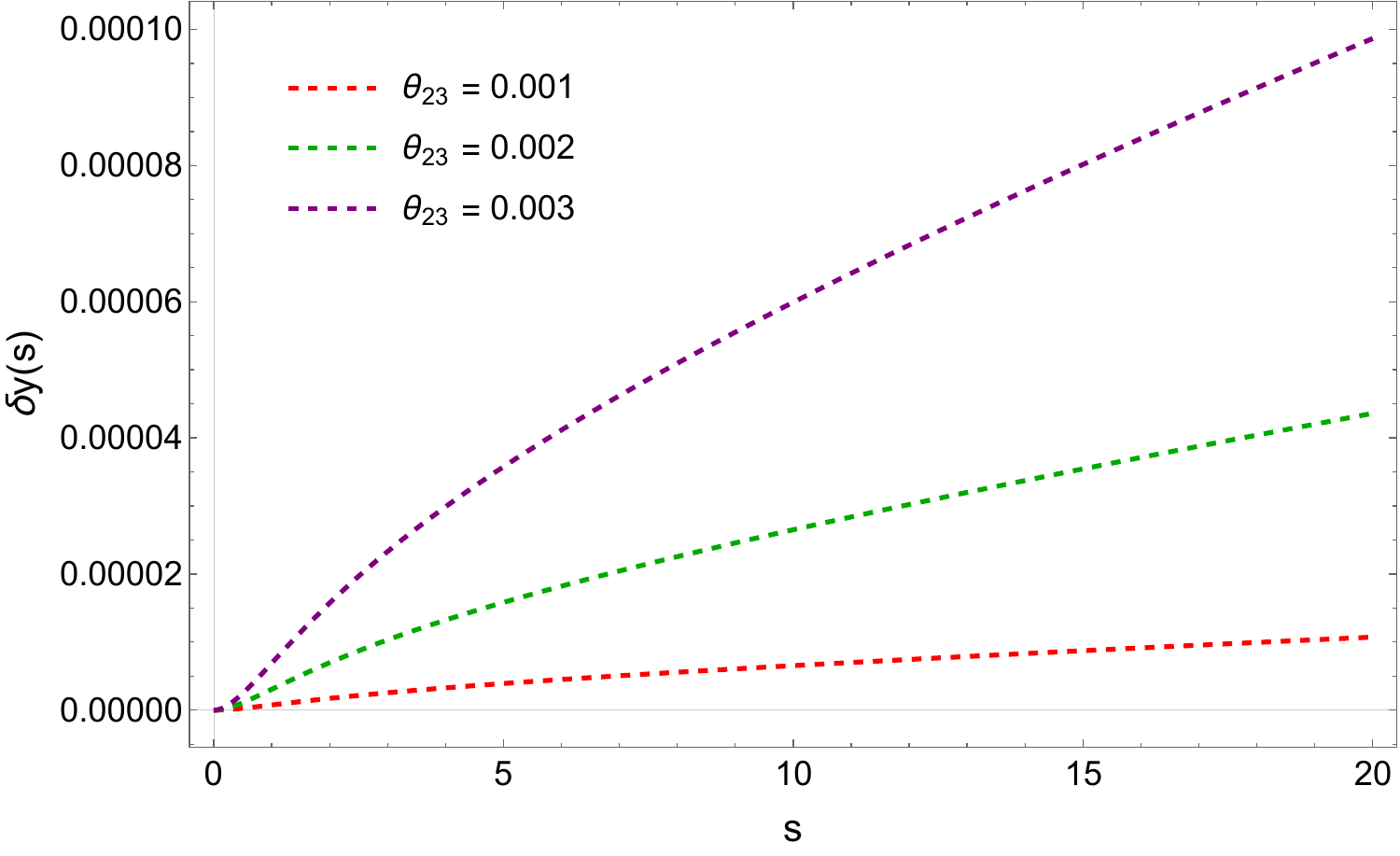}
		\caption{Massless: $\delta y(s)$}
	\end{subfigure}
	
	\vspace{0.05cm}
	
	\begin{subfigure}[b]{0.45\textwidth}
		\centering
		\includegraphics[width=\linewidth]{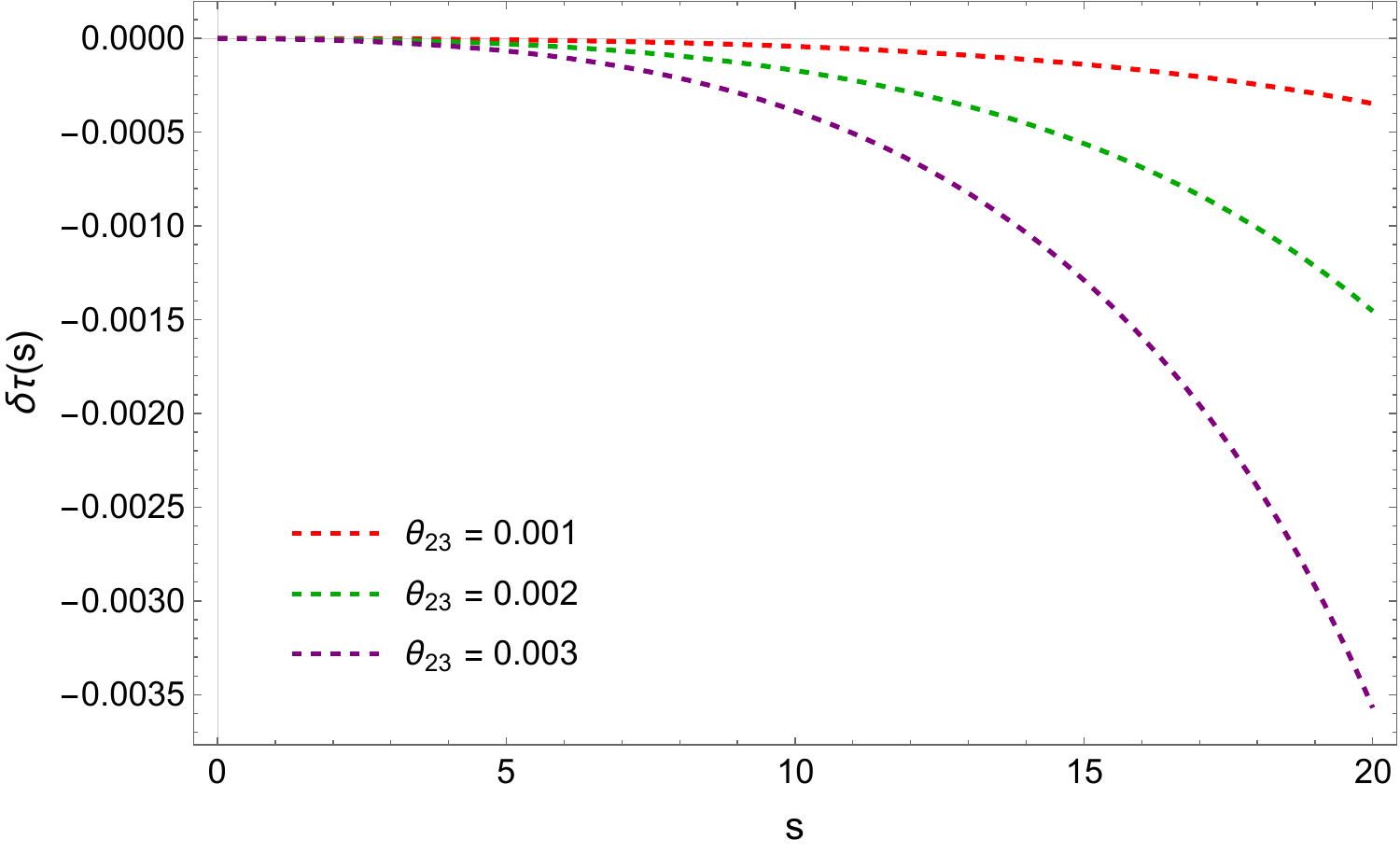}
		\caption{Massive: $\delta\tau(s)$}
	\end{subfigure}
	\hfill
	\begin{subfigure}[b]{0.45\textwidth}
		\centering
		\includegraphics[width=\linewidth]{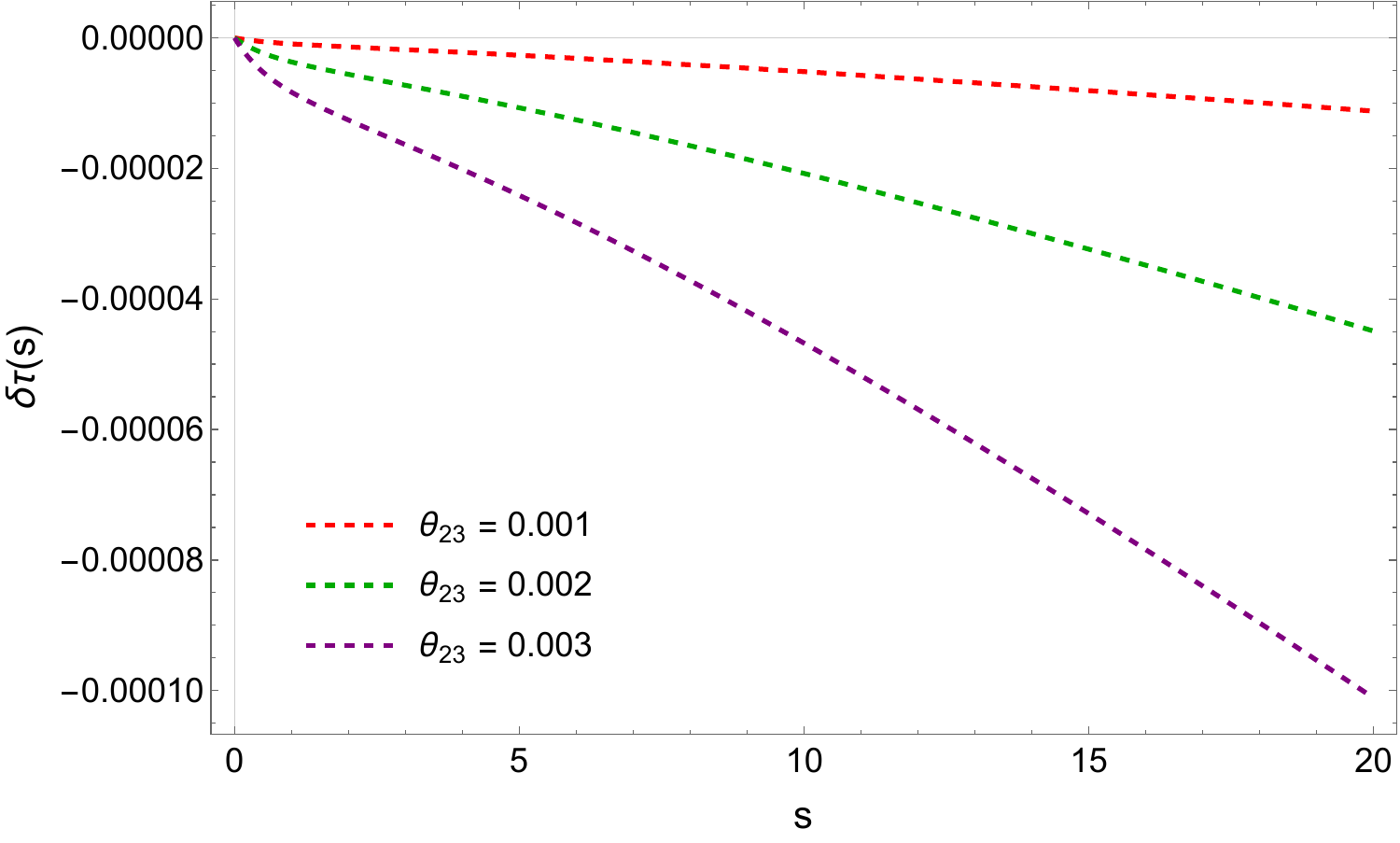}
		\caption{Massless: $\delta\tau(s)$}
	\end{subfigure}
	
	\vspace{0.05cm}
	
	\begin{subfigure}[b]{0.45\textwidth}
		\centering
		\includegraphics[width=\linewidth]{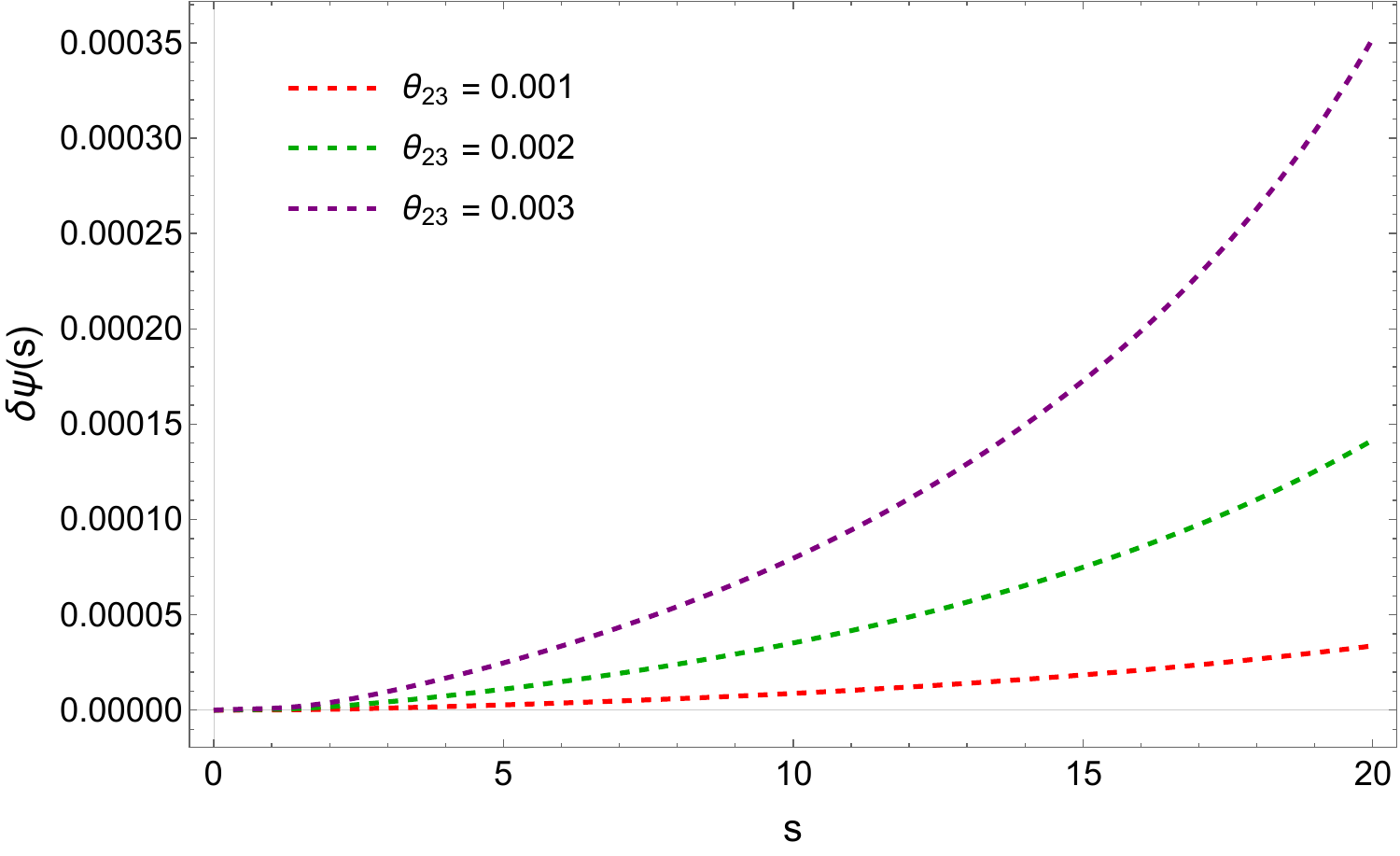}
		\caption{Massive: $\delta\psi(s)$}
	\end{subfigure}
	\hfill
	\begin{subfigure}[b]{0.45\textwidth}
		\centering
		\includegraphics[width=\linewidth]{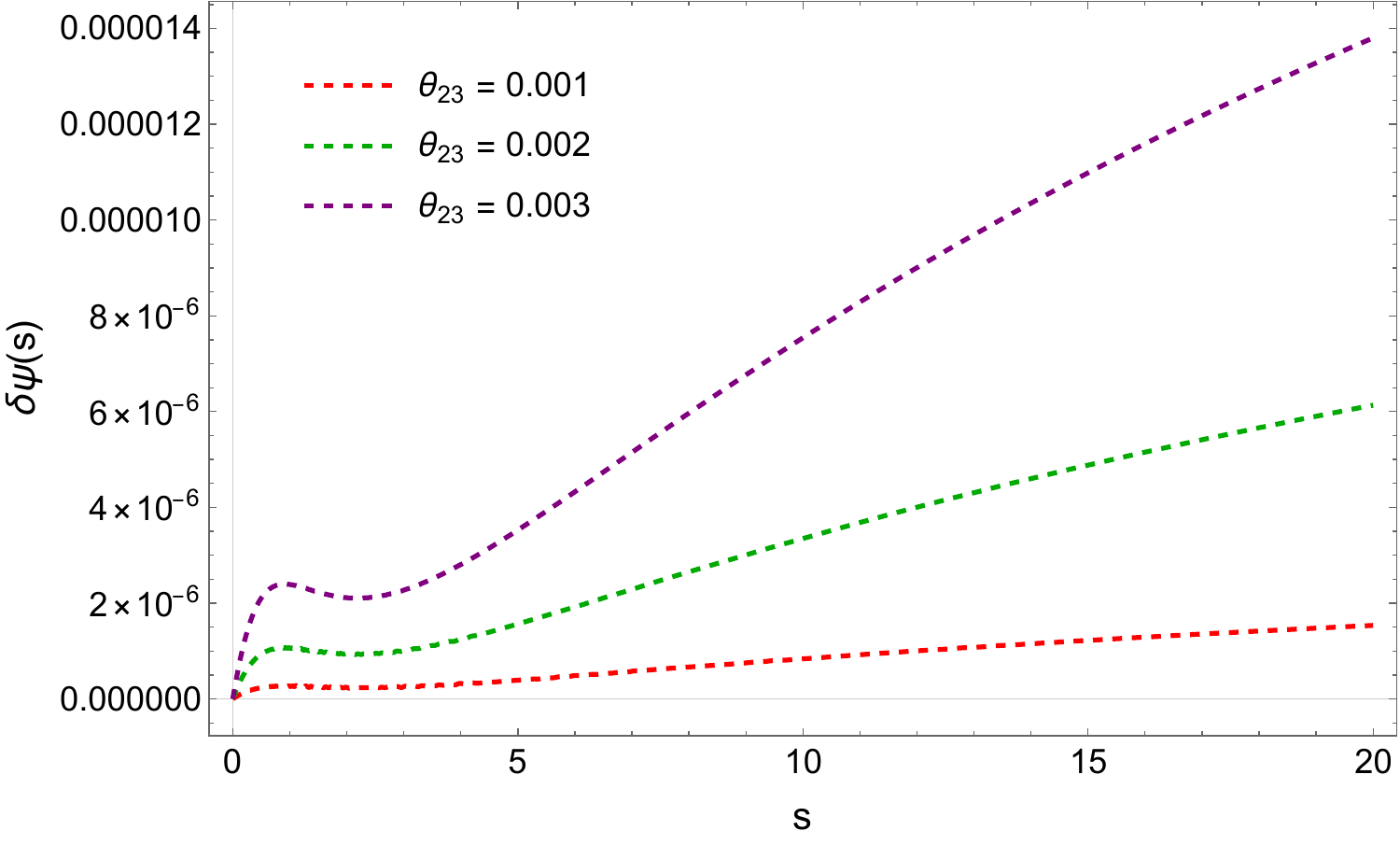}
		\caption{Massless: $\delta\psi(s)$}
	\end{subfigure}
	\captionsetup{font=footnotesize}
	\caption{Non-commutative deviations of the
		coordinate trajectories, defined by
		$\delta x^\mu(s)$,
		for massive (left column) and massless
		(right column) test particles in
		Plebański--Demiański spacetimes.
		Different curves correspond to
		$\theta_{23}=0.001,\ 0.002,\ 0.003$.}
	
	\label{fig:deviations-comparison}
\end{figure}

\subsection{Numerical evolution of massive and massless particles}
\label{sec:numerical_evolution}

Figures~\ref{fig:trajectories-comparison} and
\ref{fig:deviations-comparison} illustrate the numerical
evolution of test-particle trajectories and their
non-commutative deviations, respectively, in classical
and non-commutative Pleba\'nski--Demia\'nski (PD)
spacetimes. For both massive and massless particles, we consider
$k=e=\Lambda=n=0$ and $m=\epsilon=1$ as the PD
spacetime parameters, together with four values of
the non-commutativity parameter,
$\theta_{23}=0,\ 0.001,\ 0.002,\ 0.003$.
The case $\theta_{23}=0$ corresponds to the classical
PD spacetime. In both figures, the left column corresponds to
massive particles, while the right column corresponds
to massless particles. The four rows represent the
coordinate components $r(s)$, $y(s)$, $\tau(s)$,
and $\psi(s)$. Figure~\ref{fig:trajectories-comparison} shows the
evolution of these coordinate functions, whereas
Figure~\ref{fig:deviations-comparison} presents their
deviations from the corresponding classical
trajectories, defined as
\begin{equation}
	\delta x^\mu(s)
	=
	x^\mu_{\mathrm{NC}}(s)
	-
	x^\mu_{\mathrm{classical}}(s).
	\label{eq:trajectory_deviation}
\end{equation}This arrangement allows us to compare the massive
and massless trajectories directly and to identify
the dependence of their non-commutative corrections
on the coordinate component and the
non-commutativity parameter.

\subsubsection{Massive Particles}

The left column of
Figure~\ref{fig:trajectories-comparison}
presents the numerical evolution of massive test
particles. The radial coordinate $r(s)$ increases
monotonically, with a progressively decreasing
growth rate, while $y(s)$ decreases rapidly at
the beginning of the evolution and subsequently
approaches a more slowly varying regime. Meanwhile, the coordinate $\tau(s)$ decreases monotonically, whereas $\psi(s)$ increases and
gradually approaches a nearly constant value.
The trajectories obtained for different values
of $\theta_{23}$ almost overlap with the
classical solutions, indicating that the
non-commutative corrections remain relatively
small compared with the overall coordinate
evolution within the considered parameter range.

To make these corrections more apparent, the
left column of
Figure~\ref{fig:deviations-comparison}
displays the differences between the
non-commutative and classical solutions.
These plots reveal deviations that are
difficult to distinguish in the original
coordinate trajectories. In particular, the radial deviation
$\delta r(s)$ becomes positive and increases
during the later stages of the evolution,
indicating that the non-commutative corrections
lead to a larger radial coordinate than in
the classical case. Conversely, $\delta y(s)$ and $\delta\tau(s)$
become negative, while $\delta\psi(s)$ remains
positive and increases with the evolution
parameter. Therefore, the non-commutative
corrections affect the different coordinate
components in distinct ways, rather than
producing a uniform displacement of the
entire trajectory. Another important feature is the dependence
of these deviations on the non-commutativity
parameter. For all four coordinate components,
the magnitude of the corrections generally
increases as $\theta_{23}$ increases from
$0.001$ to $0.003$. Furthermore, the deviations do not necessarily
evolve linearly with $s$. In particular,
the radial and angular deviations exhibit
increasingly pronounced departures from
the classical solutions as the evolution
proceeds. This behaviour indicates that
even relatively small modifications of
the spacetime geometry can accumulate along
the particle trajectories, producing more
noticeable differences at later stages.

\subsubsection{Massless Particles}

The right column of
Figure~\ref{fig:trajectories-comparison}
shows the corresponding numerical evolution
of massless test particles. The overall qualitative behaviour of the
coordinate functions is similar to that
observed in the massive case. The radial
coordinate $r(s)$ increases, while $y(s)$
and $\tau(s)$ decrease, and $\psi(s)$
increases toward a slowly varying regime. As in the massive case, the classical and
non-commutative trajectories remain nearly
indistinguishable when plotted together,
reflecting the relatively small magnitude
of the non-commutative corrections.

However, the right column of
Figure~\ref{fig:deviations-comparison}
reveals several notable distinctions. In contrast to the massive case, the radial
deviation $\delta r(s)$ is negative and
decreases with increasing $s$, indicating
that the non-commutative radial coordinate
is smaller than its classical counterpart. The deviation $\delta y(s)$ is positive
and increases during the evolution, whereas
$\delta\tau(s)$ remains negative. The angular deviation $\delta\psi(s)$ is
positive and generally increases, although
a small non-monotonic feature can be observed
at the beginning of the evolution. These results demonstrate that the
non-commutative modifications of the
coordinate trajectories depend on the
particle trajectory and the dynamical
conditions under consideration. A direct comparison of the left and right
columns of Figure~\ref{fig:deviations-comparison}
shows that the non-commutative corrections
can differ not only in magnitude but also
in sign. Most notably, the radial and $y$-coordinate
deviations exhibit opposite signs in the
massive and massless cases, whereas the
corrections to $\tau(s)$ and $\psi(s)$
have the same signs. Moreover, the magnitudes and evolution
profiles of the deviations are different.
Consequently, the effects of
non-commutativity cannot be characterized
by a single universal correction to all
particle trajectories.

\subsubsection{Dependence on the Non-commutativity Parameter}

As illustrated in
Figure~\ref{fig:deviations-comparison},
in both the massive and massless cases,
increasing the value of $\theta_{23}$
generally enhances the deviations from
the classical trajectories. This behaviour is consistent with the
perturbative structure of the
non-commutative metric
\begin{equation}
	\tilde{g}_{\mu\nu}
	=
	g_{\mu\nu}
	+
	(\theta_{23})^2 h_{\mu\nu}
	+
	\mathcal{O}\bigl((\theta_{23})^4\bigr),
\end{equation}
whose leading corrections arise at quadratic order in the non-commutativity parameter.
Accordingly, for sufficiently small values
of $\theta_{23}$, one expects the
corresponding corrections to the
trajectories to exhibit a leading
quadratic dependence on this parameter,
provided that the initial data and
other physical parameters are
specified consistently. The numerical results qualitatively
support this expectation, as larger
values of $\theta_{23}$ produce more
pronounced deviations. In addition, the nontrivial evolution
of the difference curves indicates
that the corrections depend on the
instantaneous particle position and
on the underlying geometry, rather
than representing a constant shift
of the classical solutions.

\subsubsection{Role of the Initial Conditions and the On-Shell Constraint}

In our numerical analysis, the following
initial conditions are selected:
\begin{equation}
	\left\{
	\begin{aligned}
		&r(0)=0.00000,\quad \dot{r}(0)=0.28745,
		\quad y(0)=1.50000,\quad \dot{y}(0)=0.00000,\\
		&\tau(0)=0.00000,\quad \psi(0)=0.00000,
		\qquad \text{(massive particles)},\\[4pt]
		&\text{or}\\[4pt]
		&r(0)=0.00000,\quad \dot{r}(0)=0.28745,
		\quad y(0)=1.09431,\quad \dot{y}(0)=0.00000,\\
		&\tau(0)=0.00000,\quad \psi(0)=0.00000,
		\qquad \text{(massless particles)}.
	\end{aligned}
	\right.
	\label{eq:numerical_initial_conditions}
\end{equation}
These initial conditions are chosen such
that the corresponding on-shell constraints
are satisfied within a numerical tolerance
of $10^{-5}$. In particular, the initial values of
$y(0)$ differ between the massive and
massless cases. Since the geodesic equations depend
explicitly on the spacetime coordinates
and their derivatives, such differences
in the initial data can affect the
subsequent evolution and the resulting
non-commutative corrections. Therefore, the differences between
the left and right columns of
Figures~\ref{fig:trajectories-comparison}
and \ref{fig:deviations-comparison}
should not be attributed exclusively
to the particle mass or causal character
of the trajectories; they also reflect
the choice of admissible initial conditions.

Overall, these numerical results demonstrate
that {\itshape non-commutative corrections, although
	small in the considered parameter range,
	can produce systematic and increasingly
	noticeable deviations from classical
	PD trajectories. Their effects depend on the
	non-commutativity parameter, the coordinate
	component under consideration, and the
	initial conditions imposed on the
	particle motion. The comparison between massive and massless
	particles further illustrates the
	sensitivity of geodesic evolution to the
	underlying spacetime geometry and the
	corresponding on-shell constraints.}

\section{Conclusion}\label{conclusion}
In our paper, we explore the non-commutative effects in Kerr and Plebański–Demiański spacetime. To accommodate the non-commutative formulation of gravity, we extend the gauge group from \(SL(2,\mathbb{C})\) to \(GL(2,\mathbb{C})\), and calculate the deformed tetrad $\hat{e}^a_{\mu5}$ on new matrix basis components $\gamma_a\gamma_5$ and metrics $g_{\mu\nu}$ in both spacetimes. 

For the non-commutative Kerr spacetime in Boyer–Lindquist coordinates, our main findings can be summarized as follows:
\begin{enumerate}
	\renewcommand{\labelenumi}{(\roman{enumi})}
	
	\item \textbf{Event horizon and black hole thermodynamics.}
	Non-commutative effects modify the horizon structure,
	shifting the classical horizon radii $r_\pm$ to
	$\hat{r}_\pm$. We explicitly derive the corrections to
	the surface gravity, Hawking temperature, horizon area
	and entropy, and identify the origin of the near-horizon
	poles in their second-order perturbative expressions.
	These singularities reveal the non-interchangeability
	of the commutative and near-horizon limits.
	By controlling their relative rates of convergence,
	we propose a possible resolution that makes it possible for the
	classical Kerr thermodynamic quantities to be
	smoothly recovered.
	
	\item \textbf{Penrose-process efficiency}. For an extremal Kerr black hole, we find that non-commutative effects reduce the maximum efficiency of rotational energy extraction below the classical limit of approximately \(20.7017\%\). This suppression arises from the deformation of the spacetime metric, demonstrating how non-commutative geometry modifies the energetics of the Penrose process.
	
	\item \textbf{Implications for primordial black holes}. Applying our results to primordial black holes formed near the end of the reheating epoch, we estimate relative corrections to the maximum Penrose efficiency of order \(10^{-26}\) and \(10^{-27}\) under the \(1\sigma\) and \(2\sigma\) constraints, respectively. These extremely small corrections suggest that the non-commutative effects considered here have a negligible impact on energy extraction in this early-Universe scenario.
	
	\item \textbf{Kinematic constraints on particle masses}. By incorporating the on-shell relations together with energy and angular momentum conservation, we determine the allowed mass configurations of particles involved in the Penrose process. Our numerical analysis indicates that non-commutative corrections slightly shift the admissible mass region toward larger values, allowing a modest extension of the mass range compared with the classical Kerr geometry.
	
\end{enumerate}

For the non-commutative Plebański–Demiański spacetime, our main findings can be summarized as follows:
\begin{enumerate}
	\renewcommand{\labelenumi}{(\roman{enumi})}
	\item \textbf{Geodesic dynamics and on-shell constraints}. We derive the equations governing test-particle motion in the deformed PD geometry using the Euler–Lagrange formalism. The resulting system consists of two first-order and two coupled second-order differential equations, supplemented by the mass-shell condition, which is preserved throughout the geodesic evolution.
	
	\item \textbf{Massive and massless particle trajectories}. Numerical comparisons with the classical PD spacetime reveal distinct responses to non-commutative corrections. In particular, the radial and \(y\)-coordinate deviations exhibit opposite signs for massive and massless particles, whereas the corrections to the remaining coordinates follow similar qualitative trends. This demonstrates that the influence of non-commutativity on particle motion is not universal.
	
	\item \textbf{Dependence on the non-commutativity parameter}. The deviations from classical trajectories generally become more pronounced as the non-commutativity parameter \(\theta_{23}\) increases, consistent with the leading quadratic corrections to the spacetime metric. Although these effects remain small within the parameter range considered, they can become increasingly noticeable along the particle trajectories.
	
	\item \textbf{Effect of initial conditions}. The numerical evolution also depends on the choice of initial conditions satisfying the on-shell constraint. Consequently, differences between massive and massless trajectories reflect both their distinct dynamical properties and the corresponding admissible initial data.
	\end{enumerate}

Overall, our findings highlight the potential significance of non-commutative geometric effects in modifying the gravitational description of black holes and reveal their implications for the associated astrophysical phenomena, offering new insights into gravitational physics beyond the classical framework of general relativity.
\section{Discussion}\label{discussion}

Our work opens up several unexplored aspects for further investigation and
discussion. One particularly interesting question concerns the
diffeomorphism covariance of the non-commutatively deformed metric.
Specifically, it remains to be investigated whether the metric
obtained through the Seiberg--Witten map transforms according to
the conventional tensorial transformation law under a change
of coordinates
\begin{equation}
	\hat{g}'_{\alpha\beta}
	=
	\frac{\partial x^\mu}{\partial x'^\alpha}
	\frac{\partial x^\nu}{\partial x'^\beta}
	\hat{g}_{\mu\nu}.
	\label{eq:NC_diffeomorphism}
\end{equation}
A possible approach to addressing this question is to consider the transformation from Boyer-Lindquist coordinates to ingoing Kerr coordinates, defined by
\begin{equation}
	\mathrm{d}v = \mathrm{d}t + \frac{r^2+a^2}{\Delta}\,\mathrm{d}r,
	\qquad
	d\tilde{\phi}
	= \mathrm{d}\phi + \frac{a}{\Delta}\,\mathrm{d}r.
	\label{eq:ingoing_Kerr}
\end{equation}
Starting from the classical Kerr metric expressed in ingoing
coordinates, one can apply the same Seiberg--Witten map procedure
to construct the deformed tetrad fields and the corresponding
non-commutative metric,
\begin{equation}
	\hat{g}'_{\mu\nu}
	=
	g'_{\mu\nu}
	-
	\eta_{ab}
	\hat{e}'{}^{a}_{\mu 5}
	\hat{e}'{}^{b}_{\nu 5}.
	\label{eq:NC_ingoing_metric}
\end{equation}
The resulting metric can then be compared with the metric obtained by directly transforming the non-commutatively deformed Kerr metric in Boyer-Lindquist coordinates through the
corresponding Jacobian matrix. Such a comparison would provide a concrete test of the compatibility between the non-commutative deformation procedure and ordinary coordinate transformations, thereby helping to clarify the realization of diffeomorphism covariance within the present gauge-theoretic framework.

Since the non-commutatively deformed metric (\ref{deformed metric}) has already been
derived in the present work, another natural extension would be to
investigate the effects of non-com\-mu\-ta\-ti\-vi\-ty on the photon
sphere and black hole shadow. Related investigations have
been carried out by Heidari et al.~\cite{Heidari2024},
who studied the effects of non-commutativity on the
quasinormal modes, scattering properties, and shadow of
a Schwarzschild black hole within a different theoretical
framework. The photon sphere is associated with unstable
circular null geodesics, whose radii can be determined
from the conditions imposed on the effective radial
potential. These critical photon trajectories also
play a central role in determining the black hole shadow,
whose boundary is obtained by identifying the critical
impact parameters separating photon capture from escape.
For rotating black holes, such as Kerr, the shadow is
generally characterized by a family of unstable spherical
photon orbits and depends on both the black hole spin
and the observer's inclination angle. Incorporating non-commutative corrections into the metric
may modify the effective potential governing photon motion, thereby shifting the critical photon orbits and altering the size and shape of the black hole shadow. In particular, the corrections could introduce additional distortions or changes in the shadow's characteristic observables,
such as its apparent size and asymmetry. Investigating these effects within the Seiberg--Witten map approach and the extended $GL(2,\mathbb{C})$ gauge formulation
would provide a further characterization of the optical properties of non-commutatively deformed black holes. Moreover, comparing the resulting shadow observables
with their classical counterparts could offer a possible
connection between non-commutative gravitational effects
and black hole imaging observations, although the
detectability of such corrections would require a
dedicated quantitative analysis.

Another point that deserves to be discussed is the observation problem. Our results (in Figure~\ref{tab:PBH_reheating}) show that the non-commutative correction to the Penrose energy extraction efficiency is estimated to be of order $10^{-26}$,
indicating an extremely small deviation from the classical
prediction that would be challenging to detect observationally, like a perturbation.
Nevertheless, several approaches have been proposed to explore
the possible observational signatures of non-commutative
gravitational effects, although their theoretical frameworks
and non-commutativity parameters do not directly correspond
to those adopted in the present work. For instance, Jenks et al.~\cite{Jenks2020} investigated
non-commutative corrections to the gravitational-wave phase at the second post-Newtonian (2PN) order and derived constraints on the spacetime non-commutativity parameter using LIGO/Virgo gravitational-wave observations and binary pulsar measurements. However, their analysis primarily concerns the time-space components $\theta^{1i} (i=2,3,4)$, whereas our formulation involves the spatial component $\theta^{23}$. Consequently, their observational constraints cannot be directly applied to the non-commutativity parameter considered in our model. Another potentially promising direction involves black hole quasinormal modes and shadows, whose properties may be modified by non-commutative geometric effects. In particular, corrections to the quasinormal-mode frequencies and damping times could produce characteristic deviations in gravitational-wave ringdown signals, potentially providing an observational probe of non-commutativity. However, the existing studies generally employ non-commutative gravitational frameworks that differ from the Seiberg--Witten map approach based on the extended $GL(2,\mathbb{C})$ gauge group adopted here. Therefore, establishing a direct connection between these observational signatures and the non-commutative corrections derived in the present work requires further theoretical investigation.
\section*{Acknowledgement}
GE is grateful to INDAM for association, and to the INFN for being included in the ET and QGSKY projects. The authors are much indebted to professor Gennaro Miele for encouraging their collaboration.

\appendix
\section{Non-vanishing components of the spin connection in Kerr spacetime}\label{Non-vanishing spin connection components}
\setcounter{equation}{0}
\renewcommand{\theequation}{A\arabic{equation}}
Here we display the nonvanishing components of the spin connection in Kerr spacetime. To distinguish between different types of indices, we adopt the convention $a = 0,1,2,3,\quad\mu = t,r,\theta,\varphi$.

\begin{equation}
	\begin{split}
		\omega^{01}_t=\frac{1}{2 A^{3/2} \Sigma^2} \bigg[ & A_{,r} \left(4 a^2 M^2 r^2 \sin^2(\theta) - \Delta \Sigma^2\right) + A \bigl(\Delta_{,r} \Sigma^2 + \Delta \Sigma \Sigma_{,r}) - 4 a^2 M^2 r \sin^2(\theta)\bigr) \bigg]
	\end{split},
\end{equation}
\begin{equation}
	\omega^{01}_\varphi=\frac{a M \sin ^2(\theta) \left(A-r A_{,r}\right)}{\sqrt{A} \Sigma^2},
\end{equation}
\begin{equation}
	\begin{split}
		\omega^{02}_t=\frac{1}{2 \sqrt{\Delta} A^{3/2} \Sigma^2} \bigg[ & A_{,\theta} \left(4 a^2 M^2 r^2 \sin^2 - \Delta\Sigma^2\right) + \Delta A \Sigma \Sigma_{,\theta} \bigg]
	\end{split},
\end{equation}
\begin{equation}
	\omega^{02}_\varphi=-\frac{a M r \sin ^2(\theta ) A_{,\theta}}{\sqrt{\Delta}
		\sqrt{A} \Sigma ^2},
\end{equation}
\begin{equation}
	\omega^{03}_r=\frac{a M \sin (\theta ) \left(A-r A_{,r}\right)}{\sqrt{\Delta} A \Sigma},
\end{equation}
\begin{equation}
	\omega^{03}_\theta=-\frac{a M r \sin (\theta ) A_{,\theta}}{\sqrt{\Delta}
		A\Sigma },
\end{equation}
\begin{equation}
	\begin{split}
	\omega^{10}_t=\frac{1}{2 A^{3/2} \Sigma^2} \bigg[ & A_{,r} \left(\Delta \Sigma^2 - 4 a^2 M^2 r^2 \sin^2(\theta)\right) + A \bigl(4 a^2 M^2 r \sin^2(\theta) - \Sigma\left(\Delta_{,r} \Sigma+ \Delta \Sigma_{,r}\right)\bigr) \bigg],
	\end{split}
\end{equation}
\begin{equation}
	\omega^{10}_\varphi=\frac{a M \sin ^2(\theta ) \left(r A_{,r}-A\right)}{\sqrt{A(r,\theta )} \Sigma (r,\theta )^2},
\end{equation}
\begin{equation}
	\omega^{12}_r=\frac{\Sigma_{,\theta}}{2 \sqrt{\Delta} \Sigma},
\end{equation}
\begin{equation}
	\omega^{12}_\theta=-\frac{\sqrt{\Delta} \Sigma _{,r}}{2 \Sigma },
\end{equation}
\begin{equation}
	\omega^{13}_t=\frac{a M \sin (\theta ) \sqrt{\Delta} \left(\Sigma -r
		\Sigma _{,r}\right)}{\sqrt{A} \Sigma^2},
\end{equation}
\begin{equation}
	\omega^{13}_\varphi=\frac{\sin (\theta ) \sqrt{\Delta } \left(A\Sigma
		_{,r}-A_{,r}\Sigma \right)}{2 \sqrt{A} \Sigma ^2},
\end{equation}
\begin{equation}
	\omega^{20}_t=\frac{A_{,\theta} \left(\Delta \Sigma^2-4 a^2
		M^2 r^2 \sin ^2(\theta )\right)-\Delta A \Sigma \Sigma _{,\theta}}{2 \sqrt{\Delta}
		A^{3/2} \Sigma^2},
\end{equation}
\begin{equation}
	 \omega^{20}_\varphi=\frac{a M r \sin ^2(\theta ) A_{,\theta}}{\sqrt{\Delta}
		\sqrt{A} \Sigma ^2},
\end{equation}
\begin{equation}
	\omega^{21}_r=-\frac{\Sigma _{,\theta}}{2 \sqrt{\Delta} \Sigma},
\end{equation}
\begin{equation}
	\omega^{21}_\theta=\frac{\sqrt{\Delta} \Sigma _{,r}}{2 \Sigma 
		},
\end{equation}
\begin{equation}
	\omega^{23}_t=\frac{a M r \left(2 \cos (\theta ) \Sigma-\sin (\theta )
		\Sigma_{,\theta}\right)}{\sqrt{A} \Sigma^2},
\end{equation}
\begin{equation}
	\omega^{23}_\varphi=\frac{\sin (\theta ) A \Sigma _{,\theta}-\Sigma
		\left(\sin (\theta ) A_{,\theta}+2 \cos (\theta
		) A\right)}{2 \sqrt{A} \Sigma ^2},
\end{equation}
\begin{equation}
	\omega^{30}_r= \frac{a M \sin (\theta ) \left(r A_{,r}-A
		\right)}{\sqrt{\Delta} A\Sigma},
\end{equation}
\begin{equation}
	\omega^{30}_\theta=\frac{a M r \sin (\theta ) A_{,\theta}}{\sqrt{\Delta}
		A \Sigma },
\end{equation}
\begin{equation}
	\omega^{31}_t=\frac{a M \sin (\theta ) \sqrt{\Delta} \left(r \Sigma
		_{,r}-\Sigma \right)}{\sqrt{A}
		\Sigma^2},
\end{equation}
\begin{equation}
	\omega^{31}_\varphi=\frac{\sin (\theta ) \sqrt{\Delta} \left(A_{,r}
		\Sigma -A\Sigma _{,r}\right)}{2
		\sqrt{A} \Sigma^2},
\end{equation}
\begin{equation}
	\omega^{32}_t=\frac{a M r \left(\sin (\theta ) \Sigma_{,\theta}-2 \cos
		(\theta ) \Sigma\right)}{\sqrt{A} \Sigma
		^2},
\end{equation}
\begin{equation}
	\omega^{32}_\varphi=\frac{\sin (\theta ) A_{,\theta}\Sigma +A \left(2 \cos (\theta ) \Sigma -\sin (\theta ) \Sigma
		_{,\theta}\right)}{2 \sqrt{A} \Sigma ^2}.
\end{equation}

\section{Explicit expressions for the correction functions of deformed horizon area and Bekenstein--Hawking entropy}\label{Explicit expressions for the deformed horizon area and entropy correction functions}

\setcounter{equation}{0}
\renewcommand{\theequation}{B\arabic{equation}}
In this Appendix, we provide the explicit expressions
for the functions $P(a,M,\theta)$ and $Q(a,M,\theta)$
appearing in the non-commutative corrections to the
deformed horizon area and Bekenstein--Hawking entropy (\ref{deformed horizon area} and \ref{deformed Bekenstein-Hawking entropy}):
\begin{align}
	&P(a,M,\theta)
		=-\frac{\pi a^4\sin\theta\cos^2\theta}
		{16r_+(r_+^2-a^2)(r_+^2+a^2)
			(r_+^2+a^2\cos^2\theta)^4}\times\Bigl(
		-2a^4r_+\cos\theta
		-a^3r_+^2\sin^2\theta\nonumber\\
		&-a^3r_+^2\sin^2\theta\cos^2\theta
		-4a^2r_+^3\cos\theta
		-3ar_+^4\sin^2\theta
		-2r_+^5\cos\theta
		+a^5\sin^2\theta\cos^2\theta
		\Bigr)\times\Bigl(
		2a^4r_+\cos\theta\nonumber\\
		&-a^3r_+^2\sin^2\theta(1+\cos^2\theta)
		+4a^2r_+^3\cos\theta
		-3ar_+^4\sin^2\theta
		+2r_+^5\cos\theta
		+a^5\sin^2\theta\cos^2\theta
		\Bigr),
\end{align}
and
\begin{align}
		&Q(a,M,\theta)
			={}-\frac{\pi a^4r_+^2\cos^2\theta\sin\theta}
			{16(r_+^2-a^2)^2(a^2+r_+^2)
				(a^2\cos^2\theta+r_+^2)^4}\nonumber\\
			&\times\Biggl[
			4\cos^2\theta(a^2+r_+^2)^4-\frac{\sin^4\theta}{r_+^2}
			\Bigl((a^3r_+^2-a^5)\cos^2\theta
			+ar_+^2(a^2+3r_+^2)\Bigr)^2
			\Biggr]\nonumber\\
			&+\frac{\pi\sin\theta(a^2-r_+^2)}
			{16r_+^3(a^2+r_+^2)}
			\left(
			4r_+(a^2+r_+^2)
			-\frac{a^2\sin^2\theta(r_+^2-a^2)}{r_+}
			\right)\nonumber\\
			&+\frac{\pi}{512}
			\Biggl[
			\frac{3a^4\sin(5\theta)(a^2-r_+^2)^2}
			{r_+^2(a^2+r_+^2)^3}+
			\frac{\sin(3\theta)
				a^2(-11a^6-18a^4r_+^2+37a^2r_+^4+56r_+^6)}
			{r_+^2(a^2+r_+^2)^3}\nonumber\\
			&+2\sin\theta
			\Biggl(
			-\frac{5120r_+^4(a^2+r_+^2)^2}
			{(a^2\cos(2\theta)+a^2+2r_+^2)^4}+
			\frac{512r_+^2(a^2+r_+^2)(8a^2+9r_+^2)}
			{(a^2\cos(2\theta)+a^2+2r_+^2)^3}\nonumber\\
			&-\frac{64(13a^4+36a^2r_+^2+3r_+^4)}
			{(a^2\cos(2\theta)+a^2+2r_+^2)^2}+
			\frac{16(a^6+11a^4r_+^2-37a^2r_+^4-23r_+^6)}
			{r_+^2(a^2+r_+^2)
				(a^2\cos(2\theta)+a^2+2r_+^2)}\nonumber\\
			&+
			\frac{a^8+154a^6r_+^2+289a^4r_+^4
				+124a^2r_+^6-24r_+^8}
			{r_+^2(a^2+r_+^2)^3}
			\Biggr)
			\Biggr]+\frac{r_+}{r_+^2-a^2}
			\Biggl\{
			\frac{\pi a^4\cos^2\theta\sin\theta}
			{16(a^2+r_+^2)(a^2\cos^2\theta+r_+^2)^4}\nonumber\\
			&\times
			\Biggl[
			\frac{2a^2\sin^4\theta }{r_+^3}
			\Bigl((a^2r_+^2-a^4)\cos^2\theta
			+r_+^2(a^2+3r_+^2)\Bigr)^2\nonumber\\
			&-
			\frac{2a^2\sin^4\theta }{r_+^2}
			\Bigl(2a^2r_+\cos^2\theta
			+6r_+^3+2r_+(a^2+3r_+^2)\Bigr)\times
			\Bigl((a^2r_+^2-a^4)\cos^2\theta
			+r_+^2(a^2+3r_+^2)\Bigr)\nonumber\\
						&+
			32r_+\cos^2\theta(a^2+r_+^2)^3
			\Biggr]-
			\frac{\pi a^4r_+\cos^2\theta\sin\theta}
			{8(a^2+r_+^2)^2(a^2\cos^2\theta+r_+^2)^4}\times
			\Biggl[
			4\cos^2\theta(a^2+r_+^2)^4\nonumber
\end{align}
\begin{align}
			&-
			\frac{a^2\sin^4\theta}{r_+^2}
			\Bigl((a^2r_+^2-a^4)\cos^2\theta
			+r_+^2(a^2+3r_+^2)\Bigr)^2
			\Biggr]-
			\frac{\pi a^4r_+\cos^2\theta\sin\theta}
			{2(a^2+r_+^2)(a^2\cos^2\theta+r_+^2)^5}\nonumber\\
			&\times
			\Biggl[
			4\cos^2\theta(a^2+r_+^2)^4-
			\frac{a^2\sin^4\theta}{r_+^2}
			\Bigl((a^2r_+^2-a^4)\cos^2\theta
			+r_+^2(a^2+3r_+^2)\Bigr)^2
			\Biggr]
			\Biggr\}.
\end{align}
\section{Non-vanishing components of the spin connection in PD spacetime}\label{Non-vanishing spin connection components in PD spacetime}
\setcounter{equation}{0}
\renewcommand{\theequation}{C\arabic{equation}}
The nonvanishing spin connection components in PD spacetime are:
\begin{align}
	&\omega^{01}_\tau=\frac{\text{$\Delta $r}_{,r} \left(r^2+y^2\right)+2 \text{$\Delta $r}
		\left(\frac{\left(r^2+y^2\right) \Omega _{,r}}{\Omega }-r\right)+2 r \text{$\Delta $y}}{2
		\left(r^2+y^2\right)^2} ,\\
	&\omega^{01}_\psi= \frac{2 y^2\text{$\Delta $r} \left(\left(r^2+y^2\right) \Omega _{,r}-r \Omega \right)+\Omega 
		\left(y^2 \text{$\Delta $r}_{,r} \left(r^2+y^2\right)-2 r^3\text{$\Delta $y} \right)}{2 \Omega 
		\left(r^2+y^2\right)^2} ,\\
	&\omega^{02}_\tau=\frac{\sqrt{\text{$\Delta $r}} \sqrt{\text{$\Delta $y}} \Omega _{,y}}{\Omega  \left(r^2+y^2\right)},\\
	&\omega^{02}_\psi=\frac{y\sqrt{\text{$\Delta $r}} \sqrt{\text{$\Delta $y}}  \left(y \Omega _{,y}+\Omega
		\right)}{\Omega  \left(r^2+y^2\right)}, \\
	&\omega^{03}_r= \frac{r\sqrt{\text{$\Delta $y}} }{\sqrt{\text{$\Delta $r}} \left(r^2+y^2\right)},\\
	&\omega^{03}_y= \frac{y\sqrt{\text{$\Delta $r}}}{\sqrt{\text{$\Delta $y}} \left(r^2+y^2\right)},\\
	&\omega^{10}_\tau= -\frac{\text{$\Delta $r}_{,r} \left(r^2+y^2\right)+2 \text{$\Delta $r}
		\left(\frac{\left(r^2+y^2\right) \Omega _{,r}}{\Omega }-r\right)+2 y\text{$\Delta $y} }{2
		\left(r^2+y^2\right)^2},\\
	&\omega^{10}_\psi=\frac{2 y^2\text{$\Delta $r}  \left(r \Omega -\left(r^2+y^2\right) \Omega _{,r}\right)+\Omega 
		\left(2r^3 \text{$\Delta $y} -y^2 \text{$\Delta $r}_{,r} \left(r^2+y^2\right)\right)}{2 \Omega 
		\left(r^2+y^2\right)^2},\\ 
	&\omega^{12}_r =\frac{\sqrt{\text{$\Delta $y}} \left(\left(r^2+y^2\right) \Omega _{,y}+y \Omega
		\right)}{\sqrt{\text{$\Delta $r}} \Omega  \left(r^2+y^2\right)} ,\\
	&\omega^{12}_y= -\frac{\sqrt{\text{$\Delta $r}} \left(\left(r^2+y^2\right) \Omega _{,r}+r \Omega
		\right)}{\sqrt{\text{$\Delta $y}} \Omega  \left(r^2+y^2\right)},\\
	&\omega^{13}_\tau=-\frac{\sqrt{\text{$\Delta $r}} \sqrt{\text{$\Delta $y}} \Omega _{,r}}{\Omega 
		\left(r^2+y^2\right)},\\
	&\omega^{13}_\psi=\frac{r\sqrt{\text{$\Delta $r}} \sqrt{\text{$\Delta $y}} \left(r \Omega _{,r}+\Omega
		\right)}{\Omega  \left(r^2+y^2\right)},\\
	&\omega^{20}_\tau=-\frac{\sqrt{\text{$\Delta $r}} \sqrt{\text{$\Delta $y}} \Omega _{,y}}{\Omega 
		\left(r^2+y^2\right)},\\
	&\omega^{20}_\psi=-\frac{y\sqrt{\text{$\Delta $r}} \sqrt{\text{$\Delta $y}} \left(y \Omega _{,y}+\Omega
		\right)}{\Omega  \left(r^2+y^2\right)}  ,
\end{align}
\begin{align}
	&\omega^{21}_r= -\frac{\sqrt{\text{$\Delta $y}} \left(\left(r^2+y^2\right) \Omega _{,y}+y \Omega
		\right)}{\sqrt{\text{$\Delta $r}} \Omega  \left(r^2+y^2\right)} ,\\
	&\omega^{21}_y=\frac{\sqrt{\text{$\Delta $r}} \left(\left(r^2+y^2\right) \Omega _{,r}+r \Omega
		\right)}{\sqrt{\text{$\Delta $y}} \Omega  \left(r^2+y^2\right)},\\
	&\omega^{23}_\tau=-\frac{\text{$\Delta $y}_{,y} \left(r^2+y^2\right)+2 \text{$\Delta $y}
		\left(\frac{\left(r^2+y^2\right) \Omega _{,y}}{\Omega }-y\right)+2y \text{$\Delta $r} }{2
		\left(r^2+y^2\right)^2},\\
	&\omega^{23}_\psi=\frac{r^2 \left(\Omega  \left(\text{$\Delta $y}_{,y} \left(r^2+y^2\right)-2y \text{$\Delta $}
		y\right)+2 \text{$\Delta $y} \left(r^2+y^2\right) \Omega _{,y}\right)-2y^3 \text{$\Delta $r}
		\Omega }{2 \Omega  \left(r^2+y^2\right)^2},\\
	&\omega^{30}_r=-\frac{r\sqrt{\text{$\Delta $y}} }{\sqrt{\text{$\Delta $r}} \left(r^2+y^2\right)},\\
	&\omega^{30}_y=-\frac{y\sqrt{\text{$\Delta $r}} }{\sqrt{\text{$\Delta $y}} \left(r^2+y^2\right)},\\
	&\omega^{30}_\tau=\frac{\sqrt{\text{$\Delta $r}} \sqrt{\text{$\Delta $y}} \Omega _{,r}}{\Omega  \left(r^2+y^2\right)},\\
	&\omega^{31}_\psi=-\frac{r\sqrt{\text{$\Delta $r}} \sqrt{\text{$\Delta $y}} \left(r \Omega _{,r}+\Omega
		\right)}{\Omega  \left(r^2+y^2\right)},\\
	&\omega^{32}_\tau=\frac{\text{$\Delta $y}_{,y} \left(r^2+y^2\right)+2 \text{$\Delta $y}
		\left(\frac{\left(r^2+y^2\right) \Omega _{,y}}{\Omega }-y\right)+2 y\text{$\Delta $r}}{2
		\left(r^2+y^2\right)^2},\\
	&\omega^{32}_\psi=\frac{r^2 \left(\Omega  \left(2y \text{$\Delta $y} -\text{$\Delta $y}_{,y}
		\left(r^2+y^2\right)\right)-2 \text{$\Delta $y} \left(r^2+y^2\right) \Omega _{,y}\right)+2
		y^3\text{$\Delta $r} \Omega }{2 \Omega  \left(r^2+y^2\right)^2}.
\end{align}
Here we employ $\Delta \mathrm{r}$ to represent $\Delta \mathrm{r}(r)$, and $\Delta \mathrm{r}_{,r}$ to represent its first-order derivative with respect to $r$. Similarly, we use $\Delta \mathrm{y}$ to represent $\Delta \mathrm{y}(y)$, and $\Delta \mathrm{y}_{,y}$ to represent its first-order derivative with respect to $y$. Since $\Omega=(1-y r)^{-1}$, we use $\Omega_r$ to label the first-order derivative of $\Omega$ with respect to $r$, and $\Omega_y$ to label the first-order derivative of $\Omega$ with respect to $y$.
\bibliography{reference}
\end{document}